\documentclass[a4paper,11pt]{article}
\usepackage{jheppub} 
\usepackage[T1]{fontenc}
\usepackage[dvipsnames]{xcolor}
\usepackage{lipsum,amsmath,amsthm}
\usepackage{mathrsfs}
\usepackage{mathtools}
\usepackage{comment} 
\usepackage{nicematrix}
\usepackage{ulem}
\newcommand{\be}{\begin{equation}}
\newcommand{\ee}{\end{equation}}
\newcommand{\ba}{\begin{aligned}}
\newtheorem{theorem}{Theorem}[section]
\newtheorem*{theorem*}{Theorem}
\newtheorem{corollary}[theorem]{Corollary}
\newtheorem*{corollary*}{Corollary}
\newtheorem{proposition}[theorem]{Proposition}
\newtheorem{claim}[theorem]{Claim}
\newtheorem*{proposition*}{Proposition}

\newtheorem*{conjecture*}{Conjecture}
\newtheorem{lemma}[theorem]{Lemma}
\newtheorem*{lemma*}{Lemma}
\newtheorem{definition}[theorem]{Definition}
\newtheorem*{definition*}{Definition}
\newtheorem{convention}[theorem]{Convention}
\newtheorem*{convention*}{Convention}
\newtheorem{remark}[theorem]{Remark}
\newtheorem*{remark*}{Remark}

\newcommand{\ea}{\end{aligned}}
\newcommand{\ri}{{\rm i}}
\newcommand{\re}{{\rm e}}

\usepackage{tikz} 
\usepackage{tikz-cd} 
\usetikzlibrary{decorations.markings, decorations.pathreplacing, decorations.pathmorphing, shapes.misc, knots} 
\usetikzlibrary{decorations.pathreplacing} 
\usetikzlibrary{decorations.pathmorphing}
\usetikzlibrary{shapes.misc} 
\usetikzlibrary{knots} 

\newcommand{\dd}{\mathrm{d}}
\renewcommand{\Re}{\operatorname{Re}}

\DeclarePairedDelimiter{\abs}{\lvert}{\rvert}

\allowdisplaybreaks

\newcommand{\rb}[1]{\left(#1\right)}
\newcommand{\Sb}[1]{\left[#1\right]}

\newcommand{\mc}[1]{\mathcal{#1}}
\newcommand{\mb}[1]{\mathbb{#1}}

\DeclareMathOperator{\im}{Im}

\preprint{ CERN-TH-2026-295 }

\title{On Mode Stability via Seiberg-Witten Theory}

\author[a]{Michele Giorgi}
\author[a,b]{and Alba Grassi}

\affiliation[a]{Section de Math\'ematiques, Universit\'e de Gen\`eve, 1211 Gen\`eve 4, Switzerland}
\affiliation[b]{Theoretical Physics Department, CERN, 1211 Geneva 23, Switzerland}

\emailAdd{michele.giorgi@unige.ch}
\emailAdd{alba.grassi@unige.ch}

\abstract{
Recent developments in the study of black-hole perturbation theory through the Nekrasov--Shatashvili (NS) functions have uncovered  symmetries that generate families of isospectral problems. These isospectralities provide new tools for the study of mode stability. In this paper, we apply this framework to  scalar perturbations of five-dimensional de Sitter--Myers--Perry black holes and rotating topological stars. In the black hole setting this allows us to enlarge  the region of parameter space in which the absence of modes with $\im(\omega)\geq0$ can be rigorously established. Upon taking the asymptotically flat limit, the underlying mass-permutation symmetry of the NS functions predicts an isospectral correspondence between the reduced confluent Heun equation  and the doubly confluent Heun equation, which we prove. Using this isospectrality, we recover the known absence of exponentially growing massless scalar modes, with $\im(\omega)>0$, in asymptotically flat Myers--Perry black holes. In addition, with our approach we can also exclude modes at all  real frequencies, thereby establishing  mode stability for massless scalar frequencies with $\im\omega\geq0$. For rotating topological stars, we prove the absence of scalar modes with $\im(\omega)>0$ throughout the full  parameter range.  We further show that real-frequency modes satisfying the prescribed boundary conditions must be bound states that decay exponentially at spatial infinity.  We derive new constraints on their domain of existence and  construct explicit analytic bound-state solutions at the boundary of this domain.
}

\makeatletter
\gdef\@fpheader{~}
\makeatother

\begin{document}

\maketitle
\flushbottom

\section{Introduction}

The question of whether solutions to Einstein's equations are stable under perturbations is an important topic in general relativity. Since the seminal works on black-hole perturbation theory \cite{RW, zerilli1970,teukolsky1972,Chandrasekhar:1985kt}, the study of mode stability  
has played an important role in establishing the physical relevance of gravitational configurations. Proving mode stability is particularly challenging for rotating  objects  due to the presence of superradiance. For asymptotically flat four-dimensional Kerr black holes, this problem was first solved by Whiting \cite{Whiting:1989} for the case of  gravitational, electromagnetic, and massless scalar perturbations.\footnote{
Mode stability at nonzero
real frequencies was established later in  \cite{Shlapentokh-Rothman:2013hza,Andersson:2016epf} while
the extension to extremal Kerr was obtained only recently in \cite{TeixeiradaCosta:2019skg}.} The key insight was the introduction of a remarkable integral transformation mapping the Teukolsky equation to an auxiliary spectral problem where  mode stability was easier to establish using standard  methods.  He further showed that the absence of exponentially growing modes in this auxiliary problem implies their absence in the original one. 
However, Whiting's transformation is highly nontrivial, and constructing analogous transformations for other backgrounds remains challenging.  A notable example is four-dimensional Kerr--de Sitter spacetime, where mode stability for gravitational perturbations in the full  parameter range remains open, see \cite{Casals:2021ugr,Hintz:2021rbv, HintzPetersenVasy:2025} for recent progress and a more exhaustive list of references. Recently, nonlinear stability of the entire  Kerr--de Sitter family was proved conditionally on mode stability \cite{HintzPetersenVasy:2025}, leaving the latter as the key missing ingredient in this framework. 

A new perspective on this problem has recently emerged from the relation between black-hole perturbation theory and Seiberg--Witten (SW) theory,  more precisely the Nekrasov -- Shatashvili (NS) functions \cite{Aminov:2020yma}. Indeed, upon a suitable identification of parameters, spectral problems arising in linear black-hole perturbation theory can be recast as quantum SW curves, so that their spectral data are encoded in the NS functions. For example, a typical class of quantisation conditions determining the spectrum of the underlying quantum SW curve takes the schematic form
\begin{equation}\label{eq:nsqc}
\partial_{\mathsf a}F^{\mathrm{NS}}\bigl(\mathsf a,\Lambda,m_1,\ldots,m_{N_f}\bigr)=2\ri \pi \left(n+\frac{1}{2}\right), \quad n \in \mathbb{Z},
\end{equation}
where $F^{\mathrm{NS}}$ is the NS free energy \cite{Nekrasov:2009rc}, $\mathsf a$ is a physical parameter related to the vacuum expectation value of the scalar in the SW vector multiplet, $\Lambda$ is related to the gauge-theory coupling, $m_i$ are the hypermultiplet masses, and $n$ is the quantum number labelling the eigenvalues. In applications to black-hole perturbation theory, equation \eqref{eq:nsqc} provides a quantisation condition for the quasinormal-mode (QNM) frequencies, once the gauge-theory parameters are related to the black-hole parameters through an appropriate dictionary.
See, for instance, \cite{Aminov:2020yma,Bianchi:2021mft,Ge:2025yqk,Silva:2025khf,Jiang:2025mcj,Wang:2026kue,Bianchi:2022fuzzballs,Bianchi:2023JMaRT, DiRusso:2025RN} for examples of quantisation conditions in this context.  The crucial point is that, although the underlying differential equation and its boundary conditions are not invariant under permutations of the masses $m_i$, the function $\partial_{\mathsf a}F^{\mathrm{NS}}$ is invariant. Therefore, the quantisation condition \eqref{eq:nsqc}, and hence the spectrum of the underlying equation, is  unchanged under such permutations. This means that mass permutations in SW theory  generate families of isospectral problems.\footnote{See also \cite{Nakajima:2021yfz} for a related Chandrasekhar-type transformation and \cite{Hollands:2026Painleve} for a reinterpretation of this symmetry in terms of isomonodromic deformations, following the approach of \cite{Novaes:2014lha}.}

Remarkably, it was observed by Casals and Teixeira da Costa \cite{Casals:2021ugr} that,  for four-dimensional Kerr black holes, the mass symmetries described above also generate Whiting's auxiliary spectral problem.  However, SW theory predicts something more: full isospectrality, not just a mapping between exponentially growing modes. In \cite{Casals:2021ugr}, this isospectrality was rigorously established and further exploited to study mode stability for four-dimensional Kerr--de Sitter black holes. In this example, SW mass symmetry allowed them to  enlarge the region of the parameter space 
in which modes with $\im\omega\ge0$ can be excluded. In this work, we go one step further and extend this analysis to five-dimensional solutions of Einstein's equations: Myers--Perry--de Sitter black holes and rotating topological stars. 

We first consider scalar perturbations of five-dimensional Myers--Perry--de Sitter black holes. We exploit the isospectral problems predicted by the underlying SW theory to enlarge the region in which modes with $\im\omega\geq0$ can be excluded (see Theorem~\ref{MPdS:MainThm}, Corollary~\ref{MPdS:MainThm_equal_momenta} and Theorem~\ref{MPdS:real_frequency_bound}). 
In the asymptotically flat limit, the mass-permutation symmetry of the underlying SW theory predicts an isospectral correspondence between  spectral problems governed by the reduced confluent Heun equation (RCHE) and the doubly confluent Heun equation (DCHE), see Section~\ref{HE:NS_section}. We prove this correspondence rigorously in Section~\ref{sec:proof-rc-dc}. We then use it to recover the known absence of exponentially growing massless scalar modes, with $\im(\omega)>0$, in asymptotically flat subextremal Myers--Perry black holes \cite{Cveti__2022}. In addition, our method allows us to exclude modes at all  real frequencies as well (see Corollary~\ref{HE:flat_MP_real_mode_stability}).

In Section~\ref{sec:RTS} we  study the simplest family of five-dimensional rotating topological stars constructed in \cite{Bianchi:2025uis}. We prove the absence of scalar modes with $\im\omega>0$ throughout the full  parameter range (see Theorem~\ref{RTS:MainThm}). We further show that, at nonzero real frequencies, modes satisfying the prescribed boundary conditions must be bound states that decay exponentially at spatial infinity (see Theorem~\ref{RTS:RealAxisThm}). SW mass symmetry plays a key role both in restricting the parameter region in which such bound states may exist (see Theorem~\ref{RTS:MS_improved_bound_thm}) and in the analytic construction of explicit bound-state solutions on the boundary of such a region (see Proposition~\ref{RTS:explicit_bound_state}).

The appendices collect additional technical details and provide an alternative proof of the isospectrality induced by SW mass permutations for the confluent Heun equation (see Appendix~\ref{app:iso_CHE}).

\acknowledgments

We would like to thank  Massimo Bianchi, Giulio Bonelli, Yasuyuki Hatsuda, Cristoforo Iossa, Francisco Morales, Tommaso Pedroni and Rita Teixeira da Costa for useful discussions.
This work is partially supported by the Swiss National Science Foundation Grant No.~218510 and the NCCR SwissMAP.
The authors used ChatGPT in the last phase of the project as an assistive tool for checking calculations and for editing the manuscript. The authors take full responsibility for the content of this manuscript.

\section{Mode stability in five-dimensional Myers--Perry--de Sitter black holes}
\label{sec:MPdS}

In this section, building on the approach of \cite{Casals:2021ugr}, we investigate mode stability for scalar perturbations of five-dimensional Myers-Perry-de Sitter black holes with two distinct angular momenta.  We first derive standard mode-stability bounds using standard arguments, see Section~\ref{sec:direct}. Next, in Section~\ref{sec:mass_PM} we exploit the mass symmetry of the underlying SW theory to construct an isospectral problem for the wave equation. We then show that this isospectral problem gives additional mode-stability bounds and compare them with the standard ones. In particular, we show that the SW mass symmetry allows us to enlarge the region where unstable modes can be excluded. For unequal angular momenta, this is done in Theorems~\ref{MPdS:MainThm} and~\ref{MPdS:real_frequency_bound}, as well as Figures~\ref{MPdS:fig_comparison_different_momenta} and~\ref{fig:MPdS_real_comparison}, and equation \eqref{MPdS:real_comparison_pure_n}. 
For equal angular momenta the expressions simplify and we get Corollaries~\ref{MPdS:MainThm_equal_momenta} and~\ref{MPdS:real_frequency_equal_momenta}  as well as Figures~\ref{MPdS:fig_comparison_equal_momenta} and~\ref{fig:MPdS_real_equal_comparison}.

\subsection{Geometric and spectral setup}

Myers--Perry black holes generalise the four-dimensional Kerr solution to higher dimensions, and admit extensions with a non-vanishing cosmological constant \cite{Myers:1986un,Hawking:1998kw,Gibbons:2004uw,Gibbons:2004js}. An important feature of these solutions is the separability of the wave equation in these backgrounds \cite{Cvetic:1997uw,Vasudevan:2004ca,Kunduri:2005fq,Vasudevan:2005js,Cho:2011pb}.

 In this section, we focus on asymptotically de Sitter Myers--Perry black holes in five dimensions. These solutions can be expressed in coordinates $(t,r,\theta,\phi,\psi)$, where $t\in\mb R$, $r\in\mb R^+$,\footnote{To be more precise here we focus on $r_+\leq r\leq r_c<1$, where $r_+$ and $r_c$ are the horizons defined below.} $\theta\in[0,\pi/2]$, $\phi\in[0,2\pi)$, $\psi\in[0,2\pi)$. Let us work in units where the de Sitter radius is $\ell_{\rm dS}=1$. The mass of the black hole is described by the parameter $M>0$, while $a>0$ and $b>0$ are its two independent rotation parameters. Using these parameters, the metric in Kerr--Schild coordinates reads \cite{Gibbons:2004uw,Cho:2011pb}
 \begin{equation}
 \begin{aligned}
ds^2&=-\frac{(1- r^2)\Delta_\theta dt^2}{(1+ a^2)(1+ b^2)}+\frac{r^2\Sigma dr^2}{(1- r^2)(r^2+a^2)(r^2+b^2)}+\frac{\Sigma d\theta^2}{\Delta_\theta}\\
&\quad+\frac{r^2+a^2}{1+ a^2}\sin^2\theta d\phi^2+\frac{r^2+b^2}{1+ b^2}\cos^2\theta d\psi^2 + \frac{2M}{\Sigma}\rb{k_\mu dx^\mu}^2, \\
k_\mu dx^\mu&=\frac{\Delta_\theta dt}{(1+ a^2)(1+ b^2)}+\frac{r^2\Sigma dr}{(1- r^2)(r^2+a^2)(r^2+b^2)}-\frac{a\sin^2\theta d\phi}{1+ a^2}-\frac{b\cos^2\theta d\psi}{1+ b^2},
\end{aligned}
\end{equation}
where 
\begin{equation}
\Sigma \equiv r^2 + a^2 \cos^2\theta + b^2 \sin^2\theta, \qquad\Delta_\theta \equiv1 +  a^2 \cos^2\theta+  b^2 \sin^2\theta.
\end{equation}
It is useful to introduce the Boyer--Lindquist coordinates $(\tilde t,r,\theta,\tilde\phi,\tilde\psi)$ defined by
\begin{equation}
d\tilde t = dt - \frac{2Mr^2dr}{(1-r^2)\Delta(r^2)}, \qquad d\tilde \phi = d\phi - \frac{2aMr^2dr}{(a^2+r^2)\Delta(r^2)}, \qquad d\tilde \psi = d\psi - \frac{2bMr^2dr}{(b^2+r^2)\Delta(r^2)},
\end{equation}
with 
\begin{equation}
\Delta(\rho) = \rb{\rho+a^2}\rb{\rho+ b^2}\rb{1-\rho}-2M\rho.
\label{MPdS:def_Delta}
\end{equation}
Throughout this section, we fix $a\geq b$ without loss of generality and work in Boyer--Lindquist coordinates, dropping the tildes on $t,\phi$ and $\psi$. We restrict to the non-extremal region of parameter space where $\Delta(\rho)$ has three positive roots $0< \rho_0< \rho_1< \rho_2$. These roots are the locations of the horizons.

\begin{lemma}[Existence of the three horizons]
\label{MPdS:Lm:horizons}
 Let $M>0$ and $a\geq b>0$. Let $\Delta(\rho)$ be defined as in \eqref{MPdS:def_Delta} and define
 \begin{equation}
\begin{aligned}
\mc D_\Delta=&\ (1-a^2-b^2)^2(a^2+b^2-a^2b^2-2M)^2+4(a^2+b^2-a^2b^2-2M)^3\\
&-18(1-a^2-b^2)(a^2+b^2-a^2b^2-2M)a^2b^2\\
&-4(1-a^2-b^2)^3a^2b^2-27a^4b^4.
\end{aligned}
\label{MPdS:cubic_discriminant}
\end{equation}
If $\mc D_\Delta>0$, $1-a^2-b^2 >0$, and $2M > a^2+b^2-a^2 b^2$, then $\Delta(\rho)$ has three real roots $\rho_0,\rho_1,\rho_2\in(0,1)$ that obey Vieta's relations
    \begin{equation}
        \begin{aligned}
        \rho_0 + \rho_1 + \rho_2 & = 1 -a^2-b^2,\\
        \rho_0\rho_1 + \rho_0\rho_2 + \rho_1\rho_2& = 2M-a^2-b^2 +a^2b^2, \\
        \rho_0\rho_1\rho_2& = a^2b^2. \\
        \end{aligned}
    \label{MPdS:Vieta}
    \end{equation}
\end{lemma}

\begin{proof}
    The quantity $\mc D_\Delta$ is the cubic discriminant of $ \Delta(\rho)$, and it must be positive for $ \Delta$ to have three distinct real roots. When this constraint is satisfied, there are three real roots $\rho_0<\rho_1<\rho_2$ for the cubic polynomial \eqref{MPdS:def_Delta}, which can be written as
    \begin{equation}
     \Delta(\rho) = - (\rho-\rho_0)(\rho-\rho_1)(\rho-\rho_2).
    \label{MPdS:Delta_roots}
    \end{equation} 
    Comparing \eqref{MPdS:def_Delta} with \eqref{MPdS:Delta_roots} yields Vieta's relations. The inequalities $1-a^2-b^2 >0$ and $2M > a^2+b^2-a^2 b^2$ ensure that $\Delta(-x)>0$ for all $x\geq0$, which means that all the roots must be positive. Since the roots are positive, the first relation in \eqref{MPdS:Vieta} implies $\rho_i\leq1-a^2-b^2$, i.e. $\rho_i\neq 1$. Thus $\rho_i\in(0,1)$ for $i=0,1,2$.
\end{proof}

Let us introduce $r_\pm$ and $r_c$ as follows
\begin{equation}
r_-^2 =\rho_0, \qquad r_+^2 =\rho_1, \qquad r_c^2 =\rho_2.
\end{equation}
In the non-extremal regime, asymptotically de Sitter--Myers--Perry black holes have three horizons that are located at $r=r_-$, $r=r_+$ and $r=r_c$, and they are called the inner, outer, and cosmological horizons, respectively. The region of interest is the one between the outer and the cosmological horizons. Henceforth, we restrict our attention to $r\in(r_+,r_c)$.  Throughout this paper, we restrict all our analysis to the non-extremal regime.

We now consider the scalar perturbations on this background, i.e.~solutions to the equation 
\begin{equation}
(\Box-\mu^2) \Phi(t,r,\theta,\phi,\psi)=0.
\label{MPdS:scalar_PDE}
\end{equation} 
Here $\mu^2=m_0^2+\xi\mathcal R$ is the effective mass squared, with scalar mass $m_0\geq0$ and curvature coupling $\xi$. A special role in this paper is played by $\mu=2$. This is the critical value at which the two families of pure-de Sitter quasinormal frequencies coincide \cite{LopezOrtega2006,Marolf:2010IR,Isono:2020dSCFT}. 

Equation \eqref{MPdS:scalar_PDE} can be separated using the ansatz 
\begin{equation}
\Phi(t,r,\theta,\phi,\psi) =\re^{-\ri\omega t + \ri m \phi + \ri n \psi } R(r) S(\theta),
\label{MPdS:separation_ansatz}
\end{equation}
where $\omega\in \mb C$ is the mode frequency and $m,n\in\mb Z$ are the azimuthal quantum numbers associated with the two independent rotation planes.
With this ansatz, equation \eqref{MPdS:scalar_PDE} separates into two ODEs \cite{Cho:2011pb,Frolov_2007,Kunduri:2005fq}. The first is an angular equation, which, using $\chi=\cos\theta$, $\chi\in[0,1]$, reads \footnote{ For notational simplicity, here and below we use $S(\theta)$ and $S(\chi)$ interchangeably.} \begin{equation}
\begin{split}
&\frac{\partial }{\partial \chi }\rb{\chi  \rb{1-\chi ^2} \rb{1+a^2 \chi ^2+b^2 \rb{1-\chi ^2}} \frac{\partial S(\chi )}{\partial \chi }}+\Bigg[- \mu^2 (a^2-b^2)\chi^2\\
&\hspace{1.5cm}+\frac{\rb{a^2+1} \rb{a^2-b^2} \omega ^2\chi^2}{a^2 \chi ^2+b^2 \rb{1-\chi ^2}+1}-\frac{\rb{a^2+1} m^2\chi^2}{1-\chi ^2}-\frac{\rb{b^2+1} n^2(1-\chi^2)}{\chi ^2}+\lambda\Bigg]\chi  S(\chi ) =0,
\end{split}
\label{MPdSdiff:Angular_ODE}
\end{equation}
where $\lambda$ is the separation constant.\footnote{ In \cite{Cho:2011pb,Frolov_2007}, the separation constant is denoted by $b_1$ and is related to $\lambda$ via $\lambda =b_1-a^2\omega^2+2 \omega  (a m+b n)+2 abmn - m^2-n^2-\mu^2 b^2$. This redefinition of the separation constant will be useful later.} 
 The second ODE is the radial one, which reads
\begin{equation}
\begin{aligned}
&\frac{\Delta(r^2)}{r}\frac{d}{dr}
\rb{\frac{\Delta(r^2)}{r}\frac{dR(r)}{dr}}
+\Bigg\{\Delta(r^2)\Bigg[-\lambda+\frac{ \omega^{2} \rb{1+a^{2}}\rb{r^2+b^{2}}}{\rb{1-r^{2}}} \\
&\qquad -\frac{m^{2}\rb{r^2+b^{2}}\rb{1+a^{2}}}{r^{2}+a^{2}}-\frac{n^{2}\rb{r^2+a^{2}}\rb{1+b^{2}}}{r^{2}+b^{2}}-\mu^2(r^2+b^2)\Bigg]\\
&\qquad+2M\rb{r^{2}+a^{2}}\rb{r^{2}+b^{2}}\rb{1-r^{2}}\Sb{\frac{\omega}{1-r^{2}}-\frac{ma}{r^{2}+a^{2}}-\frac{nb}{r^{2}+b^{2}}}^{2}
\Bigg\}R(r)=0. 
\end{aligned}
\label{MPdSdiff:Radial_ODE}
\end{equation}

\begin{definition}[Tortoise coordinate I]
\label{MPdS:def:Tortoise_coord}
The tortoise coordinate $r_*$ is defined by
\begin{equation}
\frac{d}{dr_*} = \frac{\Delta(r^2)}{(r^2+a^2)(r^2+b^2)} \frac{d}{dr}, \qquad r_*(r_0)=0,
\label{MPdS:Tortoise_Coord}
\end{equation}
where $r_0\in(r_+,r_c)$ is arbitrary.
\end{definition}

By Definition~\ref{MPdS:def:Tortoise_coord}, the outer horizon and the cosmological horizon correspond to ${r_*\to-\infty}$ and ${r_*\to+\infty}$, respectively. 

\begin{convention}[Local solution normalisations]
\label{MPdS:def_in_out_conditions}
We define $\Omega_i^{(\alpha)}$ by
\begin{equation}
\Omega_i^{(\alpha)}\equiv \frac{\alpha (1-\rho_i)}{\rho_i+\alpha^2},\qquad \alpha\in \{a,b\}.
\label{MPdS:def_Omega}
\end{equation}
Away from resonant points\footnote{By resonant points we mean the values of $\omega$ for which the exponents of the Frobenius series at either horizon differ by an integer.}, we denote by $R^{(r_+,\pm)}(r_*)$ the Frobenius solutions of \eqref{MPdSdiff:Radial_ODE} that are asymptotically
\begin{equation}
    R^{(r_+,\pm)}(r_*) =\re^{\pm \ri(\omega - m\Omega^{(a)}_1- n\Omega^{(b)}_1)r_*}\Big[1 + O\rb{r-r_+}\Big], \qquad r_*\to -\infty,
    \label{MPdS:outer_horizon_BC}
\end{equation}
and by $R^{(r_c,\pm)}(r_*)$ the Frobenius solutions with asymptotic behaviours
\begin{equation}
    R^{(r_c,\pm)}(r_*) =\re^{\pm \ri(\omega - m\Omega^{(a)}_2- n\Omega^{(b)}_2)r_*}\Big[1 + O\rb{r_c-r}\Big], \qquad r_*\to+\infty.
    \label{MPdS:cosmological_horizon_BC}
\end{equation}
We say that the solution $R^{(r_+,+)}$ ($R^{(r_+,-)}$) is outgoing (ingoing) at $r=r_+$. Similarly, the solution $R^{(r_c,+)}$ ($R^{(r_c,-)}$) is outgoing (ingoing) at $r=r_c$. At resonant frequencies, the ingoing and outgoing behaviours are defined by analytic continuation in $\omega$ of the solutions \eqref{MPdS:outer_horizon_BC} and \eqref{MPdS:cosmological_horizon_BC}, up to an overall $\omega$-dependent normalisation that ensures a finite, nonzero limit. 

\end{convention}

\begin{definition}[Quasinormal Modes and Spectrum] \label{def:qnmPM}
A frequency $\omega\in\mathbb C$ is called a quasinormal mode frequency
if, for some separation constant $\lambda$,
there exist non-trivial solutions $S$ and $R$ of \eqref{MPdSdiff:Angular_ODE} and \eqref{MPdSdiff:Radial_ODE}
 satisfying the following conditions
\begin{itemize}
	\item the angular factor $S(\cos\theta)$
    is smooth across the two rotation axes. In particular $S(\cos\theta)(\cos(\theta))^{-|n|}$ extends holomorphically to $\theta=\pi/2$, while $S(\cos\theta)(\sin\theta)^{-|m|}$ extends holomorphically to $\theta=0$.
	\item $R(r)$ is proportional to both the ingoing solution $R^{(r_+,-)}(r)$ at the black hole outer horizon and the outgoing solution $R^{(r_c,+)}(r)$ at the cosmological horizon.
\end{itemize} 
 The condition on $R(r)$ can only be satisfied if $R^{(r_+,-)}(r)$ and $R^{(r_c,+)}(r)$ are linearly dependent.
 We define the quasinormal spectrum as the set of frequencies $\omega$ for which this linear dependence holds for some separation constant $\lambda$ satisfying the angular regularity condition above.
\end{definition}

\subsection{A standard mode-stability bound}\label{sec:direct}

From the ansatz \eqref{MPdS:separation_ansatz}, it follows that solutions with $\im\rb{\omega}<0$ decay exponentially in time,  for $\im\rb{\omega}>0$ they grow exponentially, and for  $\im\rb{\omega}=0$ they are  purely oscillatory. 
The goal of this paper is to show that there are no modes with $\im\rb{\omega}\geq 0$, or at least to constrain the regions where they might exist.
In this section, we derive a standard mode-stability bound using well-known techniques. The  argument presented in this subsection belongs to the standard classical  approach to mode stability. See, for instance \cite{Whiting:1989,Shlapentokh-Rothman:2013hza,TeixeiradaCosta:2019skg, Casals:2021ugr} for its development in rotating black-hole spacetimes which we use here.

\begin{lemma}
\label{MPdS:Stability_Lemma}
Let $I=(\alpha_-,\alpha_+)\subseteq\mathbb R$, where the endpoints $\alpha_\pm$ may be finite or infinite, and let $\omega\in\mathbb C$ with $\im(\omega)>0$. Let $p\in C^1(I;\mathbb R_{>0})$, $Q_\omega\in C^0(I;\mathbb C)$, and let $\Psi(z)$ be a solution of
\begin{equation}
\frac{d}{dz}\left(p(z)\frac{d}{dz}\Psi(z)\right)+Q_\omega(z)\Psi(z)=0.
\label{MPdS:General_ODE}
\end{equation}
If
\begin{equation}
\im \left(\bar\omega Q_\omega(z)\right)>0
\qquad \text{for every }z\in I,
\end{equation}
and
\begin{equation}
\lim_{z\to\alpha_\pm}p(z)\bar\Psi(z)\Psi'(z)=0,
\label{MPdS:Vanishing_boundary}
\end{equation}
then $\Psi\equiv0$ on $I$.
\end{lemma}

\begin{proof}
Define the real-valued current
\begin{equation}
J(z)=\im \left(\bar\omega p(z)\bar\Psi(z)\Psi'(z)\right).
\end{equation}
Using the differential equation and the fact that $p$ is real, we obtain
\begin{equation}
\begin{aligned}
J'(z)
&=\im\left(\bar\omega p(z)|\Psi'(z)|^2
-\bar\omega Q_\omega(z)|\Psi(z)|^2\right)\\
&=-\im(\omega)p(z)|\Psi'(z)|^2
-\im \left(\bar\omega Q_\omega(z)\right)|\Psi(z)|^2\leq0.
\end{aligned}
\end{equation}
Thus, $J$ is non-increasing on $I$. The boundary conditions imply
\begin{equation}
\lim_{z\to\alpha_-}J(z)=\lim_{z\to\alpha_+}J(z)=0.
\end{equation}
A non-increasing function with the same limit at both endpoints must be constant, so $J\equiv0$. Consequently,
\begin{equation}
\im(\omega)p(z)|\Psi'(z)|^2
+\im\left(\bar\omega Q_\omega(z)\right)|\Psi(z)|^2=0
\qquad \text{for every }z\in I.
\end{equation}
Both terms on the left-hand side are non-negative, and the coefficient of $|\Psi(z)|^2$ is strictly positive. Therefore, $\Psi(z)=0$ for every $z\in I$.
\end{proof}

\begin{lemma}
\label{MPdS:lambda_bound}
Assume $\im(\omega)>0$, $\mu^2\geq0$ and 
\begin{equation}
\im\rb{\bar\omega \lambda} > 0.
\end{equation}
Then, the only smooth  solution to the angular equation \eqref{MPdSdiff:Angular_ODE} is $S=0$.
\end{lemma}

\begin{proof}
We write the angular ODE as 
\begin{equation}
\frac{d}{d\chi}\rb{p_S(\chi) \frac{d}{d\chi} S(\chi)} + Q_S(\chi)S(\chi)=0,
\end{equation}
where 
\begin{equation}
\begin{split}
p_S(\chi) & = \chi  \rb{1-\chi ^2} \rb{1+a^2 \chi ^2+b^2 \rb{1-\chi ^2}}, \\
Q_S(\chi) &=\chi\Bigg(\lambda + \frac{\rb{1+a^2} \rb{a^2-b^2} \omega ^2\chi^2}{a^2 \chi ^2+b^2 \rb{1-\chi ^2}+1}-\frac{\rb{1+a^2} m^2\chi^2}{1-\chi ^2}\\
&\hspace{3cm}-\frac{\rb{1+b^2} n^2(1-\chi^2)}{\chi ^2}-\mu^2(a^2-b^2)\chi^2\Bigg).
\end{split}
\end{equation}
For a smooth angular mode, we have
\begin{equation}
p_S(\chi)\bar S(\chi)S'(\chi)
=
\begin{cases}
\mathcal{O}(\chi^{2|n|})&n\neq0,\\
\mathcal{O}(\chi)&n=0,
\end{cases}
\qquad (\chi\to0),
\end{equation}
as well as
\begin{equation}
p_S(\chi)\bar S(\chi)S'(\chi)
=
\begin{cases}
\mathcal{O}\left((1-\chi^2)^{|m|}\right)&m\neq0,\\
\mathcal{O}\left((1-\chi^2)^{1/2}\right)&m=0,
\end{cases}
\qquad (\chi\to1).
\end{equation}
Therefore,
\begin{equation}
\lim_{\chi\to0^+,1^-}
p_S(\chi)\bar S(\chi)S'(\chi)=0.
\end{equation}
Finally, under the assumptions above
\begin{equation}
\begin{aligned}
\im(\bar\omega Q_S) & = \chi\im(\bar\omega \lambda) + \im(\omega)\chi\Bigg[\frac{\rb{1+a^2} \rb{a^2-b^2}\chi^2 \abs{\omega} ^2}{a^2 \chi ^2+b^2 \rb{1-\chi ^2}+1} {+\mu^2(a^2-b^2)\chi^2}\\
& \hspace{3cm}+\frac{\rb{1+a^2} m^2\chi^2}{1-\chi ^2}+\frac{\rb{1+b^2} n^2(1-\chi^2)}{\chi ^2}\Bigg] > 0,\qquad  \chi\in(0,1).
\end{aligned}
\end{equation} 
Thus, all the hypotheses of Lemma~\ref{MPdS:Stability_Lemma} are satisfied with $I=(0,1)$, and the only solution to the angular ODE \eqref{MPdSdiff:Angular_ODE} is the trivial one.
\end{proof}

\subsubsection{Complex-frequency bounds}
\begin{proposition}[Standard bound on unstable frequencies]
\label{MPdS:P_without_hidden_symm}
Let $\mu\geq0$ and let $\lambda$ be a separation constant for which the angular equation
\eqref{MPdSdiff:Angular_ODE} admits a non-trivial smooth solution.
Assume that $\im(\omega)>0$ and 
\begin{equation}
\abs{\omega}\geq
\abs{m}\Omega^{(a)}_1
+\abs{n}\Omega^{(b)}_1.
\label{MPdS:First_bound}
\end{equation}
 Then the radial equation \eqref{MPdSdiff:Radial_ODE} admits no non-trivial solution satisfying the quasinormal-mode boundary conditions.
\end{proposition}

\begin{proof}
Let us write the radial equation \eqref{MPdSdiff:Radial_ODE} as
\begin{equation}
\frac{d}{dr_*}\rb{p_R(r)\frac{dR(r)}{dr_*}} + Q_R(r) R(r)=0,
\label{MPdS:Radial_ODE_SL}
\end{equation}
where
\begin{equation}
\begin{aligned}
p_R(r) & = \frac{(r^2+a^2)(r^2+b^2)}{r}, \\
Q_R(r) & = \frac{r}{(r^2+a^2)(r^2+b^2)}\Bigg\{\Delta(r^2)\Bigg[-\lambda+\frac{ \omega^{2} \rb{1+a^{2}}\rb{r^2+b^{2}}}{\rb{1-r^{2}}} \\
&\qquad -\frac{m^{2}\rb{r^2+b^{2}}\rb{1+a^{2}}}{r^{2}+a^{2}}-\frac{n^{2}\rb{r^2+a^{2}}\rb{1+b^{2}}}{r^{2}+b^{2}}-\mu^2(r^2+b^2)\Bigg]\\
&\qquad+2M\rb{r^{2}+a^{2}}\rb{r^{2}+b^{2}}\rb{1-r^{2}}\Sb{\frac{\omega}{1-r^{2}}-\frac{ma}{r^{2}+a^{2}}-\frac{nb}{r^{2}+b^{2}}}^{2}
\Bigg\}.
\end{aligned}
\label{MPdS:Radial_SL_coefficients}
\end{equation}
The asymptotic behaviours of the radial solutions are given in \eqref{MPdS:outer_horizon_BC} and \eqref{MPdS:cosmological_horizon_BC}. For $\im(\omega)>0$, the ingoing solution decays exponentially as $r_*\to-\infty$, while the outgoing solution decays exponentially as $r_*\to+\infty$. Since $p_R(r)$ is finite for $r\in[r_+,r_c]$, it follows that
\begin{equation}
\lim_{r_*\to\pm\infty} p_R(r)\bar R(r_*) \frac{d}{dr_*} R(r_*)=0.
\label{MPdS:vanishing_BC_proof}
\end{equation}
Now we estimate $\im(\bar\omega Q_R)$. The $\lambda$-dependent term is non-negative as a consequence of Lemma~\ref{MPdS:lambda_bound} and the assumption that  $\lambda$ is associated with a non-trivial smooth solution $S$. The $\mu$-dependent term is also non-negative, since $r\in[r_+,r_c]\subset(0,1)$. Dropping these non-negative terms gives
\begin{equation}
\begin{aligned}
\im\rb{\bar\omega Q_R} &> \frac{2Mr}{1-r^{2}}\Sb{\abs{\omega}^2-\rb{\frac{ma(1-r^2)}{r^{2}+a^{2}}+\frac{nb(1-r^2)}{r^{2}+b^{2}}}^2}\im(\omega).\\
\end{aligned}
\label{MPdS:positivity_proof}
\end{equation}
If the right-hand side is positive, then $\im\rb{\bar\omega Q_R}>0$ and Lemma~\ref{MPdS:Stability_Lemma} applies. A sufficient condition for this to happen can be found as follows. For $r\in(0,1)$ and $a,b>0$ the following inequality holds
\begin{equation}
\rb{\frac{ma(1-r^2)}{r^{2}+a^{2}}+\frac{nb(1-r^2)}{r^{2}+b^{2}}}^2 \leq \rb{\frac{\abs{m}a(1-r^2)}{r^{2}+a^{2}}+\frac{\abs{n}b(1-r^2)}{r^{2}+b^{2}}}^2.
\label{MPdS:TriangleIneq0}
\end{equation}
The coefficients of $\abs{m}$ and $\abs{n}$ are positive and they decrease as $r$ increases. Thus, they attain their maximum at $r=r_+$, giving
\begin{equation}
\rb{\frac{\abs{m}a(1-r^2)}{r^{2}+a^{2}}+\frac{\abs{n}b(1-r^2)}{r^{2}+b^{2}}}^2 \leq \rb{\frac{\abs{m}a(1-r_+^2)}{r_+^{2}+a^{2}}+\frac{\abs{n}b(1-r_+^2)}{r_+^{2}+b^{2}}}^2. 
\end{equation}
The right-hand side is the square of $\abs{m}\Omega^{(a)}_1 +\abs{n}\Omega^{(b)}_1$. Thus, a sufficient condition for the right-hand side of \eqref{MPdS:positivity_proof} to be non-negative is that 
\begin{equation}
\abs{\omega}^2 \geq \rb{\abs{m}\Omega^{(a)}_1 +\abs{n}\Omega^{(b)}_1}^2\geq\sup_{r\in(r_+,r_c)}\rb{\frac{ma(1-r^2)}{r^{2}+a^{2}}+\frac{nb(1-r^2)}{r^{2}+b^{2}}}^2.
\end{equation}
Under this condition, Lemma~\ref{MPdS:Stability_Lemma} can be applied, and the only solution satisfying the ingoing condition at $r=r_+$ and the outgoing condition at $r=r_c$ is the trivial one, $R=0$.
\end{proof}

\begin{corollary}[Standard bound for equal angular momenta]
\label{MPdS:P_without_hidden_symm_equal_momenta}
Let $\mu\geq 0$ , $a=b$, and  $\lambda$ be a separation constant for which the angular equation
\eqref{MPdSdiff:Angular_ODE} admits a non-trivial smooth solution.
Assume that $\im(\omega)>0$ and 
\begin{equation}
\abs{\omega}\geq\abs{m+n}\Omega_1,
\label{MPdS:First_bound_equal_momenta}
\end{equation}
where $\Omega_1=\Omega_1^{(a)}=\Omega_1^{(b)}$. Then, the radial equation
\eqref{MPdSdiff:Radial_ODE} admits no non-trivial solution satisfying the
ingoing boundary condition at $r=r_+$ and the outgoing boundary condition at
$r=r_c$. 
\end{corollary}
\begin{proof}
The proof is the same as that of Proposition~\ref{MPdS:P_without_hidden_symm},
except that the triangle inequality used in \eqref{MPdS:TriangleIneq0} is not needed. Indeed, when
$a=b$, the rotational term appearing in \eqref{MPdS:positivity_proof} becomes
\begin{equation}
\frac{ma(1-r^2)}{r^2+a^2}+\frac{na(1-r^2)}{r^2+a^2}
=\frac{a(1-r^2)}{r^2+a^2}(m+n).
\end{equation}
Since $a(1-r^2)/(r^2+a^2)$ decreases on $(r_+,r_c)$, its supremum is
$\Omega_1$. This gives the sharper bound
\eqref{MPdS:First_bound_equal_momenta} and the result follows.
\end{proof}

\subsubsection{Real-frequency bounds}

Let us now consider the real-frequency case. It is useful to define
\begin{equation}
 \kappa_j=m\Omega_j^{(a)}+n\Omega_j^{(b)},\qquad j=0,1,2,
 \label{MPdS:direct_real_kappa}
\end{equation}
with $\Omega_j$ defined in \eqref{MPdS:def_Omega}. Moreover,
for $x,y\in\mathbb R$, we use the convention
\begin{equation}
 \mathcal I(x,y)=
 \begin{cases}
 (\min\{x,y\},\max\{x,y\}),&x\neq y,\\
 \{x\},&x=y.
 \end{cases}
 \label{MPdS:real_interval}
\end{equation}

\begin{proposition}[Standard bound on real frequencies]
\label{MPdS:direct_real_frequency_bound}
Let $\omega\in\mathbb R$ and $\mu\geq 0$, and let $\lambda$
be a separation constant for which the angular equation
\eqref{MPdSdiff:Angular_ODE} admits a nontrivial smooth solution.
The radial equation \eqref{MPdSdiff:Radial_ODE} admits no nontrivial
solution satisfying the ingoing boundary condition at the event
horizon $r=r_+$ and the outgoing boundary condition at the
cosmological horizon $r=r_c$ if
\begin{equation}
 \omega\notin\mathcal I(\kappa_1,\kappa_2).
 \label{MPdS:direct_real_exclusion}
\end{equation}
In particular, for $a=b$ and $m+n\neq0$, no such solution exists if \footnote{See also \cite{Jorge:2014Greybody} for the corresponding scattering flux relation and
numerical studies of this interval for
massless scalar fields.}
\begin{equation}
\frac{\omega}{m+n}\notin (\Omega_2,\Omega_1)
 \qquad \Omega_j=\Omega_j^{(a)}=\Omega_j^{(b)},\quad j=1,2.
 \label{MPdS:direct_real_equal_bound}
\end{equation}
For $a=b$ and $m+n=0$, a solution can only exist when $m=n=0$ and $\omega=\mu=\lambda=0$. In this case, the solution is $R(r)=S(\chi)=1$. 
\end{proposition}
\begin{proof}
Multiplying the angular equation \eqref{MPdSdiff:Angular_ODE} by
$\overline S$ and integrating by parts, with the boundary terms
vanishing by smoothness at the rotation axes, gives
\begin{equation}
 \begin{aligned}
 \lambda\int_0^1\chi|S|^2 d\chi
 &=\int_0^1\chi(1-\chi^2)
   \bigl(1+a^2\chi^2+b^2(1-\chi^2)\bigr)|S'|^2 d\chi\\
 &\quad+\int_0^1\chi\Bigg[
   \frac{(1+a^2)m^2\chi^2}{1-\chi^2}
   +\frac{(1+b^2)n^2(1-\chi^2)}{\chi^2}\\
 &\qquad\qquad+\mu^2(a^2-b^2)\chi^2
   -\frac{(1+a^2)(a^2-b^2)\omega^2\chi^2}
   {1+a^2\chi^2+b^2(1-\chi^2)}\Bigg]|S|^2 d\chi.
 \end{aligned}
 \label{MPdS:direct_real_angular_identity}
\end{equation}
The right-hand side is real. Since $S\not\equiv0$,
$\int_0^1\chi|S|^2 d\chi>0$, and hence $\lambda\in\mathbb R$.
We use the original radial equation in the form
\eqref{MPdS:Radial_ODE_SL}, with the real coefficients $p_R,Q_R$
given by \eqref{MPdS:Radial_SL_coefficients}. The current
\begin{equation}
 J_R=\im\left(p_R\overline R\frac{dR}{dr_*}\right)
 \label{MPdS:direct_real_current}
\end{equation}
is constant, because \eqref{MPdS:Radial_ODE_SL} gives
\begin{equation}
 \begin{aligned}
 \frac{dJ_R}{dr_*}
 &=\im\left[
 p_R\left|\frac{dR}{dr_*}\right|^2-Q_R|R|^2
 \right]=0.
 \end{aligned}
 \label{MPdS:direct_real_current_conservation}
\end{equation}
For a fixed nontrivial mode, let $A_1,A_2\in\mathbb C\setminus\{0\}$
denote its ingoing amplitude at the outer horizon and its outgoing
amplitude at the cosmological horizon, respectively. The local
Frobenius expansions implementing \eqref{MPdS:outer_horizon_BC} and
\eqref{MPdS:cosmological_horizon_BC} are \begin{equation}
 \begin{aligned}
 R(r_*)&=A_1\re^{-\ri(\omega-\kappa_1)r_*}
          \bigl(1+\mathcal{O}(r-r_+)\bigr),
 &&r_*\to-\infty,\\
 R(r_*)&=A_2\re^{+\ri(\omega-\kappa_2)r_*}
          \bigl(1+\mathcal{O}(r_c-r)\bigr),
 &&r_*\to+\infty.
 \end{aligned}
 \label{MPdS:direct_real_horizon_amplitudes}
\end{equation}
 Using these expansions and their
derivatives in \eqref{MPdS:direct_real_current}, we obtain
\begin{equation}
 \begin{aligned}
 J_R(-\infty)
 &=-p_R(r_+)(\omega-\kappa_1)|A_1|^2,\\
 J_R(+\infty)
 &=p_R(r_c)(\omega-\kappa_2)|A_2|^2.
 \end{aligned}
 \label{MPdS:direct_real_horizon_currents}
\end{equation}
Conservation of the current \eqref{MPdS:direct_real_current} therefore
implies
\begin{equation}
 p_R(r_+)(\omega-\kappa_1)|A_1|^2
 +p_R(r_c)(\omega-\kappa_2)|A_2|^2=0.
 \label{MPdS:direct_real_flux_identity}
\end{equation}
Both weights $p_R(r_+)|A_1|^2$ and $p_R(r_c)|A_2|^2$ are strictly
positive. Thus the two frequency factors in
\eqref{MPdS:direct_real_flux_identity} must have opposite signs or
both vanish. In either case, $\omega\in\mathcal I(\kappa_1,\kappa_2)$
by \eqref{MPdS:real_interval}, which proves the claimed non-existence
under \eqref{MPdS:direct_real_exclusion}.

Finally, when $a=b$, we have $\kappa_j=(m+n)\Omega_j$ for $j=1,2$,
with $\Omega_2<\Omega_1$. For $m+n\neq0$, the condition
$\omega\in\mathcal I(\kappa_1,\kappa_2)$ is equivalent to
$\Omega_2<\omega/(m+n)<\Omega_1$, which rules out
\eqref{MPdS:direct_real_equal_bound}. For $m+n=0$, we have
$\mathcal I(\kappa_1,\kappa_2)=\{0\}$, so only $\omega=0$ is not
excluded by this argument. In this particular case, equation \eqref{MPdS:direct_real_angular_identity} simplifies to
\begin{equation}
 \begin{aligned}
 \lambda\int_0^1\chi|S|^2 d\chi
 =(1+a^2)\int_0^1\Bigg[&
 \chi(1-\chi^2)|S'|^2
 +\frac{m^2\chi^3}{1-\chi^2}|S|^2+\frac{m^2(1-\chi^2)}{\chi}|S|^2\Bigg] d\chi\geq0.
 \end{aligned}
\end{equation}
Thus $\lambda\geq0$. The radial equation \eqref{MPdSdiff:Radial_ODE} now reads
\begin{equation}
 \frac{d}{dr}\left(\frac{\Delta(r^2)}r\frac{dR}{dr}\right)
 -r\left[\lambda+2(1+a^2)m^2+\mu^2(r^2+a^2)\right]R=0.
\end{equation}
According to Convention~\ref{MPdS:def_in_out_conditions}, since the exponents vanish at both boundaries, the ingoing and outgoing boundary conditions select the regular solutions $R(r)=A_1(1+\mathcal{O}(r-r_+))$ and $R(r)=A_2(1+\mathcal{O}(r_c-r))$. Multiplying the radial ODE by $\overline R$ and integrating by parts, using the boundary conditions to eliminate the boundary term yields
\begin{equation}
 \begin{aligned}
 0={}&-\int_{r_+}^{r_c}\frac{\Delta(r^2)}r|R'|^2 dr\\
 &-\int_{r_+}^{r_c}r
 \left[\lambda+2(1+a^2)m^2+\mu^2(r^2+a^2)\right]|R|^2 dr.
 \end{aligned}
\end{equation}
Both integrands are nonnegative, and unless $m=\mu=\lambda=0$, the coefficient of $|R|^2$ in the second integral is strictly positive, forcing $R\equiv0$. If $m=\mu=\lambda=0$, it is immediate that both the radial and the angular equations are solved by the constant solutions $R(r)=S(\chi)=1$.
\end{proof}

\subsection{SW mass symmetry and the isospectral problem}\label{sec:mass_PM}

We now apply the mass-permutation mechanism \cite{Aminov:2020yma,Hatsuda:2020iql,Casals:2021ugr} described in the Introduction to construct an isospectral partner of the radial equation \eqref{MPdSdiff:Radial_ODE} for five-dimensional Myers--Perry--de Sitter black holes. This isospectrality allows us to establish the absence of modes with $\im(\omega)\geq0$ in a larger region of parameter space.

Let $E,a_0,a_1,a_2,a_\infty\in\mb C$ and $t\in(1,\infty)$. The Heun equation reads
\begin{equation}\begin{aligned}
\frac{d^2}{dz^2}\psi(z)&+\Bigg(\sum_{i=0}^2\frac{\tfrac{1}{4}-a_i^2}{\rb{z-z_i}^2}+\frac{\tfrac{1}{4}-a_\infty^2-\sum_{i=0}^2\rb{\tfrac{1}{4}-a_i^2}}{z\rb{z-1}} \\ 
&+\frac{1}{z\rb{z-1}\rb{z-t}}\rb{tE+\frac{a_1^2-a_0^2}{2}+\frac{\rb{2t-1}\rb{a_2^2-a_\infty^2}}{2}-\frac{t-1}{4}}\Bigg)\psi(z)=0,
\end{aligned}
\label{MPdS:Heun}
\end{equation}
where $z_0=0$, $z_1=1$, and $z_2=t$. The Heun equation also arises in the context of supersymmetric gauge theories as the quantisation of the SW curve associated with four-dimensional $\mathcal{N}=2$ $SU(2)$ SQCD gauge theory with $N_f=4$ fundamental hypermultiplets.  In this setting, we often refer to \eqref{MPdS:Heun} as the quantum SW curve and the parameters $a_i$ are related to the hypermultiplet masses $m_i$ through\footnote{Note that $E$ in \eqref{MPdS:Heun} is not directly identified with the Coulomb-branch modulus $u$. The relation is $E=\frac{t-1}{t}\left(u+\frac14\right) -\frac{a_1^2-a_0^2+(2t-1)(a_2^2-a_\infty^2)}{2t}.$ This choice of parametrisation makes explicit the contribution of the $U(1)$  factor, which is not invariant under permutations of the hypermultiplet masses. Strictly speaking, this could already be achieved by introducing $\tilde u=-u+a_2^2+a_0^2 +2\left(\frac12+a_1\right)\left(\frac12+a_2\right)\frac{t}{1-t}$. The parameters $\tilde u$ and $E$ are related by a $t$-dependent rescaling and additional terms that are symmetric under mass
permutations. These differences therefore do not affect the mass-permutation symmetry. Since we follow \cite{Casals:2021ugr}
for several proofs, we adopt their convention and use $E$.
}
\begin{equation}
\begin{aligned}
a_0 &= \frac{m_2-m_1}{2}, \qquad
a_1 = \frac{m_1+m_2}{2},\\
a_2 &= \frac{m_3+m_4}{2}, \qquad
a_\infty = \frac{m_3-m_4}{2}.
\end{aligned}
\label{MPdS:am_rel}
\end{equation}

\begin{lemma}
The radial equation \eqref{MPdSdiff:Radial_ODE} can be written as a Heun equation \eqref{MPdS:Heun} using the coordinates
\begin{equation}
z = \frac{\rho-\rho_0}{\rho_1-\rho_0}, \qquad \rho = r^2, \qquad t=\frac{\rho_2-\rho_0}{\rho_1-\rho_0},
\label{MPdS:Change_of_var_Heun}
\end{equation}
with the parameters defined by the following relations
\begin{equation}
\begin{aligned}
a_j &= \ri\gamma_j\rb{\omega - m \Omega^{(a)}_j- n \Omega^{(b)}_j} \qquad (j=0,1,2),\\
a_\infty &= \sqrt{1-\frac{\mu^2}{4}},\qquad  {\rm with }\quad a_\infty \in 
\begin{cases}
    \mb R_{\geq 0} \qquad \text{for }\ \mu^2\leq 4\\
    \ri\mb R_{> 0}  \qquad \text{for }\ \mu^2 > 4\\
\end{cases}\\
E&=\frac{1}{2t}\Bigg[a_1^2-a_0^2+(2t-1)\left(a_2^2+a_\infty^2\right)+\frac{t-1}{2} \\
& \hspace{1cm}+\frac{\lambda+(1+a^2)(\omega^2+m^2)+(1+b^2)n^2+2(\rho_0+\rho_1-2\rho_2)+\mu^2(\rho_2+b^2)}{2(\rho_1-\rho_0)}\Bigg],
\end{aligned}
\label{MPdS:dict}
\end{equation}
where $\Omega_j^{(\alpha)}$ are defined in \eqref{MPdS:def_Omega}, and we introduced
\begin{equation}
\gamma_j = \frac{(\rho_j+a^2)(\rho_j+b^2)}
{2\sqrt{\rho_j}\abs{\Delta'(\rho_j)}}\qquad \rb{j=0,1,2}.
\label{MPdS:Def_Omega_Gamma}
\end{equation}
Finally, the boundary conditions \eqref{MPdS:outer_horizon_BC} and \eqref{MPdS:cosmological_horizon_BC} become, respectively 
\begin{equation}
\begin{aligned}
\psi(z)&\propto (z-1)^{\frac{1}{2}-a_1}\rb{1+ \mathcal{O}(z-1)}, &\qquad& (z\to1),\\
\psi(z)&\propto (t-z)^{\frac{1}{2}-a_2}\rb{1+ \mathcal{O}(t-z)}, &\qquad& (z\to t).
\end{aligned}
\label{MPdS:zBC}
\end{equation}
\end{lemma}
\begin{proof}
Substituting 
\begin{equation}
R(r) = \frac{1}{\sqrt{\Delta(r^2)}}\psi(z)
\end{equation}
into \eqref{MPdSdiff:Radial_ODE} and performing the change of variables \eqref{MPdS:Change_of_var_Heun} yields \eqref{MPdS:Heun} with dictionary \eqref{MPdS:dict}. 
\end{proof}

We can therefore map the radial equation governing QNMs to the quantum SW curve of $\mathcal N =2$ $SU(2)$ SQCD with $N_f=4$ fundamental hypermultiplets. A remarkable feature of this spectral problem is that, although the quantum SW curve itself is not invariant under the exchange of $m_2$ and $m_3$, its spectrum, defined by imposing the QNM boundary conditions in Definition~\ref{def:qnmPM}, remains unchanged. 
From the gauge-theory perspective, this isospectrality follows from the invariance of the NS free energy under mass permutations, together with the fact that the QNM quantisation condition can be expressed in terms of this free energy \cite{Aminov:2020yma}.\footnote{We will show an example of how this works  in Section~\ref{sec:rche-dche}.} Such hidden spectral symmetry was rigorously established   in \cite{Casals:2021ugr}. Even though physically we expect this isospectrality to hold for any values of the parameters, the rigorous proof of isospectrality provided in \cite[Prop.~3.8]{Casals:2021ugr} holds provided 
\begin{equation}
\begin{aligned}
\Re(m_{i_1}+m_{i_2}-1)&<0 \qquad {\rm if} \; \im (m_{i_1}+m_{i_2})=0,\\ 
\Re(m_{i_3}+m_{i_4}-1)&<0 \qquad {\rm if} \; \im (m_{i_3}+m_{i_4})=0,\\ 
\end{aligned}
\label{MPdS:Bound_Re_a_i}
\end{equation}
for both $(i_1,i_2,i_3,i_4)=(1,2,3,4)$ and $(i_1,i_2,i_3,i_4)=(1,3,2,4)$, corresponding to the original problem and to the problem obtained by exchanging $m_2\leftrightarrow m_3$. Moreover \cite[Prop.~3.8]{Casals:2021ugr} also requires the additional non-degeneracy condition

\begin{equation}
\sum_{i=1}^4 m_i \neq N, \qquad \forall N\in \mb Z_{\geq 2}.
\label{MPdS:Inequality_sum_a1_a2}
\end{equation}
For the original ordering $(i_1,i_2,i_3,i_4)=(1,2,3,4)$, rewriting the conditions \eqref{MPdS:Bound_Re_a_i} in terms of $a_i$ using \eqref{MPdS:am_rel} gives
\begin{equation}
    \im(\omega)>- \frac{1}{2\gamma_i}, \qquad {\rm if}\;\Re(\omega) = m\Omega_i^{(a)}+n \Omega_i^{(b)}, \qquad \text{for } i=1,2.
    \label{MPdS:Isosp_condition_1}
\end{equation}
After exchanging $m_2$ and $m_3$, these conditions read for any $\mu\geq 0$
\begin{equation}
\begin{aligned}
    \im(\omega)&>- \frac{1-\Re a_\infty}{-\gamma_0+\gamma_1+\gamma_2} &\qquad {\rm if}\;\Re(\omega) = m \tilde\Omega_1^{(a)}+n \tilde\Omega_1^{(b)} -\frac{\im (a_\infty)}{-\gamma_0+\gamma_1+\gamma_2},\\
    \im(\omega)&>- \frac{1+\Re a_\infty}{\gamma_0+\gamma_1+\gamma_2}&\qquad {\rm if}\;\Re(\omega) = m \tilde\Omega_2^{(a)}+n \tilde\Omega_2^{(b)}+\frac{\im(a_\infty)}{+\gamma_0+\gamma_1+\gamma_2},
    \label{MPdS:Isosp_condition_2}
\end{aligned}
\end{equation}
where 
\begin{equation}
    \tilde\Omega_1^{(\alpha)}=\frac{-\gamma_0\Omega_0^{(\alpha)}+\gamma_1\Omega_1^{(\alpha)}+\gamma_2\Omega_2^{(\alpha)}}{-\gamma_0+\gamma_1+\gamma_2},
    \qquad    \tilde\Omega_2^{(\alpha)}=\frac{\gamma_0\Omega_0^{(\alpha)}+\gamma_1\Omega_1^{(\alpha)}+\gamma_2\Omega_2^{(\alpha)}}{\gamma_0+\gamma_1+\gamma_2}.
\end{equation}
Finally, condition \eqref{MPdS:Inequality_sum_a1_a2} excludes a discrete set of points which can be expressed analytically and is invariant under mass exchanges
\begin{equation}
    \omega\neq \frac{\gamma_1\kappa_1 + \gamma_2\kappa_2}{\gamma_1+\gamma_2}-\frac{\ri N}{2(\gamma_1+\gamma_2)}\qquad \text{for }N\geq2.
    \label{MPdS:Isosp_condition_3}
\end{equation}
Thus, under these conditions, the proof of \cite{Casals:2021ugr} applies. Notice that the excluded half-lines and discrete points lie  in the lower half of the $\omega$-plane for $\mu>0$, and hence do not affect the mode-stability analysis. 

We stress nevertheless  that these exclusions arise from the hypotheses of \cite[Prop.~3.8]{Casals:2021ugr} not from the SW approach.  We expect that an argument analogous to the one developed for the CHE in Appendix~\ref{app:iso_CHE} would establish isospectrality under the weaker conditions
\begin{equation}
m_{i_1}+m_{i_2}\notin\mathbb Z_{>0},\qquad
m_{i_3}+m_{i_4}\notin\mathbb Z_{>0},
\end{equation}
for both orderings $(i_1,i_2,i_3,i_4)=(1,2,3,4)$ and $(i_1,i_2,i_3,i_4)=(1,3,2,4)$, while retaining \eqref{MPdS:Inequality_sum_a1_a2}. However, since the hypotheses stated in \cite[Prop.~3.8]{Casals:2021ugr} suffice for our purposes, we do not pursue this extension here.

\begin{figure}[tbp]
 \centering
 \includegraphics[width=0.5 \textwidth]{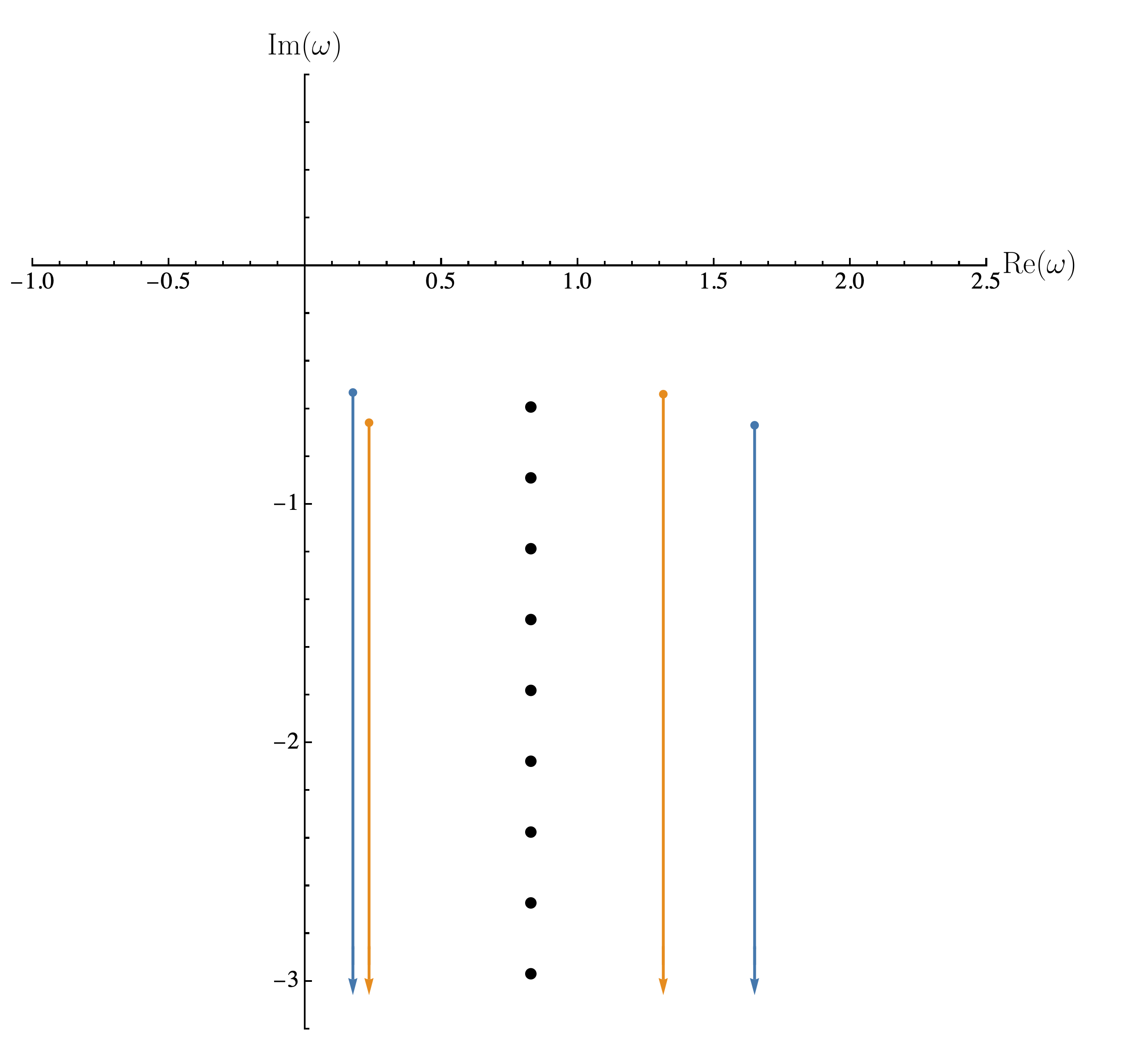}
 \caption{
 Frequency sets excluded from the rigorous proof of \cite{Casals:2021ugr},
in the complex $\omega$ plane, for $a=1/4$, $b=1/5$, $M=3/25$, $\mu=2$ and $m=n=1$. The blue and orange lines represent the vertical half-lines excluded by \eqref{MPdS:Isosp_condition_1} and \eqref{MPdS:Isosp_condition_2}, respectively, before and after the exchange $m_2\leftrightarrow m_3$. The coloured markers indicate their included finite endpoints. Black points are the discrete frequencies excluded by \eqref{MPdS:Isosp_condition_3}, with integer $N\geq2$.} 

 \label{MPdS:fig_excluded_lines} 
\end{figure}

\begin{definition}[Tortoise coordinate II]
\label{MPdS:def:Tortoise_coord_II}
For the isospectral problem, it is convenient to introduce a second tortoise coordinate $z_*$, defined by
\begin{equation}
\frac{d}{dz_*} = z(z-1)(t-z) \frac{d}{dz}, \qquad z_{*}(z_{\rm ref})=0,
\label{MPdS:Tortoise_Coord_II}
\end{equation}
where $z_{\rm ref}$ is an arbitrary value in $(1,t)$. This coordinate differs from the tortoise coordinate I of Definition~\ref{MPdS:def:Tortoise_coord}. It is an auxiliary coordinate adapted to the variable $z$ and allows us to write the isospectral equation below in a convenient Schr\"odinger form. With these conventions, the outer horizon and the cosmological horizon are mapped to $z_*\to-\infty$ and $z_*\to+\infty$, respectively.
\end{definition}

\begin{proposition}[Isospectral problem]
\label{MPdS:P_Isospectrality} Assume that the conditions \eqref{MPdS:Isosp_condition_1}, \eqref{MPdS:Isosp_condition_2} and \eqref{MPdS:Isosp_condition_3} are satisfied. The spectrum of the radial equation \eqref{MPdSdiff:Radial_ODE} with boundary conditions \eqref{MPdS:outer_horizon_BC} and \eqref{MPdS:cosmological_horizon_BC} coincides with that of the ODE
\begin{equation}
\frac{d^2}{dz_*^{2}}\phi(z) +  Q(z)  \phi(z) =0 ,
\label{MPdS:Isospectral_Eq}
\end{equation}
where $Q(z)$ reads 
\begin{equation}
\begin{split}
Q(z) = &
-\left[\tilde a_2z(z-1)+\tilde a_1z(t-z)+\tilde a_0(t-z)(z-1)\right]^2\\
&-(t-z)(z-1)z\Sb{\left(a_\infty^2+\frac12\right)(2z-1)-2a_\infty\left(a_2(t-z)+a_1(z-1)+a_0z\right)}\\
&-\frac{(t-z)(z-1)z}{4(\rho_1-\rho_0)}\Big(\lambda+(1+a^2)(\omega^2+m^2)+(1+b^2)n^2\\
& \hspace{6cm}+2(\rho_0+\rho_1-2\rho_2)+\mu^2(\rho_2+b^2)\Big),
\end{split}
\label{MPdS:Transformed_Q}
\end{equation}
with
\begin{equation}
\begin{aligned}
\tilde a_0 &= \frac{a_0-a_1+a_2+a_\infty}{2}, & \tilde a_1 &= \frac{-a_0+a_1+a_2+a_\infty}{2}, \\
\tilde a_2 &= \frac{+a_0+a_1+a_2-a_\infty}{2}, & \tilde a_\infty &= \frac{+a_0+a_1-a_2+a_\infty}{2}~.
\end{aligned}
\label{MPdS:Transformed_a_i}
\end{equation}
Moreover, the boundary conditions on $\phi(z)$ select the local Frobenius solutions with the following asymptotics
\begin{equation}
\begin{aligned}
\phi(z)&\propto (z-1)^{-\tilde a_1}\rb{1+ \mathcal{O}(z-1)}, &\qquad& (z\to1),\\
\phi(z)&\propto (t-z)^{-\tilde a_2}\rb{1+ \mathcal{O}(t-z)}, &\qquad& (z\to t).
\end{aligned}
\label{MPdS:zBCt}
\end{equation}

\end{proposition}
\begin{proof}
The conditions \eqref{MPdS:Isosp_condition_1}, \eqref{MPdS:Isosp_condition_2} and \eqref{MPdS:Isosp_condition_3} ensure that Proposition 3.8 of \cite{Casals:2021ugr} applies. As a consequence of this proposition, the spectrum of \eqref{MPdS:Heun} is determined by a condition symmetric under exchange of any pair of masses, and the same is true for the mass-exchanged problem. Thus, exchanging $m_2$ and $m_3$ gives an isospectral problem. Note that the masses must be exchanged not only in the differential equations, but also in the boundary conditions. The isospectral equation \eqref{MPdS:Isospectral_Eq} and the boundary conditions \eqref{MPdS:zBCt} then follow from the transformation
\begin{equation}
 \phi(z) = \frac{1}{\sqrt{z(z-1)(t-z)}} \psi(z),
\end{equation}
where $\psi(z)$ denotes a solution of the mass-exchanged Heun equation.
\end{proof}

\subsection{New mode-stability bounds}

The remarkable observation of \cite{Casals:2021ugr} is that  mass symmetries can provide alternative proofs of black-hole mode stability and improve bounds on the stability region. Here we extend the four-dimensional Kerr-de Sitter analysis of \cite{Casals:2021ugr} to scalar perturbations of five-dimensional Myers-Perry-de Sitter black holes.

\subsubsection{Complex-frequency bounds}
From the isospectrality established above, we  derive the following bound.
\begin{theorem}[New bound on unstable frequencies]
\label{MPdS:MainThm}
Let $\lambda$ be a separation constant for which the angular equation
\eqref{MPdSdiff:Angular_ODE} admits a non-trivial smooth solution.
Assume that $\im(\omega)>0$, $\mu=2$, and
\begin{equation}
\abs{\omega} \geq \abs{m}\rb{\frac{\gamma_0\Omega^{(a)}_0 + \gamma_1\Omega^{(a)}_1 + \gamma_2\Omega^{(a)}_2}{\gamma_0+\gamma_1+\gamma_2}}+\abs{n}\rb{\frac{\gamma_0\Omega^{(b)}_0 + \gamma_1\Omega^{(b)}_1 + \gamma_2\Omega^{(b)}_2}{\gamma_0+\gamma_1+\gamma_2}}.
\label{MPdS:Improved_bound}
\end{equation}
Then, the radial equation \eqref{MPdSdiff:Radial_ODE} admits no non-trivial
solution satisfying the ingoing boundary condition at $r=r_+$ and the
outgoing boundary condition at $r=r_c$. 
\end{theorem}
\begin{proof}

By hypothesis, the angular ODE admits a non-trivial smooth solution $S\not\equiv0$. Lemma~\ref{MPdS:lambda_bound} therefore implies that $\im(\bar\omega\lambda)\leq0$. For $\mu^2\geq0$ and $\im(\omega)>0$, the conditions \eqref{MPdS:Isosp_condition_1}, \eqref{MPdS:Isosp_condition_2} and \eqref{MPdS:Isosp_condition_3} are automatically satisfied. Indeed, in \eqref{MPdS:Isosp_condition_1} and \eqref{MPdS:Isosp_condition_2} we have
\begin{equation}
    - \frac{1-\Re a_\infty}{-\gamma_0+\gamma_1+\gamma_2}\leq0, \qquad
    - \frac{1+\Re a_\infty}{\gamma_0+\gamma_1+\gamma_2}\leq0,
\end{equation}
where we used $\gamma_1>\gamma_0$ (see Lemma~\ref{AMPdS:gamma_omega_ineq}) and $\Re(a_\infty)\leq1$, which follows from its definition \eqref{MPdS:dict} for $\mu^2\geq0$. Thus, the four excluded half-lines all lie in the lower half-plane, and for $\mu=0$ only one real value of the frequency is excluded. The condition  \eqref{MPdS:Isosp_condition_3} is satisfied since all these points have negative imaginary part. Hence, we can apply Proposition~\ref{MPdS:P_Isospectrality}. We show that, under the assumptions of the theorem, there are no non-trivial solutions to equation \eqref{MPdS:Isospectral_Eq} with boundary conditions \eqref{MPdS:zBCt}. Once this is established, Proposition~\ref{MPdS:P_Isospectrality} implies that the radial equation \eqref{MPdSdiff:Radial_ODE} admits no non-trivial solution satisfying the ingoing and outgoing boundary conditions, which proves the claim.
To this end, we apply Lemma~\ref{MPdS:Stability_Lemma} to \eqref{MPdS:Isospectral_Eq}. Let us consider $\im(\bar\omega Q(z))$, with $Q$ defined in \eqref{MPdS:Transformed_Q}. Since $a_\infty^2\in\mb R$, we have
\begin{equation}
\begin{aligned}
\im\rb{\bar\omega Q(z)}
=&-\im\Sb{\rb{\tilde a_2z(z-1)+\tilde a_1z(t-z)+\tilde a_0(t-z)(z-1)}^2\bar\omega }\\
&-\frac{D(z)}{4(\rho_1-\rho_0)}\im(\omega)\Big[(1+a^2)\abs{\omega}^2-(1+a^2)m^2-(1+b^2)n^2\\
&\hspace{3.5cm}-2(\rho_0+\rho_1-2\rho_2)-\mu^2(\rho_2+b^2)\Big]\\
&+D(z)\im(\omega)\rb{a_\infty^2+\frac{1}{2}}(2z-1)-\frac{D(z)}{4(\rho_1-\rho_0)}\im\rb{\bar\omega\lambda}\\
&+2D(z)\sum_{i=0}^2\gamma_i\abs{z-z_i}\Big[\abs{\omega}^2\Re(a_\infty)-\kappa_i\Re\rb{a_\infty\bar\omega}\Big],
\end{aligned}
\label{MPdS:Im_omega_Q}
\end{equation}
where $z_0=0$, $z_1=1$ and $z_2=t$. The quantities $\kappa_i$ are defined in \eqref{MPdS:direct_real_kappa}, and we introduced
\begin{equation}
    D(z) = z(z-1)(t-z),
\end{equation}
with $D(z)\geq0$ for $z\in[1,t]$. Note that, for arbitrary $\mu$, the linear terms in $a_\infty$ do not have a definite sign, making it difficult to find a good estimate. A nice simplification occurs when $\mu=2$, i.e. $a_\infty=0$, and these terms vanish. In this case, dropping the non-negative terms, some of which are strictly positive for $z\in(1,t)$, gives 
\begin{equation}
\begin{split}
\im(\bar\omega Q(z)) > &-\im\Sb{\rb{\tilde a_2z(z-1)+\tilde a_1 z (t-z) + \tilde a_0 (t-z)(z-1)}^2\bar\omega}\\
&- \im(\omega) \frac{D(z)(1+a^2)\abs{\omega}^2 }{4(\rho_1-\rho_0)}.
\label{eq:5ddSineq1}
\end{split}
\end{equation}
Lemma~\ref{AMPdS:main_inequality_lemma}, together with the strict estimate in the proof of Lemma~\ref{AMPdS:intermediate_lemma}, implies that the right-hand side is positive for $z\in(1,t)$ whenever \eqref{MPdS:Improved_bound} holds. It remains to verify the boundary condition \eqref{MPdS:Vanishing_boundary} required by Lemma~\ref{MPdS:Stability_Lemma}. The boundary conditions \eqref{MPdS:zBCt} yield
\begin{equation}
\lim_{z\to1}\bar\phi(z) \frac{d}{dz_*} \phi(z)=\lim_{z\to1}z(z-1)(t-z)\bar\phi(z) \frac{d}{dz} \phi(z)= c_1 \lim_{z\to1}(z-1)^{-2\Re(\tilde a_1)},
\end{equation}
and similarly
\begin{equation}
\lim_{z\to t}\bar\phi(z) \frac{d}{dz_*} \phi(z)=c_t \lim_{z\to t}(t-z)^{-2\Re(\tilde a_2)},
\end{equation}
for $c_1,c_t\in \mb C$. Both limits vanish if $\Re(\tilde a_1)$ and $\Re(\tilde a_2)$ are negative, which is the case since
 \begin{equation}
 \begin{aligned}
 2\Re(\tilde a_1) &= -\im(\omega)(-\gamma_0+\gamma_1+\gamma_2)<0,\\ 
 2\Re(\tilde a_2) &= -\im(\omega)(+\gamma_0+\gamma_1+\gamma_2)<0,\\ 
 \end{aligned}
 \end{equation}
 where the inequalities follow from $\gamma_1>\gamma_0$, proved in Lemma~\ref{AMPdS:gamma_omega_ineq}. Thus, Lemma~\ref{MPdS:Stability_Lemma} applies, showing that the only solution to \eqref{MPdS:Isospectral_Eq} with $\im(\omega)>0$ and \eqref{MPdS:Improved_bound} is the trivial one.

\end{proof}

\begin{figure}[tbp]
 \centering
 \includegraphics[width=0.8 \textwidth]{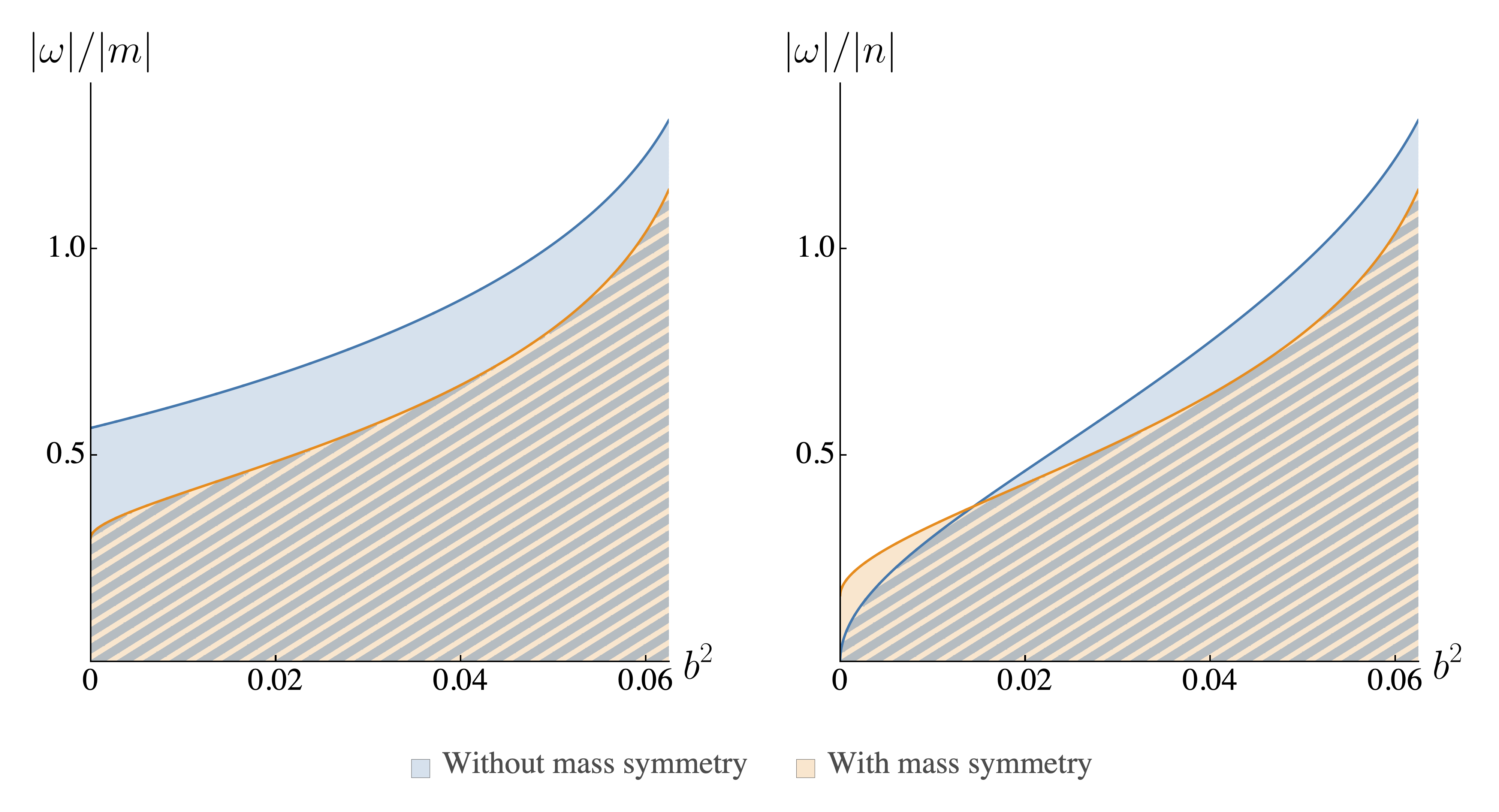}
\caption{Comparison of the complex-frequency bounds of Proposition~\ref{MPdS:P_without_hidden_symm} and Theorem~\ref{MPdS:MainThm} for $\im(\omega)>0$, $a=1/4$, $M=3/25$ and $\mu=2$, as functions of $b^2$. The left panel shows $\abs\omega/\abs m$ for $n=0$, $m\neq0$, while the right panel shows $\abs\omega/\abs n$ for $m=0$ and $n\neq0$. Blue curves are the direct thresholds $\Omega_1^{(\alpha)}$, and orange curves are the mass-symmetry thresholds $\sum_{j=0}^2\gamma_j\Omega_j^{(\alpha)}/\sum_{j=0}^2\gamma_j$, with $\alpha=a$ (left) and $\alpha=b$ (right).
The mass-symmetry argument (Theorem~\ref{MPdS:MainThm}) rules out the existence of unstable modes in the region above the orange curves, whereas without exploiting SW mass symmetry, unstable modes can only be excluded in the region above the blue curves (Proposition~\ref{MPdS:P_without_hidden_symm}).
}
 \label{MPdS:fig_comparison_different_momenta} 
\end{figure}

\begin{remark}[Comparison with Proposition~\ref{MPdS:P_without_hidden_symm}]
\label{MPdS:comparison_remark}
Lemma~\ref{AMPdS:complex_comparison_lemma} gives the following inequalities
\begin{equation}
\Omega^{(a)}_1>\frac{\gamma_0\Omega_0^{(a)} + \gamma_1\Omega_1^{(a)} + \gamma_2\Omega_2^{(a)}}{\gamma_0+\gamma_1+\gamma_2},
\label{MPdS:bound_comparison}
\end{equation}
and
\begin{equation}
\Omega^{(b)}_1>\frac{\gamma_0\Omega_0^{(b)} + \gamma_1\Omega_1^{(b)} + \gamma_2\Omega_2^{(b)}}{\gamma_0+\gamma_1+\gamma_2}, \qquad \text{if } \;\rho_1< \frac{b^2}{a^2}.
\label{MPdS:bound_comparison_b}
\end{equation}
Thus, if $\rho_1<b^2/a^2$, the inequality \eqref{MPdS:Improved_bound} excludes a larger set of frequencies than the bound \eqref{MPdS:First_bound}. On the other hand, for $\rho_1 > b^2/a^2$, one can show the new bound is stronger if
\begin{equation}
\abs m > \abs n \frac{(1+b^2)(\rho_1+a^2)(a\sqrt{\rho_1}-b)}
     {(1+a^2)(\rho_1+b^2)(a-b\sqrt{\rho_1})}.
\end{equation}
The comparison condition above follows from \eqref{AMPdS:upper_endpoint_difference} in the proof of Lemma~\ref{AMPdS:complex_comparison_lemma}. Finally, when $\rho_1=b^2/a^2$, the new bound is stronger for $m\neq0$, and it is the same as the old one for $m=0$.
Figure~\ref{MPdS:fig_comparison_different_momenta} compares these coefficients at different values of $b$ while keeping $a,M$ fixed.
\end{remark}

\begin{corollary}[Equal-angular-momenta: new bound]
\label{MPdS:MainThm_equal_momenta}
Let $a=b$, and let $\lambda$ be a separation constant for which the angular
equation \eqref{MPdSdiff:Angular_ODE} admits a non-trivial smooth solution.
Assume that $\im(\omega)>0$, $\mu=2$, and 
\begin{equation}
\abs{\omega} \geq \abs{m+n}\rb{\frac{\gamma_0\Omega_0 + \gamma_1\Omega_1 + \gamma_2\Omega_2}{\gamma_0+\gamma_1+\gamma_2}},
\label{MPdS:Improved_bound_equal_momenta}
\end{equation}
where $\Omega_i=\Omega_i^{(a)}=\Omega_i^{(b)}$. Then, the radial equation
\eqref{MPdSdiff:Radial_ODE} admits no non-trivial solution satisfying the
ingoing boundary condition at $r=r_+$ and the outgoing boundary condition at
$r=r_c$.
\end{corollary}
\begin{proof}
The proof is the same as that of Theorem~\ref{MPdS:MainThm}, except that the
triangle inequality \eqref{AMPdS:triangle_ineq} is not needed. When $a=b$, one
has $B_a(z)=B_b(z)=:B(z)$, and hence
\begin{equation}
\abs{mB_a(z)+nB_b(z)}=\abs{m+n}\abs{B(z)}.
\end{equation}
By contrast, direct specialisation of \eqref{MPdS:Improved_bound} would instead give the
weaker coefficient $\abs m+\abs n$.
\end{proof}

\begin{figure}[tbp]
 \centering
 \includegraphics[width=0.4 \textwidth]{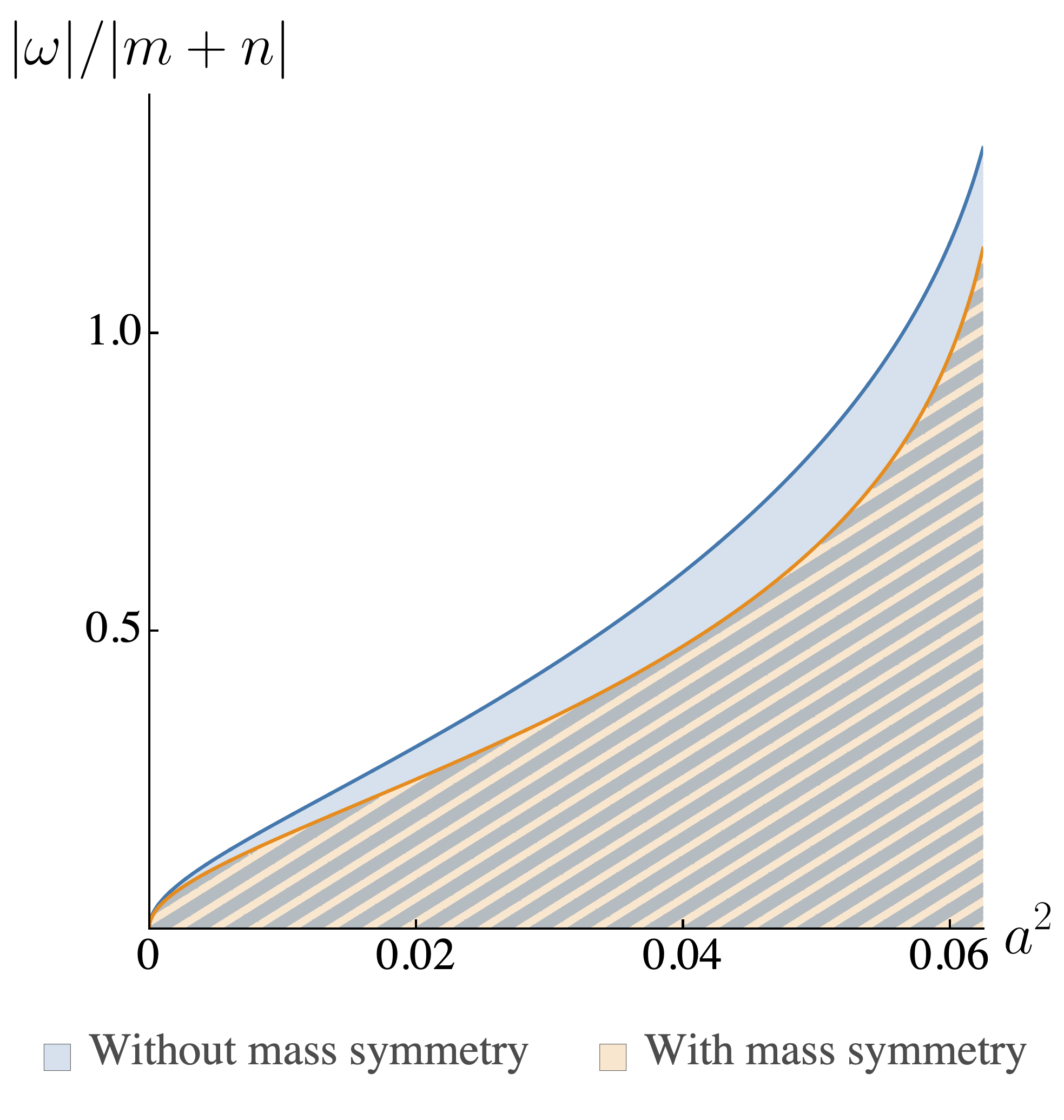}
 \caption{Comparison of the complex-frequency bounds \eqref{MPdS:First_bound_equal_momenta} and \eqref{MPdS:Improved_bound_equal_momenta} for $a=b$, with $M=3/25$, $\mu=2$ and $\im(\omega)>0$, as a function of $a^2$. For $m+n\neq0$, the vertical axis shows the normalised frequency magnitude $\abs\omega/\abs{m+n}$. The blue curve is the direct threshold $\Omega_1$, and the orange curve is the mass-symmetry threshold $\sum_{j=0}^2\gamma_j\Omega_j/\sum_{j=0}^2\gamma_j$. 
 The mass-symmetry argument (Corollary~\ref{MPdS:MainThm_equal_momenta}) rules out the existence of unstable modes in the region above the orange curves, whereas without exploiting SW mass symmetry, unstable modes can only be excluded in the region above the blue curves (Corollary~\ref{MPdS:P_without_hidden_symm_equal_momenta}).
 }
 \label{MPdS:fig_comparison_equal_momenta} 
\end{figure}

\begin{remark}
The bound \eqref{MPdS:Improved_bound_equal_momenta} is stronger than the standard bound \eqref{MPdS:First_bound_equal_momenta}. Indeed,
\eqref{MPdS:bound_comparison} gives
\begin{equation}
\frac{\gamma_0\Omega_0 + \gamma_1\Omega_1 + \gamma_2\Omega_2}
{\gamma_0+\gamma_1+\gamma_2}<\Omega_1.
\end{equation}
Figure~\ref{MPdS:fig_comparison_equal_momenta} compares the two bounds as functions of $a^2=b^2$ with $M$ fixed.
\end{remark}

\subsubsection{Real-frequency bounds}
\label{MPdS:real_frequency_section}
Let us now consider real frequencies with $\mu\ge2$, so that $a_\infty^2\le0$.\footnote{For $0\leq\mu<2$, the transformed potential is generally complex, so the conserved-current argument used in the proof of Theorem~\ref{MPdS:real_frequency_bound} does not apply directly. It is not clear at the moment if SW mass symmetry gives an improved real-frequency bound when $\mu<2$.}
It is useful to define
\begin{equation}
 \nu_\pm=\frac{\pm\gamma_0\kappa_0+\gamma_1\kappa_1+\gamma_2\kappa_2\mp \ri a_\infty}
 {\pm\gamma_0+\gamma_1+\gamma_2},
 \label{MPdS:real_thresholds}
\end{equation}
where $\kappa_j$ are defined in \eqref{MPdS:direct_real_kappa},
and $\gamma_j$ in \eqref{MPdS:Def_Omega_Gamma}.
We use the convention \eqref{MPdS:real_interval} for $\mathcal I$.%
\begin{theorem}[New bound on real frequencies]
\label{MPdS:real_frequency_bound}
Let $\omega\in\mathbb R$, let $\mu\ge2$, and let $\lambda$ be a separation
constant for which the angular equation \eqref{MPdSdiff:Angular_ODE}
admits a nontrivial smooth solution. If a nontrivial solution of the
radial equation \eqref{MPdSdiff:Radial_ODE} is ingoing at the event
horizon and outgoing at the cosmological horizon, then necessarily
\begin{equation}
 \omega\in
 \mathcal I(\kappa_1,\kappa_2)\cap\mathcal I(\nu_-,\nu_+).
\label{MPdS:real_frequency_allowed_set}
\end{equation}
In particular, there are no real-frequency modes outside this intersection.
\end{theorem}
\begin{proof}
Proposition~\ref{MPdS:direct_real_frequency_bound} gives
$\omega\in\mathcal I(\kappa_1,\kappa_2)$. Moreover, the angular
identity \eqref{MPdS:direct_real_angular_identity} implies $\lambda\in\mathbb R$. 

Let us use isospectrality to obtain an additional constraint.
By Proposition~\ref{MPdS:P_Isospectrality}, we can use the isospectral
equation \eqref{MPdS:Isospectral_Eq} with boundary conditions
\eqref{MPdS:zBCt}, since the conditions \eqref{MPdS:Isosp_condition_1}, \eqref{MPdS:Isosp_condition_2} and \eqref{MPdS:Isosp_condition_3} are all satisfied for $\omega\in\mathbb R$ and $\mu\geq2$. Using \eqref{MPdS:Transformed_a_i} and the thresholds
\eqref{MPdS:real_thresholds}, we can write
\begin{equation}
 \begin{aligned}
 2\widetilde a_1&=\ri(-\gamma_0+\gamma_1+\gamma_2)(\omega-\nu_-),\\
 2\widetilde a_2&=\ri(\gamma_0+\gamma_1+\gamma_2)(\omega-\nu_+).
 \end{aligned}
 \label{MPdS:real_transformed_exponents}
\end{equation}
For real $\omega$, the parameters $a_j$, $a_\infty$ defined in \eqref{MPdS:dict}, and
their linear combinations $\widetilde a_j$ are purely imaginary.
Thus the squared term, $a_\infty^2$, and the products $a_\infty a_j$
in \eqref{MPdS:Transformed_Q} are real. Since 
$\lambda\in\mathbb R$, the potential is real.
Therefore
\begin{equation}
J_{\mathrm{sw}}=\im\left(\overline\phi\frac{d\phi}{dz_*}\right)
\end{equation}
is constant. Indeed, equation \eqref{MPdS:Isospectral_Eq} and the reality
of $Q$ give
\begin{equation}
 \begin{aligned}
 \frac{dJ_{\mathrm{sw}}}{dz_*}
 &=\im\left[
 \left|\frac{d\phi}{dz_*}\right|^2-Q(z)|\phi|^2
 \right]=0.
 \end{aligned}
 \label{MPdS:real_sw_current_conservation}
\end{equation}
The boundary conditions read
\begin{equation}
 \begin{aligned}
 \phi(z)&=B_1(z-1)^{-\widetilde a_1}(1+\mathcal{O}(z-1)),
 &&z\to1,\\
 \phi(z)&=B_2(t-z)^{-\widetilde a_2}(1+\mathcal{O}(t-z)),
 &&z\to t,
 \end{aligned}
\end{equation}
where $B_i\neq0$ are normalisation coefficients. From
\eqref{MPdS:Tortoise_Coord_II},
\begin{equation}
 z_*\sim\frac{\log(z-1)}{t-1}\quad(z\to1^+),
 \qquad
 z_*\sim-\frac{\log(t-z)}{t(t-1)}\quad(z\to t^-).
\end{equation}
It follows that
\begin{equation}
 \begin{aligned}
 J_{\mathrm{sw}}(-\infty)
 &=-\frac{t-1}{2}(-\gamma_0+\gamma_1+\gamma_2)(\omega-\nu_-)|B_1|^2,\\
 J_{\mathrm{sw}}(+\infty)
 &= \frac{t(t-1)}{2}(\gamma_0+\gamma_1+\gamma_2)(\omega-\nu_+)|B_2|^2.
 \end{aligned}
\end{equation}
Conservation of this current is equivalent to
\begin{equation}
 \begin{aligned}
 0={}&(-\gamma_0+\gamma_1+\gamma_2)(\omega-\nu_-)|B_1|^2\\
 &+t(\gamma_0+\gamma_1+\gamma_2)(\omega-\nu_+)|B_2|^2.
 \end{aligned}
 \label{MPdS:real_transformed_flux}
\end{equation}
Since $\gamma_1>\gamma_0$ by Lemma~\ref{AMPdS:gamma_omega_ineq}, the weights of
both frequency factors are strictly positive. The same sign argument gives
$\omega\in\mathcal I(\nu_-,\nu_+)$. Together with the first inclusion,
this proves \eqref{MPdS:real_frequency_allowed_set}.
\end{proof}

\begin{figure}[tbp]
\centering
\includegraphics[width=0.4\textwidth]{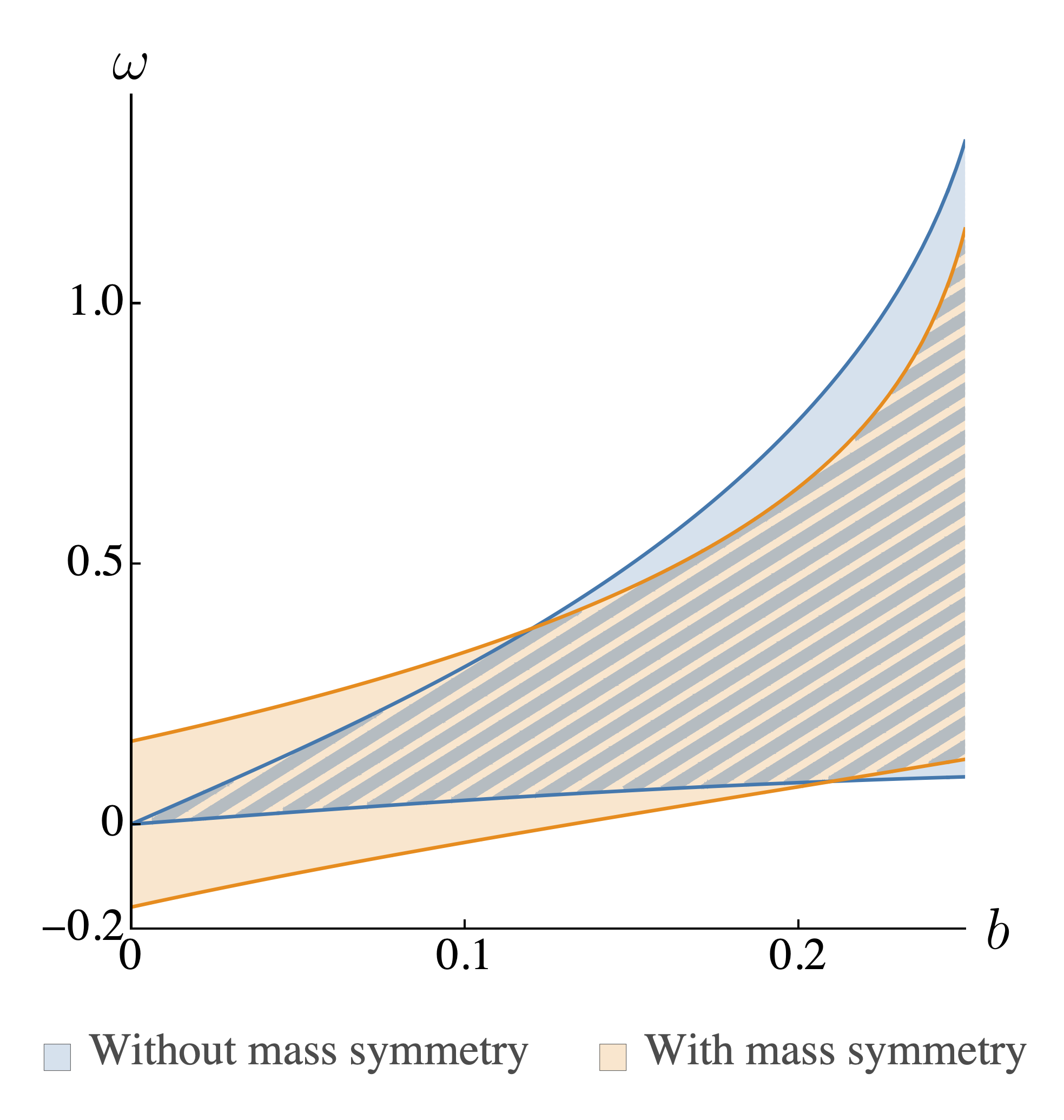}
\caption{Comparison of the real-frequency bounds for $a=1/4$, $M=3/25$, $\mu=2$, $m=0$ and $n=1$, as functions of $b$. Blue curves are the direct thresholds $\kappa_1,\kappa_2$, and orange curves are the mass-symmetry thresholds $\nu_-,\nu_+$. 
The mass-symmetry argument rules out real-frequency modes outside the interval between the orange curves, whereas the standard argument excludes modes outside the interval between the blue curves. 
}
\label{fig:MPdS_real_comparison}
\end{figure}

\begin{remark}[Comparison with Proposition~\ref{MPdS:direct_real_frequency_bound}]
\label{MPdS:real_comparison_remark}
The bound \eqref{MPdS:real_frequency_allowed_set} rules out at least the same set of real frequencies as \eqref{MPdS:direct_real_exclusion}, since the new necessary window is the intersection of the standard and mass-exchanged windows. However, the interval $\mathcal I(\nu_-,\nu_+)$ is not necessarily contained in $\mathcal I(\kappa_1,\kappa_2)$, and the improvement depends on the parameters. For instance, let $m,n\geq0$ with $m+n>0$, so that $\kappa_2<\kappa_1$ and $\nu_-<\nu_+$. The definitions \eqref{MPdS:real_thresholds} give
\begin{equation}
\begin{aligned}
\nu_--\kappa_2
&=\frac{\gamma_1(\kappa_1-\kappa_2)-\gamma_0(\kappa_0-\kappa_2)+\ri a_\infty}
{-\gamma_0+\gamma_1+\gamma_2},\\
\kappa_1-\nu_+
&=\frac{\gamma_2(\kappa_1-\kappa_2)-\gamma_0(\kappa_0-\kappa_1)+\ri a_\infty}
{\gamma_0+\gamma_1+\gamma_2}.
\end{aligned}
\label{MPdS:real_endpoint_comparison}
\end{equation}
Thus, a positive first difference improves the lower endpoint of the standard window, while a positive second difference improves its upper endpoint. If both differences are positive, the remaining window is simply $(\nu_-,\nu_+)$.

For $\mu=2$, $m=0$ and $n=1$, Lemma~\ref{AMPdS:real_comparison_lemma} gives
\begin{equation}
\mathcal I(\kappa_1,\kappa_2)\cap\mathcal I(\nu_-,\nu_+)=
\begin{cases}
(\kappa_2,\kappa_1),& b^2/a^2\leq\rho_1,\\
(\kappa_2,\nu_+),& \rho_1<b^2/a^2\leq\rho_2,\\
(\nu_-,\nu_+),& \rho_2<b^2/a^2.
\end{cases}
\label{MPdS:real_comparison_pure_n}
\end{equation}
In this case, the mass-symmetry argument gives no additional restriction for $b^2/a^2\leq\rho_1$, improves one endpoint for $\rho_1<b^2/a^2\leq\rho_2$, and improves both endpoints for $\rho_2<b^2/a^2$. These windows are plotted in Figure~\ref{fig:MPdS_real_comparison} as functions of $b$, with the other parameters fixed. Only their intersection is left as a possible location of real-frequency modes.
\end{remark}

\begin{figure}[tbp]
\centering
\includegraphics[width=0.4\textwidth]{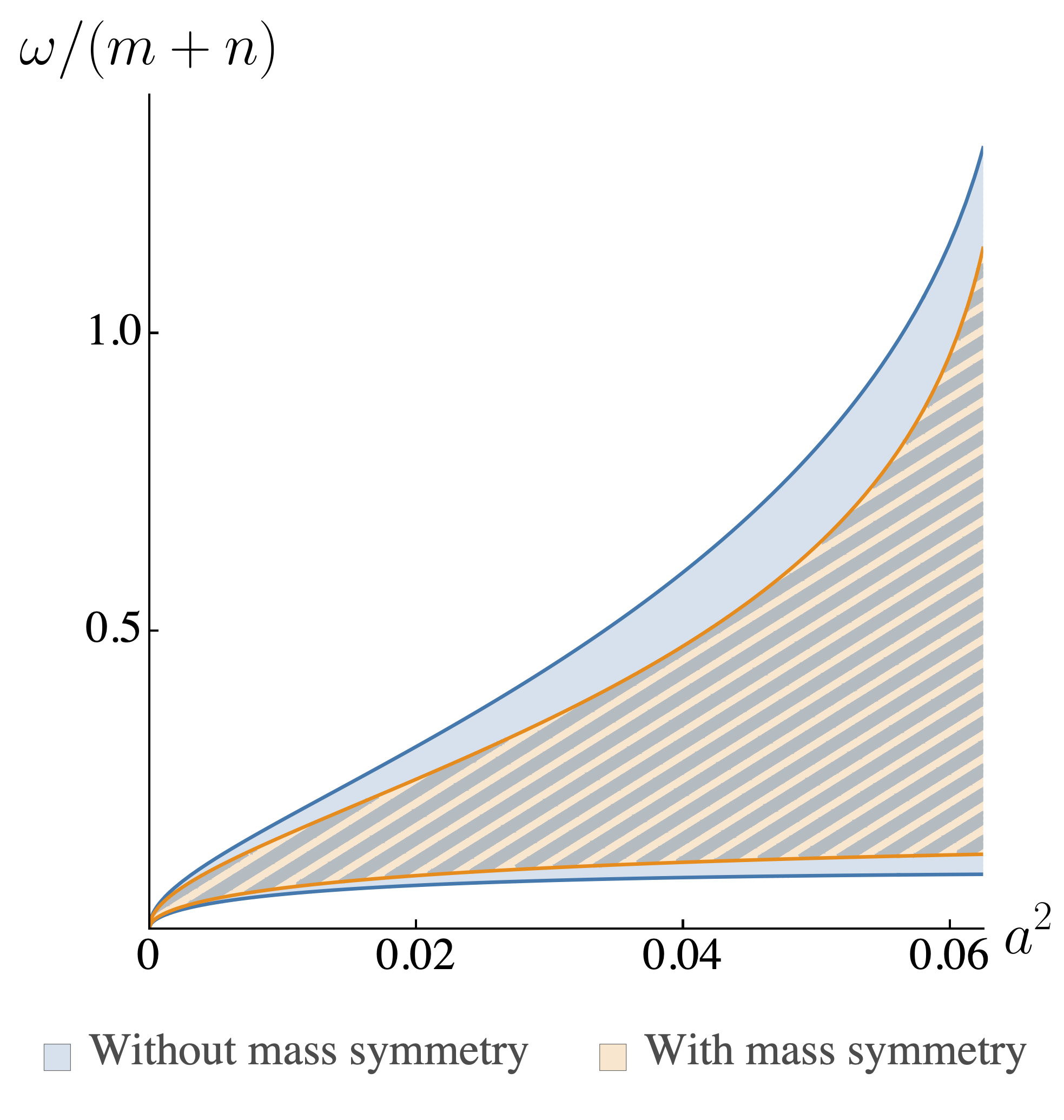}
\caption{Comparison of the necessary real-frequency windows for equal angular momenta and $M=3/25$ and $\mu=2$. The mass-symmetry argument rules out real-frequency modes outside the interval between the orange curves, whereas the standard argument excludes modes outside the interval between the blue curves.}
\label{fig:MPdS_real_equal_comparison}
\end{figure}

\begin{corollary}[New real-frequency bound for equal angular momenta]
\label{MPdS:real_frequency_equal_momenta}
Let $a=b>0$, $\mu\ge2$, and $\omega\in\mathbb R$. Put
$\Omega_j=\Omega_j^{(a)}=\Omega_j^{(b)}$, and define
\begin{equation}
 \widehat\Omega_\pm=
 \frac{\pm\gamma_0\Omega_0+\gamma_1\Omega_1+\gamma_2\Omega_2}
 {\pm\gamma_0+\gamma_1+\gamma_2}.
 \label{MPdS:real_equal_thresholds}
\end{equation}
If a nontrivial mode exists, then necessarily $m+n\neq0$ and
\begin{equation}
 \frac{\omega}{m+n}\in(\Omega_2,\Omega_1)\cap
 \mathcal I \left(
 \widehat\Omega_-+\frac{\ri a_\infty}{(m+n)(-\gamma_0+\gamma_1+\gamma_2)},
 \widehat\Omega_+-\frac{\ri a_\infty}{(m+n)(\gamma_0+\gamma_1+\gamma_2)}
 \right).
 \label{MPdS:real_equal_bound}
\end{equation}
In particular, there are no real-frequency modes for $m+n=0$ or outside this intersection.
Moreover,
\begin{equation}
 \Omega_2<\widehat\Omega_-<\widehat\Omega_+<\Omega_1.
 \label{MPdS:real_equal_ordering}
\end{equation}
For $\mu=2$, \eqref{MPdS:real_equal_bound} reduces to
\begin{equation}
 \frac{\omega}{m+n}\in(\widehat\Omega_-,\widehat\Omega_+).
 \label{MPdS:real_equal_mass_two_bound}
\end{equation}
\end{corollary}
\begin{proof}
First we establish \eqref{MPdS:real_equal_ordering}. The inequality
$\widehat\Omega_-<\widehat\Omega_+$ follows from
\begin{equation}
 \widehat\Omega_+-\widehat\Omega_-=
 \frac{2\gamma_0\left[\gamma_1(\Omega_0-\Omega_1)+\gamma_2(\Omega_0-\Omega_2)\right]}
 {(\gamma_1+\gamma_2)^2-\gamma_0^2}>0.
\end{equation}
The numerator is strictly positive because $\gamma_j>0$ and
$\Omega_0>\Omega_1>\Omega_2$. Indeed, for $i<j$,
\begin{equation}
 \Omega_i-\Omega_j
 =\frac{a(1+a^2)(\rho_j-\rho_i)}
 {(\rho_i+a^2)(\rho_j+a^2)}>0,
\end{equation}
since $a>0$ and $\rho_i<\rho_j$. The denominator is also strictly positive because $\gamma_1>\gamma_0$ by Lemma~\ref{AMPdS:gamma_omega_ineq}.
The definitions of $\gamma_j$ and the equal-rotation Vieta relation
$\rho_0\rho_1\rho_2=a^4$ then give
\begin{equation}
 \frac{\gamma_1/\gamma_0}
 {(\Omega_0-\Omega_2)/(\Omega_1-\Omega_2)}
 =\sqrt{\frac{\rho_0}{\rho_1}}
  \frac{\rho_1+a^2}{\rho_0+a^2}>1,
\end{equation}
because
\begin{equation}
 \rho_0(\rho_1+a^2)^2-\rho_1(\rho_0+a^2)^2
 =(\rho_1-\rho_0)\rho_0\rho_1(1-\rho_2)>0.
\end{equation}
This implies $\widehat\Omega_->\Omega_2$. Similarly we get $\widehat\Omega_+<\Omega_1$.

When $a=b$ and $m+n\neq0$, we have $\kappa_j/(m+n)=\Omega_j$ and
\begin{equation*}
 \frac{\nu_\pm}{m+n}=\widehat\Omega_\pm
 \mp\frac{\ri a_\infty}{(m+n)(\pm\gamma_0+\gamma_1+\gamma_2)}.
\end{equation*}
Dividing the inclusion \eqref{MPdS:real_frequency_allowed_set} by $m+n$
and using the convention \eqref{MPdS:real_interval} gives
\eqref{MPdS:real_equal_bound}, independently of the sign of $m+n$.
For $\mu=2$, we have $a_\infty=0$, and \eqref{MPdS:real_equal_ordering}
gives \eqref{MPdS:real_equal_mass_two_bound} (see Figure~\ref{fig:MPdS_real_equal_comparison} for a comparison of the allowed regions with and without mass symmetries in this case).
At fixed $m+n\neq0$, the endpoints of the second interval
diverge in opposite directions as $\mu\to\infty$. For sufficiently
large $\mu$, this interval therefore contains the whole standard window,
and the intersection equals $(\Omega_2,\Omega_1)$. Finally, when $m+n=0$, the existence of non-trivial real modes has already been ruled out by Proposition~\ref{MPdS:direct_real_frequency_bound}.

\end{proof}

\section{RCHE vs DCHE: the asymptotically flat limit}
\label{sec:rche-dche}

In this section, we discuss the asymptotically flat limit of the five-dimensional Myers--Perry--de Sitter problem. For massless scalar perturbations in such a background, it was proved in \cite{Cveti__2022}  that there are no non-trivial  solutions satisfying the quasinormal-mode boundary conditions with $\im(\omega)>0$. 
We recover this result using the mass-permutation symmetry of the underlying SW theory. Moreover, this approach allows us to extend the mode-stability result by also excluding modes at all  real frequencies (Corollary~\ref{HE:flat_MP_real_mode_stability}). 
 Along the way, we derive isospectral relations between spectral problems governed by the   RCHE and the DCHE. Besides their role in the mode-stability argument, these relations can also be useful in the numerical study of these equations.  We first present a physics derivation  of such isospectrality based on the NS free energy and then provide a rigorous proof without using this special function.

\subsection{The flat limit as a decoupling limit}
We begin by introducing the relevant equations and their relation to Seiberg--Witten theory.
\begin{definition}[CHE]
    A Confluent Heun Equation (CHE) is a second-order linear ODE with 3 singularities, two of which are regular and the other one is irregular of rank $1$. We use the normal form where the regular singularities are located at $z=0$ and $z=1$, and the irregular one is at $z=\infty$. Let $m_1,m_2,m_3,u,\Lambda_3\in\mb C$, $\Lambda_3\neq 0$. The normal form of the CHE can be written as
    \begin{equation}
    \begin{aligned}
    \Bigg[\frac{d^2}{dz^2} - \frac{1}{z(z-1)}\Bigg(\frac{\Lambda_3^2}{4}z(z-1)&+ \frac{m_3\Lambda_3}{2} (2z-1) \\ 
    &-\frac 1 4+u + \frac{m_1m_2}{z} + \frac{(m_1+m_2)^2-1}{4z(z-1)}\Bigg)\Bigg]\Psi(z)=0.
    \label{HE:CHE}
    \end{aligned}
    \end{equation}
\end{definition}
This equation also corresponds to the  quantum Seiberg-Witten curve of four-dimensional $\mc N=2$ $SU(2)$ theory with $N_f=3$ hypermultiplets. Under this identification, the parameters $m_i$ correspond to the masses of the fundamental hypermultiplets. In our conventions, the masses $m_1$ and $m_2$ are associated with the regular singularities, while $m_3$ is related to the irregular singularity at $z=\infty$.

\begin{convention}[CHE solution normalisations]
\label{HE:local_solutions_CHE}

We denote by $\Psi^{(0,\pm)}(z)$ and $\Psi^{(1,\pm)}(z)$ the normalised Frobenius solutions of the CHE \eqref{HE:CHE} at $z=0$ and $z=1$, respectively. For $m_1-m_2\notin\mb Z$ at $z=0$ and $m_1+m_2\notin\mb Z$ at $z=1$, the normalisations are
\begin{align}
\Psi^{(0,\pm)}(z)&=z^{\frac{1\pm(m_1-m_2)}{2}}\bigl(1+\mc O(z)\bigr),
\label{HE:CHE_BC0}\\
\Psi^{(1,\pm)}(z)&=(z-1)^{\frac{1\pm(m_1+m_2)}{2}}\bigl(1+\mc O(z-1)\bigr).
\label{HE:CHE_BC1}
\end{align}
When $m_1+m_2\in\mb Z_{\geq 0}$, we use $\Psi^{(1,+)}(z)$ to denote the corresponding logarithm-free Frobenius solution, normalised by $\Psi^{(1,+)}(z) =(z-1)^{\frac{1+(m_1+m_2)}{2}} \left(1 + \mc O(z-1)\right)$. Similarly, when $m_1+m_2\in\mb Z_{< 0}$, we use $\Psi^{(1,-)}(z)$ to denote the corresponding logarithm-free Frobenius solution, normalised by $\Psi^{(1,-)}(z) = (z-1)^{\frac{1-(m_1+m_2)}{2}} \left(1 + \mc O(z-1)\right)$. 

At infinity, we define $\Psi^{(\infty,\pm)}(z)$ by the expansions
\begin{equation}
\Psi^{(\infty,\pm)}(z)
\sim z^{\pm m_3}\re^{\pm\Lambda_3 z/2}\sum_{n=0}^{\infty}a_{n,\pm}z^{-n},
\qquad a_{0,\pm}=1.
\label{HE:CHE_BCinf}
\end{equation}
Each expansion uniquely determines its solution in the corresponding sector \cite[Chapter~7]{Olver}:
\begin{align}
\Psi^{(\infty,-)}&:\quad -\tfrac{3\pi}{2}<\theta<\tfrac{3\pi}{2},
\label{HE:CHE_sector_minus}\\
\Psi^{(\infty,+)}&:\quad -\tfrac{\pi}{2}<\theta<\tfrac{5\pi}{2}.
\label{HE:CHE_sector_plus}
\end{align}
Here $\theta=\im(\log\Lambda_3+\log z)$, with $\log\Lambda_3\in \mathbb R$  for $\Lambda_3>0$. 
The expansion \eqref{HE:CHE_BCinf} holds as $|z|\to\infty$ in \eqref{HE:CHE_sector_minus} for the minus sign and in \eqref{HE:CHE_sector_plus} for the plus sign.
Each solution can be continued analytically in $z$ beyond its sector, where its asymptotic expansion may change. See \href{https://dlmf.nist.gov/2.7.ii}{DLMF, \S2.7(ii)}.
\end{convention}

\begin{remark}
 The Heun equation \eqref{MPdS:Heun} reduces to a CHE \eqref{HE:CHE} after taking the decoupling limit $t\to\infty$ with 
    \begin{equation}
    m_4 \equiv t \Lambda_3 \qquad \text{ or} \qquad m_3 \equiv t \Lambda_3,
    \label{HE:decoupling_HE_to_CHE}
    \end{equation}
    where $\Lambda_3$ is held fixed and the masses $m_i$ are defined via \eqref{MPdS:am_rel}.
\end{remark}

\begin{definition}[RCHE]
\label{HE:RCHE_definition}
A Reduced Confluent Heun Equation (RCHE) is a second-order linear ODE with two regular singularities, at $z=0$ and $z=1$, and an irregular singularity of rank $1/2$ at $z=\infty$. For complex parameters $m_1,m_2,u$ and $\Lambda_2\neq0$, we use the form
    \begin{equation}
    \begin{aligned}
    \frac{d^2\phi(z)}{dz^2}
    &+\left(\frac{1+m_1-m_2}{z}+\frac{1+m_1+m_2}{z-1}\right)\frac{d\phi(z)}{dz}\\
    &+\frac{-\Lambda_2^2\left(z-\frac12\right)+\left(m_1+\frac12\right)^2-u}{z(z-1)}\phi(z)=0.
    \end{aligned}
    \label{HE:RCHE}
    \end{equation}
\end{definition}

\begin{definition}[DCHE]
\label{HE:DCHE_definition}
A Doubly Confluent Heun Equation (DCHE) is a second-order linear ODE with two irregular singularities of rank $1$, at $w=0$ and $w=\infty$. For complex parameters $m_1,m_2,u$ and $\Lambda_2\neq0$, we use the form
    \begin{equation}
    \begin{aligned}
    \frac{d^2\phi(w)}{dw^2}
    &+\left(\frac{\Lambda_2^2}{w^2}+\frac{2(1+m_1)}{w}+1\right)\frac{d\phi(w)}{dw}\\
    &+\frac{(1+m_1-m_2)w+\frac{\Lambda_2^2}{2}+\left(m_1+\frac12\right)^2-u}{w^2}\phi(w)=0.
    \end{aligned}
    \label{HE:DCHE}
    \end{equation}
\end{definition}

From the gauge-theory point of view, the RCHE and DCHE provide two realisations of  the quantum SW curve with $N_f=2$ fundamental hypermultiplets. As before, the parameters $m_i$ are identified with the hypermultiplet masses. Both equations are obtained from the $N_f=3$ theory through the following decoupling limits.

\begin{remark}
The CHE \eqref{HE:CHE} gives the RCHE and DCHE in the forms defined above through the following limits
    \begin{itemize}
    \item Let us define
     \begin{equation}
    \phi_R(z)=z^{-\frac{1+m_1-m_2}{2}}(z-1)^{-\frac{1+m_1+m_2}{2}}\Psi(z),
    \end{equation}
    and take the limit 
    \begin{equation}
    m_3\to\infty, \qquad \Lambda_2^2\equiv m_3\Lambda_3 ,\label{HE:decoupling_CHE_to_RCHE}
    \end{equation}
    with $\Lambda_2$ fixed. Then \eqref{HE:CHE}  reduces to the RCHE \eqref{HE:RCHE}.
    \item Let us define
        \begin{equation}
    w=\Lambda_3 z,\qquad
    \phi_D(w)=w^{-1-m_1}\re^{\frac{\Lambda_2^2}{2w}-\frac w2}\Psi\left(\frac w{\Lambda_3}\right),
\label{HE:decoupl_lim_change_var}
    \end{equation}
    and take
  the limit 
    \begin{equation}
    m_2\to\infty, \qquad \Lambda_2^2\equiv m_2\Lambda_3,
    \end{equation}
    with $\Lambda_2$ fixed. Then \eqref{HE:CHE}  reduces
    to the DCHE \eqref{HE:DCHE}.
    \end{itemize}

\end{remark}

\begin{convention}
 \label{HE:Branch_Conventions}
We work with the coordinate $\lambda_2=\log\Lambda_2$ and we initially take $\Lambda_2>0$ with $\lambda_2\in\mathbb{R}$. For other values of $\lambda_2$, the connection coefficients and solutions used below are defined by analytic continuation from these initial values. Throughout, we set $\Lambda_2^\alpha=\exp(\alpha\lambda_2)$. 
 \end{convention}

\begin{convention}[Local solution normalisations for the RCHE]
\label{HE:Conv_BC_RCHE}
Let $\Lambda_2\neq0$, $m_1,m_2 \in \mathbb C$
with $m_1+m_2\notin\mb Z$. 

We denote by $\phi_R^{(1,\pm)}(z)$ the normalised Frobenius solutions of the RCHE \eqref{HE:RCHE} with asymptotic behaviours 
\begin{equation}
\begin{aligned}
\phi_R^{(1,+)}(z) & = 1+\mathcal{O}(z-1), \\
\phi_R^{(1,-)}(z) & = (z-1)^{-m_1-m_2}\Big(1+\mathcal{O}(z-1)\Big).
\end{aligned}
\label{HE:RCHE_BC1}
\end{equation}
When $m_1+m_2\in\mathbb Z_{\geq0}$, we use $\phi_R^{(1,+)}(z)$ to denote the corresponding logarithm-free Frobenius solution, normalised by $\phi_R^{(1,+)}(z)=1+\mathcal{O}(z-1)$. Similarly, when $m_1+m_2\in\mathbb Z_{<0}$, we use $\phi_R^{(1,-)}(z)$ to denote the corresponding logarithm-free Frobenius solution, normalised by $\phi_R^{(1,-)}(z)=(z-1)^{-m_1-m_2}\bigl(1+\mathcal{O}(z-1)\bigr)$. 

At infinity, the solutions $\phi_R^{(\infty,\pm)}(z)$ are defined by the expansions
\begin{equation}
\phi_R^{(\infty,\pm)}(z)
\sim z^{-m_1-\frac34}\re^{\pm2\Lambda_2\sqrt z}
\sum_{n=0}^{\infty}a_{n,\pm}z^{-n/2},
\qquad a_{0,\pm}=1.
\label{HE:RCHE_BCinf}
\end{equation}
By 
\cite[Chapter~7]{Olver}, each expansion uniquely determines its solution in the corresponding sector\footnote{Since the singularity at infinity has rank $1/2$, one first applies the rescaled Fabry transformation $y=\Lambda_2\sqrt{z}$ and then uses the standard techniques for rank-$1$ singularities as explained in
\cite[Chapter~7]{Olver} and
\href{https://dlmf.nist.gov/2.7.ii}{DLMF, \S2.7(ii)}.} 
\begin{align}
\phi_R^{(\infty,-)}&:\quad -\tfrac{3\pi}{2}<\theta<\tfrac{3\pi}{2},\label{HE:RCHE_sector_minus}\\
\phi_R^{(\infty,+)}&:\quad -\tfrac{\pi}{2}<\theta<\tfrac{5\pi}{2}.\label{HE:RCHE_sector_plus}
\end{align}
Here $\theta=\im(\log\Lambda_2+\tfrac12\log z)$. As $|z|\to\infty$, the expansion \eqref{HE:RCHE_BCinf} holds in
\eqref{HE:RCHE_sector_minus} for the minus sign and in
\eqref{HE:RCHE_sector_plus} for the plus sign. Outside these sectors, the
 solutions can be continued analytically in $z$, but \eqref{HE:RCHE_BCinf} may no longer hold. See, e.g.,~\href{https://dlmf.nist.gov/2.7.E17}{DLMF, Eq.~(2.7.17)}
\end{convention}
\begin{convention}[Local solution normalisations for the DCHE]
\label{HE:Conv_BC_DCHE}
For $\Lambda_2\neq0$, the solutions $\phi_D^{(0,\pm)}(w)$ are defined by the following expansions as $|w|\to0$
\begin{equation}
\begin{aligned}
\phi_D^{(0,-)}(w)&\sim \sum_{n=0}^{\infty}b_{n,-}w^n,\\
\phi_D^{(0,+)}(w)&\sim w^{-2m_1}\re^{\Lambda_2^2/w}\sum_{n=0}^{\infty}b_{n,+}w^n ,
\end{aligned}
\label{HE:DCHE_BC0}
\end{equation}
and the solutions $\phi_D^{(\infty,\pm)}(w)$ are defined by the following expansions as $|w|\to\infty$
\begin{equation}
\begin{aligned}
\phi_D^{(\infty,-)}(w)&\sim w^{-1-m_1-m_2}\re^{-w}\sum_{n=0}^{\infty}c_{n,-}w^{-n},\\
\phi_D^{(\infty,+)}(w)&\sim w^{-1-m_1+m_2}\sum_{n=0}^{\infty}c_{n,+}w^{-n}.
\end{aligned}
\label{HE:DCHE_BCinf}
\end{equation}
Here $b_{0,\pm}=c_{0,\pm}=1$. By 
\cite[Chapter~7]{Olver}, each expansion uniquely determines its solution in the corresponding sector
\begin{align}
\phi_D^{(j,-)}&:\quad -\tfrac{3\pi}{2}<\theta_j<\tfrac{3\pi}{2},\label{HE:DCHE_sector_minus}\\
\phi_D^{(j,+)}&:\quad -\tfrac{\pi}{2}<\theta_j<\tfrac{5\pi}{2}.\label{HE:DCHE_sector_plus}
\end{align}
For $j=0$ and $j=\infty$, the  phases are $\theta_0=\im(2\log\Lambda_2-\log w)$ and $\theta_\infty=\im\log w$, respectively. Both logarithms are initially taken to be real on the positive real axes, and $\im\log w=\pi$ on the negative real axis approached from the upper half-plane. As $|w|\to0$ or $|w|\to \infty$, the expansions \eqref{HE:DCHE_BC0} and \eqref{HE:DCHE_BCinf} hold in \eqref{HE:DCHE_sector_minus} for the minus sign and in \eqref{HE:DCHE_sector_plus} for the plus sign. Outside these sectors, the solutions can be continued analytically in $w$, but  \eqref{HE:DCHE_BC0} and \eqref{HE:DCHE_BCinf} may no longer hold.

\end{convention}

One can easily show that the radial and angular equations for a massless scalar on an asymptotically flat five-dimensional Myers--Perry black hole are RCHE equations of the form \eqref{HE:RCHE}, see \cite{Cveti__2022}.
Further mapping these equations to the quantum Seiberg--Witten curve with $N_f=2$, we obtain the following dictionary for the radial equation:

\begin{equation}
\begin{aligned}
m_1&=-\frac{\ri M}{\rho_1-\rho_0}
\left(\sqrt{\rho_1} \varpi_1+\sqrt{\rho_0} \varpi_0\right),\\
m_2&=-\frac{\ri M}{\rho_1-\rho_0}
\left(\sqrt{\rho_1} \varpi_1-\sqrt{\rho_0} \varpi_0\right),\\
u&=\frac{\lambda+m^2+n^2+1}{4}
-\frac{\omega^2}{4}\left(3M-\frac{a^2-b^2}{2}\right),\\
\Lambda_2^2&=-\frac{\omega^2}{4}(\rho_1-\rho_0),
\end{aligned}
\label{HE:flat_radial_mass_dictionary}
\end{equation}
where $\varpi_j=\omega-am/(\rho_j+a^2)-bn/(\rho_j+b^2)$, $j=0,1$. Here $\rho_0=r_-^2$ and $\rho_1=r_+^2$ are the two roots of $ (\rho+a^2)(\rho+b^2)-2M\rho=0$, ordered as $\rho_0<\rho_1$.
For the angular equation, the dictionary is 
\begin{equation}
\begin{aligned}
m_1&=\frac{|m|+|n|}{2},\qquad m_2=\frac{|m|-|n|}{2},\\
u&=\frac{\lambda+m^2+n^2+1}{4}
+\frac{(a^2-b^2)\omega^2}{8},\\
\Lambda_2^2&=\frac{(a^2-b^2)\omega^2}{4}.
\end{aligned}
\label{HE:flat_angular_mass_dictionary}
\end{equation}
For equal angular momenta, $a=b$, the angular equation further reduces to a hypergeometric equation \cite{Cho:2011pb}.

From the gauge-theory viewpoint, these RCHE correspond to quantum curves for the $N_f=2$  theory and arise from the corresponding $N_f=4$ descriptions through a double-decoupling limit, which induces the confluence sequence Heun $\to$ CHE $\to$ RCHE.

\subsection{Deriving isospectrality via NS functions}
\label{HE:NS_section}

In this section we show that the RCHE and DCHE, equipped with suitable boundary conditions, have the same quantisation condition in terms of the NS free energy of the $N_f=2$ theory and hence they are isospectral. Here we derive this result in a physics way, and we will provide a rigorous proof in the next section.  The explicit expression and normalisation of the full NS free energy $F_{\rm NS}$, including its perturbative and instanton contributions, are given in Appendix~\ref{app:NS_Nf2}. 
Such an expression for $F_{\rm NS}$  is valid only for $2\mathsf a\notin\mathbb Z$. If $2\mathsf a\in\mathbb Z$, one must use an instanton-resummed version of the expression in Appendix~\ref{app:NS_Nf2}, as explained in \cite{Alekseev:2019gkl,Bonelli:2025bmt,Jeong:2026rge}.
In our computation we will also use Matone's relation \cite{Matone1995, Flume2004}, which in our conventions reads\footnote{In our conventions $F_{\rm NS}$ does not contain the $U(1)$ factor. This is why we have the additional $-{\Lambda_2^2}/{2}$ term.}
\begin{equation}
u=-\frac{\Lambda_2^2}{2}
-\frac{\Lambda_2}{2}\partial_{\Lambda_2}F_{\rm NS}(\mathsf a;m_1,m_2,\Lambda_2).
\label{HE:Matone_relation}
\end{equation}
\begin{claim}[RCHE quantisation condition]
\label{HE:RCHE_NS_claim}
Consider the radial RCHE \eqref{HE:RCHE}, with $\Lambda_2\neq0$ and $m_1+m_2\notin\mathbb Z_{<0}$.\footnote{This nonresonance assumption allows us to apply the connection formulae of \cite{Bonelli:2022ten} directly. Extensions to $m_1+m_2\in\mathbb Z_{<0}$ require a separate treatment along the lines of \cite{Jia:2024zes}.} 
Fix the branch
\begin{equation}
\log(-\Lambda_2^2)=\log\Lambda_2^2-\ri\pi,
\qquad \sqrt{-\Lambda_2^2}=-\ri\Lambda_2.
\label{HE:RCHE_branch}
\end{equation}
 A nonzero solution satisfying 
\begin{equation}
\phi_R\propto\phi_R^{(1,+)},\qquad
\phi_R\propto\phi_R^{(\infty,-)},
\label{HE:RCHE_NS_QNM_BC}
\end{equation}
exists if and only if
\begin{equation}
\left[\frac{1}{2\pi \ri}\partial_{\mathsf a}F_{\rm NS}
(\mathsf a;m_1,m_2,\Lambda_2)\right]_{\mathsf a=\mathsf a(u)}
=n+\frac12,\qquad n\in\mathbb Z.
\label{HE:NS_quantisation}
\end{equation}
\end{claim}

\begin{proof}[Physics derivation]
The convention \eqref{HE:RCHE_branch} is used to match our normalised local solutions with those of \cite[Eq.~(4.3.15)]{Bonelli:2022ten}. In their notation, $\beta=-\Lambda_2^2$, $\gamma=1+m_1-m_2$ and $\delta=1+m_1+m_2$. Thus, using the branch \eqref{HE:RCHE_branch}, the behaviours $\re^{\pm2\ri\sqrt{\beta z}}$ correspond to our $\phi_R^{(\infty,\pm)}$, respectively. We define the connection coefficients by
\begin{equation}
\phi_R^{(1,+)}=C_R^{(+)}\phi_R^{(\infty,+)}
+C_R^{(-)}\phi_R^{(\infty,-)}.
\label{HE:connection_formulae}
\end{equation}
The boundary conditions \eqref{HE:RCHE_NS_QNM_BC} are equivalent to $C_R^{(+)}=0$.
The expression of \cite{Bonelli:2022ten} for this coefficient can be written in the compact Fredholm-determinant form \footnote{
The limit $2\mathsf a\to n$, with $n\in\mathbb Z$, requires care. As explained in \cite{Alekseev:2019gkl,Bonelli:2025bmt,Jeong:2026rge}, one must first resum the expression for $F_{\rm NS}$ given in Appendix~\ref{app:NS_Nf2}. After resummation, the connection coefficient is expected to have a finite limit.  }\cite{Grassi:2019coc,Grassi:2021wpw,Dodelson:2022yvn}
\begin{equation}
\begin{aligned}
C_R^{(+)}
&=\mathcal N_R \frac{\cosh\left[\frac12
\partial_{\mathsf a}F_{\rm NS}(\mathsf a;m_1,m_2,\Lambda_2)
\right]}{\sin(2\pi\mathsf a)},
\end{aligned}
\label{HE:Conn_coef_R}
\end{equation}
where $F_{\rm NS}$ is given in Appendix~\ref{app:NS_Nf2} and
\begin{equation}
\begin{aligned}
\mathcal N_R={}&
\frac{\ri\sqrt{\pi} \Gamma(1+m_1+m_2)}{\Lambda_2^{1/2}}
\exp\left[\frac12(\partial_{m_1}+\partial_{m_2})F_{\rm NS}\right].
\end{aligned}
\label{HE:RCHE_normalisation}
\end{equation}
 Thus $\mathcal N_R$ is finite and nonzero for generic parameters.
Therefore $C_R^{(+)}=0$ is equivalent to
\begin{equation}
\exp\left[\partial_{\mathsf a}F_{\rm NS}\right]=-1,
\label{HE:RCHE_exponential_QC}
\end{equation}
which gives \eqref{HE:NS_quantisation}. 
\end{proof}

\begin{claim}[DCHE quantisation condition]
\label{HE:DCHE_NS_claim}
Consider the DCHE \eqref{HE:DCHE} with the same parameters $(m_1,m_2,u,\Lambda_2)$ as in Claim~\ref{HE:RCHE_NS_claim}. A nonzero solution satisfying the boundary conditions
\begin{equation}
\phi_D\propto\phi_D^{(0,-)},\qquad
\phi_D\propto\phi_D^{(\infty,-)},
\label{HE:DCHE_spectral_BC}
\end{equation}
exists if and only if \eqref{HE:NS_quantisation} holds, with the same $F_{\rm NS}$ and the same $\mathsf a(u)$ as for the RCHE.
\end{claim}

\begin{proof}[Physics derivation]
Define the connection coefficients by
\begin{equation}
\phi_D^{(0,-)}=C_D^{(+)}\phi_D^{(\infty,+)}
+C_D^{(-)}\phi_D^{(\infty,-)}.
\label{HE:DCHE_connection_formula}
\end{equation}
The boundary conditions \eqref{HE:DCHE_spectral_BC} are equivalent to $C_D^{(+)}=0$. The expression of \cite{Bonelli:2022ten} for this coefficient can be written in the compact Fredholm-determinant form \cite{Grassi:2019coc,Grassi:2021wpw,Dodelson:2022yvn}
\begin{equation}
C_D^{(+)}=\mathcal N_D \frac{\cosh\left[\frac12
\partial_{\mathsf a}F_{\rm NS}(\mathsf a;m_1,m_2,\Lambda_2)
\right]}{\sin(2\pi\mathsf a)},
\label{HE:Conn_coef_D}
\end{equation}
where  $F_{\rm NS}$ is given in Appendix~\ref{app:NS_Nf2} and
\begin{equation}
\begin{aligned}
\mathcal N_D=2\pi \ri \Lambda_2^{2m_1+1}
\exp\left[\frac12(\partial_{m_1}+\partial_{m_2})F_{\rm NS}\right],
\end{aligned}
\label{HE:DCHE_normalisation}
\end{equation}
which  is finite and nonzero for generic parameters.  Therefore $C_D^{(+)}=0$ is equivalent to
\begin{equation}
\exp\left[\partial_{\mathsf a}F_{\rm NS}\right]=-1,
\label{HE:DCHE_exponential_QC}
\end{equation}
which gives \eqref{HE:NS_quantisation}.
\end{proof}

We have also verified Claims~\ref{HE:RCHE_NS_claim} and ~\ref{HE:DCHE_NS_claim} numerically by comparing the spectra obtained from the quantisation conditions of the NS free energy with those computed directly from the DCHE and RCHE using the shooting method.

\begin{claim}[RCHE and DCHE spectral correspondence]
\label{HE:NS_isospectral_claim}
Let $m_1,m_2,u\in\mb C$ and $\Lambda_2\neq0$, with $m_1+m_2\notin\mathbb Z_{<0}$. Then the following boundary-value problems are isospectral:
\begin{itemize}
\item[(i)] the RCHE with parameters $(m_1,m_2,u,\Lambda_2)$ and boundary conditions \eqref{HE:RCHE_NS_QNM_BC};
\item[(ii)] the DCHE with parameters $(m_1,m_2,u,\Lambda_2)$ and boundary conditions \eqref{HE:DCHE_spectral_BC};
\item[(iii)] the DCHE with parameters $(m_1,m_2',u,\Lambda'_2)$, where $m_2'=-m_2$, $\log\Lambda'_{2}=\log\Lambda_2+\ri\pi/2$, and boundary conditions $\phi_D\propto\phi_D^{(0,-)}$ and $\phi_D\propto\phi_D^{(\infty,+)}$.
\end{itemize}
\end{claim}

\begin{proof}[Physics derivation]

The equivalence of $(i)$ and $(ii)$ follows from the common NS quantisation condition. For $(iii)$, the required coefficient is instead $C_D^{(-)}$ \footnote{Here $C_D^{(-)}$ denotes the connection coefficient for the problem with parameters $(m_1,m_2',u,\Lambda'_2)$.}, whose expression from \cite{Bonelli:2022ten} can be written in the compact Fredholm-determinant form \cite{Grassi:2019coc,Grassi:2021wpw,Dodelson:2022yvn}
\begin{equation}
  C_D^{(-)}= \frac{\mathcal N_D'}{\sin(2\pi a)}
   \cosh\left[ \frac{1}{2}\partial_a F_{\rm NS}' + \ri\pi a + \frac{1}{2}\log
       \frac{\cos\bigl(\pi(m_2'-a)\bigr)} {\cos\bigl(\pi(m_2'+a)\bigr)}  \right], 
\end{equation}
where $F_{\rm NS}'=F_{\rm NS} (a, m_1,m_2',\Lambda'_2)$ and 
\begin{equation}
    \begin{aligned}
        \mathcal N_D'
&= 2\ri \re^{\ri\pi(\frac{1}{2}+m_2')}
   (\Lambda_2')^{2m_1+1}
   \re^{
     \frac{1}{2}(\partial_{m_1}-\partial_{m_2'})F_{\rm NS}'}
   \sqrt{\cos\bigl(\pi(m_2'-a)\bigr)
         \cos\bigl(\pi(m_2'+a)\bigr)}.
    \end{aligned}
\end{equation}

One can check by using the expression in Appendix~\ref{app:NS_Nf2} that
\begin{equation}
\begin{aligned}
    F(\mathsf a;m_1,-m_2,\ri\Lambda_2)
    =& F(\mathsf a;m_1,m_2,\Lambda_2)+\Lambda_2^2 ,\\
    \partial_aF_{\rm NS}(\mathsf a;m_1,-m_2,\ri\Lambda_2)
    =& \partial_a F_{\rm{NS}}(a;m_1,m_2,\Lambda_2)
-2\pi \ri a \\
&+\log\frac{\cos\left[\pi(m_2-a)\right]}
               {\cos\left[\pi(m_2+a)\right]} ,\\
 \left(\Lambda_2^2 \partial_{\Lambda_2^2}
F_{\rm {NS}}\right)(a;m_1,-m_2,\ri \Lambda_2)=&
\Lambda_2^2 \partial_{\Lambda_2^2}
F_{\rm{NS}}(a;m_1,m_2,\Lambda_2)
+\Lambda_2^2.
\end{aligned}\label{eq:ns_transf_3}
\end{equation}
This gives 
\begin{equation}
C_D^{(-)}(m_1,m_2',u,\Lambda_2')
=
\re^{\ri\pi(1+m_1-m_2)} 
C_D^{(+)}(m_1,m_2,u,\Lambda_2),
\end{equation}
with 
\begin{equation}
\begin{aligned}
    u(a,m_1,m_2', \Lambda_2')= &-\frac{(\Lambda_2')^2}{2}
-\left(\frac{\Lambda_2}{2}\partial_{\Lambda_2}F_{\rm NS}\right)(\mathsf a;m_1,m_2',\Lambda_2')\\
&= u(a,m_1,m_2, \Lambda_2).
\end{aligned}
\end{equation}
Thus the coefficient is proportional to the same hyperbolic cosine as in \eqref{HE:Conn_coef_D}, and all three problems obey \eqref{HE:NS_quantisation}.
\end{proof}

\subsection{Proving isospectrality}
\label{sec:proof-rc-dc}
We will now provide a rigorous derivation of the isospectrality results obtained in Section~\ref{HE:NS_section} without using the NS functions.
Our starting point is the integral transform introduced in \cite{Cveti__2022}. In that work, the transform was applied to the radial RCHE with the black-hole dictionary \eqref{HE:flat_radial_mass_dictionary} and QNM boundary conditions. The integral transform was then used to show that the absence of exponentially growing modes ${\im}(\omega)>0$ for the DCHE, with the corresponding parameters and boundary conditions induced by the transform, implies their absence for the original radial RCHE. In this section, we go beyond growing modes and we extend this result by proving  isospectrality between the two boundary-value problems, without using NS functions. For the asymptotically flat Myers--Perry problem, this result  allows us to also exclude real modes at nonzero real frequencies.

We begin by recalling the integral transform. Throughout this section, we use the parameters $\delta$ and $\gamma$ defined by 
\begin{equation}
\gamma=1+m_1-m_2, \qquad \delta=1+m_1+m_2.
\label{HE:gamma_delta_def}
\end{equation}

\begin{lemma}[Integral transform \cite{Cveti__2022}]
\label{HE:transform_lemma}
Let $\Re(\delta)>0$, and, for $\Re(w)>0$, define
\begin{equation}
\Phi(w)=\int_1^\infty\re^{-wx}x^{\gamma-1}(x-1)^{\delta-1}\phi_R^{(1,+)}(x) dx.
\label{HE:Integral_Transform}
\end{equation}
Then $\Phi(w)$ is a solution of the DCHE \eqref{HE:DCHE} and
\begin{equation}
\Phi(w)=\Gamma(\delta) \phi_D^{(\infty,-)}(w).
\label{HE:transform_image}
\end{equation}
\end{lemma}
\begin{proof}
As $x\to\infty$, the solution $\phi_R^{(1,+)}(x)$ grows at most as a power of $x$ times $\re^{2\abs{\Lambda_2}\sqrt x}$, so the integral converges for $\Re(w)>0$, while the condition $\Re(\delta)>0$ ensures convergence at $x=1$. Let us introduce the differential operator $\mathcal L_R^{(x)}$ associated with the RCHE, so that \eqref{HE:RCHE} reads $\mathcal L_R^{(x)} \phi_R(x) = 0$. Now consider the integral
\begin{equation}
0=\int_1^\infty\re^{-wx}x^{\gamma}(x-1)^{\delta}\mathcal L_R^{(x)}\phi_R^{(1,+)}(x) dx.
\label{HE:integral_transform_proof_1}
\end{equation}
After integrating by parts, 
equation \eqref{HE:integral_transform_proof_1} becomes
\begin{equation}
\begin{aligned}
&\Sb{\re^{-wx}x^\gamma(x-1)^\delta \left(\frac{d\phi_R^{(1,+)}(x)}{dx}+w \phi_R^{(1,+)}(x)\right)}_{x=1}^{x=\infty} \\ 
&\hspace{3cm}+w^2\mathcal L_D^{(w)} \Sb{\int_1^\infty\re^{-wx}x^{\gamma-1}(x-1)^{\delta-1}\phi_R^{(1,+)}(x) dx}=0,
\end{aligned}
\end{equation}
where $\mc L_D^{(w)}$ is the differential operator associated with the DCHE, i.e. \eqref{HE:DCHE} reads $\mc L_D^{(w)}\phi(w)=0$. The asymptotic behaviour \eqref{HE:RCHE_BC1} implies that the boundary term vanishes at $x=1$. Moreover, as a consequence of \eqref{HE:RCHE_BCinf}, the function $\phi_R^{(1,+)}$ and its derivative grow at most as fast as $e^{2\abs{\Lambda_2 \sqrt z}}$. Thus, the boundary term also vanishes at $x=\infty$, since it is exponentially suppressed by the factor $e^{-wx}$.
Once this term is removed, the equation above reduces to $\mc L_D^{(w)}\Phi(w)=0$, i.e. $\Phi(w)$ is a solution to the DCHE \eqref{HE:DCHE}. As for its asymptotic behaviour as $w\to+\infty$, the integral \eqref{HE:Integral_Transform} is dominated by the region near $x=1$, and Watson's lemma \cite[Ch.~4]{Olver} gives
\begin{equation}
\Phi(w)=\Gamma(\delta) w^{-\delta}\re^{-w}\rb{1+\mathcal{O}(w^{-1})}.
\end{equation}
This is the asymptotic behaviour \eqref{HE:DCHE_BCinf} of $\Gamma(\delta)\phi_D^{(\infty,-)}$, and \eqref{HE:transform_image} follows because $\phi_D^{(\infty,-)}$ is uniquely determined in $\Re(w)>0$, since it is the subleading solution.
\end{proof}

\begin{lemma}[Holomorphy of the connection coefficients]
\label{HE:holomorphy}
The connection coefficients $C_R^{(+)}$ and $C_D^{(+)}$, defined in \eqref{HE:connection_formulae} and \eqref{HE:DCHE_connection_formula}, respectively, with the branches fixed by Convention~\ref{HE:Branch_Conventions}, are holomorphic functions of $(m_1,m_2,u,\log\Lambda_2)$, with $m_1+m_2\notin\mathbb Z_{<0}$  in the RCHE case.
\end{lemma}

\begin{proof}
The connection coefficients are ratios of Wronskians,
\begin{equation}
C_R^{(+)}=\frac{W\rb{\phi_R^{(1,+)},\phi_R^{(\infty,-)}}}{W\rb{\phi_R^{(\infty,+)},\phi_R^{(\infty,-)}}},\qquad
C_D^{(+)}=\frac{W\rb{\phi_D^{(0,-)},\phi_D^{(\infty,-)}}}{W\rb{\phi_D^{(\infty,+)},\phi_D^{(\infty,-)}}},
\label{HE:CC_Wronskians}
\end{equation}
where $W(f,g)=f'g-fg'$. By Abel's identity  and the asymptotic behaviours of the solutions, the denominators are
\begin{equation}
W\rb{\phi_R^{(\infty,+)},\phi_R^{(\infty,-)}}=2\Lambda_2 z^{-\gamma}(z-1)^{-\delta},\qquad W\rb{\phi_D^{(\infty,+)},\phi_D^{(\infty,-)}}=w^{-2(1+m_1)}\re^{\frac{\Lambda_2^2}{w}-w},
\label{HE:Wronskians_inf}
\end{equation}
where $\log w$ is real on the positive real axis. Neither denominator vanishes. Thus, the holomorphy of the connection coefficients follows from the holomorphic dependence of the corresponding normalised solutions on the parameters. The solution $\phi_R^{(1,+)}$ is holomorphic because its Frobenius series is holomorphic for $m_1+m_2\notin\mathbb Z_{<0}$.  The remaining solutions are normalised at irregular
singularities. Their holomorphic dependence on the
parameters follows from Theorem 3.1 of
\cite[Chapter 7, Section 3]{Olver}.
\end{proof}

\begin{theorem}[RCHE and DCHE connection coefficients]
\label{HE:CC_theorem}
Let $\Lambda_2\neq0$ and $m_1,m_2,u\in\mb C$ with $m_1+m_2 \notin \mathbb Z_{<0}$. Then
\begin{equation}
C_D^{(+)}\rb{m_1,m_2,u,\Lambda_{2}}=\frac{2\sqrt\pi \Lambda_{2}^{ 2m_1+\frac32}}{\Gamma(\delta)}C_R^{(+)}\rb{m_1,m_2,u,\Lambda_2}.
\label{HE:main_identity}
\end{equation}
Moreover, for $\log\Lambda_{2}'=\log\Lambda_2+\ri\pi/2$, we have
\begin{equation}
C_D^{(-)}\rb{m_1,-m_2,u,\Lambda_{2}'}=\re^{\ri\pi(1+m_1-m_2)} C_D^{(+)}\rb{m_1,m_2,u,\Lambda_{2}}.
\label{HE:rotation_identity}
\end{equation}
\end{theorem}

\begin{proof}
We first prove \eqref{HE:main_identity} under the assumptions $\Re(\delta)>0$ and $\log\Lambda_2\in\mb R$, so that $\Lambda_2>0$. We then extend the result to the full parameter domain by analytic continuation.
Under these assumptions, the integral transform \eqref{HE:Integral_Transform} is well defined for $w$ on the real positive axis. By Lemma~\ref{HE:transform_lemma}, it satisfies
\begin{equation}
\Phi(w)=\Gamma(\delta) \phi_D^{(\infty,-)}(w).
\label{HE:Phi_Asymptotics_Large_w}
\end{equation}
Since $\Phi(w)$ solves a DCHE, we can also expand it in the basis $\phi_D^{(0,\pm)}$, as follows:
\begin{equation}
\Phi(w) = c_+ \phi_D^{(0,+)}(w) + c_- \phi_D^{(0,-)}(w).
\label{HE:Phi_0_expansion}
\end{equation}
To relate $c_+$ to the connection coefficient $C_D^{(+)}$, we evaluate the Wronskian $W(\phi_D^{(0,-)},\Phi(w))$ in two different ways. Using the connection coefficients \eqref{HE:DCHE_connection_formula} and \eqref{HE:Phi_Asymptotics_Large_w}, we find
\begin{equation}
W\left(\phi_D^{(0,-)},\Phi(w)\right) = \Gamma(\delta) C_D^{(+)} W\left(\phi_D^{(\infty,+)},\phi_D^{(\infty,-)}\right),
\label{HE:Wronskian_Phi_D}
\end{equation}
while using \eqref{HE:Phi_0_expansion} gives
\begin{equation}
W\left(\phi_D^{(0,-)},\Phi(w)\right) = c_+ W\left(\phi_D^{(0,-)},\phi_D^{(0,+)}\right).
\label{HE:Wronskian_Phi_R}
\end{equation}
The first Wronskian is given in \eqref{HE:Wronskians_inf}, while the second can be computed from the asymptotic behaviours \eqref{HE:DCHE_BC0}:
\begin{equation}
W\left(\phi_D^{(0,-)},\phi_D^{(0,+)}\right)=\Lambda_{2}^2w^{-2(1+m_1)}\re^{\frac{\Lambda_{2}^2}{w}-w}.
\label{HE:Wronskians_zero}
\end{equation}
Comparing the right-hand sides of \eqref{HE:Wronskian_Phi_D} and \eqref{HE:Wronskian_Phi_R} using \eqref{HE:Wronskians_inf} and \eqref{HE:Wronskians_zero} yields 
\begin{equation}
\Gamma(\delta) C_D^{(+)}=\Lambda_2^2 c_+.
\label{HE:CC_c_plus}
\end{equation}
To determine $c_+$ explicitly from \eqref{HE:Phi_0_expansion}, we need to study the behaviour of $\Phi(w)$ as $w\to0^+$. Using the connection formulae \eqref{HE:connection_formulae}, we expand $\phi_R^{(1,+)}$ in the basis $\phi_R^{(\infty,\pm)}$
\be  
\Phi(w)=\int_1^\infty\re^{-wx}x^{\gamma-1}(x-1)^{\delta-1}\left( C_R^{(+)} \phi_R^{(\infty,+)}(x)+C_R^{(-)}\phi_R^{(\infty,-)}(x)\right) dx.
\ee
 Since $\phi_R^{(\infty,-)}(x)$ decays exponentially at infinity, its contribution to the integral remains bounded as $w\to0^+$. Hence in this limit we have
\be  \Phi(w)=\int_1^\infty\re^{-wx}x^{\gamma-1}(x-1)^{\delta-1} C_R^{(+)} \phi_R^{(\infty,+)} dx+\mathcal{O}(1).\ee
Introducing a sufficiently large cutoff $T$, the integral over $(1,T)$ also remains bounded as $w\to 0^+$, and we get
\begin{equation}
\begin{aligned}
\Phi(w)
&=\int_T^{\infty}\re^{-wx}x^{m_1-\frac34}
C_R^{(+)}\re^{2\Lambda_2\sqrt{x}}
\left(1
+\mathcal{O}(x^{-1/2})\right)dx + \mathcal{O}(1).
\end{aligned}
\end{equation}
Setting $s=w\sqrt{x}$ gives
\begin{equation}
\Phi(w)=\frac{2C_R^{(+)}\re^{\Lambda_2^2/w}}{w^{2m_1+\frac12}}
\int_{w\sqrt T}^{\infty}s^{2m_1-\frac12}\re^{-(s-\Lambda_2)^2/w}
\left[1+\mathcal{O}\left(\frac{w}{s}\right)\right]ds+\mathcal{O}(1).
\end{equation}
Let us take $w$ small enough so that $w\sqrt T<\Lambda_2/2$. We split the integral into the contributions around the saddle point
$[\Lambda_2/2,3\Lambda_2/2]$ and its complement $I_c$.
On the lower part of the complement $[w\sqrt T,\Lambda_2/2)$, we have $(s-\Lambda_2)^2\ge\Lambda_2^2/4$. Hence, for any $a\in\mathbb R_{\geq 0}$,
\begin{equation}
\left|\int_{w\sqrt T}^{\Lambda_2/2} s^{2m_1-\frac12} \frac{e^{-(s-\Lambda_2)^2/w}}{s^a} \dd s\right|\le \re^{-\Lambda_2^2/(4w)}\int_{w\sqrt T}^{\Lambda_2/2} s^{2\Re m_1-\frac12-a}\dd s.
\end{equation}
Likewise on  $(3\Lambda_2/2, \infty)$ we have $(s-\Lambda_2)^2\geq\Lambda_2^2/4+\Lambda_2(s-3\Lambda_2/2)$. Hence, for $0<w<1$ we have
\begin{equation}
\left|\int_{3\Lambda_2/2}^{\infty}
s^{2m_1-\frac12}
\frac{\re^{-(s-\Lambda_2)^2/w}}{s^a} \dd s\right|
\leq
\re^{-\Lambda_2^2/(4w)}
\int_{3\Lambda_2/2}^{\infty}
s^{2\Re m_1-\frac12-a}
\re^{-\Lambda_2(s-3\Lambda_2/2)} \dd s.
\end{equation}
Therefore the integration over $I_c$ is exponentially suppressed for $w\to 0^+$. This gives
\begin{equation}\begin{aligned}
\Phi(w)=&\frac{2C_R^{(+)}\re^{\Lambda_2^2/w}}{w^{2m_1+\frac12}}
\left(\int_{\frac{\Lambda_2}{ 2}}^{\frac{3\Lambda_2}{2}}s^{2m_1-\frac12}\re^{-(s-\Lambda_2)^2/w}
\left(1+\mathcal{O}\left(\frac{w}{s}\right)\right)\dd s+ \mathcal{O}\left(\re^{-\Lambda_2^2/(8w)}\right)\right)+\mathcal{O}(1)\\
=&\frac{2C_R^{(+)}\re^{\Lambda_2^2/w}}{w^{2m_1+\frac12}}\left(
\int_{\frac{\Lambda_2}{2}}^{\frac{3\Lambda_2}{2}}s^{2m_1-\frac12}\re^{-(s-\Lambda_2)^2/w}\dd s
(1+\mathcal{O}(w))\right)+\mathcal{O}(1)\\
=&2\sqrt\pi \Lambda_2^{2m_1-\frac12}C_R^{(+)}
w^{-2m_1}\re^{\Lambda_2^2/w}\left(1+\mathcal{O}(w)\right)+\mathcal{O}(1).
\end{aligned}
\end{equation}
In the last line, we used the Taylor expansion at $s=\Lambda_2$,
\begin{equation}
s^{2m_1-\frac12}
=\Lambda_2^{2m_1-\frac12}
+\left(2m_1-\frac12\right)\Lambda_2^{2m_1-\frac32}(s-\Lambda_2)
+\mathcal{O}\bigl((s-\Lambda_2)^2\bigr).
\end{equation}
Comparing with \eqref{HE:Phi_0_expansion} and using \eqref{HE:DCHE_BC0}, we obtain
\begin{equation}
c_+=2\sqrt{\pi} \Lambda_2^{2m_1-\frac12}C_R^{(+)}.
\end{equation}
Combining this with \eqref{HE:CC_c_plus} gives \eqref{HE:main_identity} for $\Re(\delta)>0$ and $\Lambda_2>0$.
We now extend \eqref{HE:main_identity} to the full parameter domain by analytically continuing in $\log\Lambda_2$ and $\delta$. For fixed $m_1,m_2,u$ with ${\rm Re}(\delta)>0$, Lemma~\ref{HE:holomorphy} ensures that both sides of \eqref{HE:main_identity} are holomorphic in $\log\Lambda_2$. Since they agree for $\log\Lambda_2\in\mb R$, the identity theorem extends the equality to all $\log\Lambda_2\in\mb C$. Next, fixing $m_1,u$ and $\log\Lambda_2$, Lemma~\ref{HE:holomorphy} also implies that both sides are holomorphic functions of $\delta=1+m_1+m_2$ on the  domain $\mb C\setminus\mb Z_{\leq 0}$. Since they agree for ${\rm Re}(\delta)>0$, a second application of the identity theorem extends \eqref{HE:main_identity} throughout $\mb C\setminus\mb Z_{\leq 0}$.

It remains to prove \eqref{HE:rotation_identity}. For arbitrary values of the parameters, the transformation
\begin{equation}
(T\phi)(w)=\re^{-w}\phi(\re^{-\ri\pi}w)
\end{equation}
maps solutions of the DCHE with parameters $(m_1,m_2,u,\Lambda_{2})$ to solutions with parameters $(m_1,-m_2,u,\Lambda'_{2})$, where
\begin{equation}
\log\Lambda'_{2}=\log\Lambda_{2}+\frac{\ri\pi}{2}.
\end{equation}
We first take $\log\Lambda_2\in \mathbb R$, and compare solutions on the ray ${\rm arg} w=\pi$. The relevant sectors for $T\bigl(\phi_D^{(0,-)}\bigr)$ and $T\bigl(\phi_D^{(\infty,-)}\bigr)$ on this ray are 
$\theta_0=\theta_\infty=0$. Hence, we are within the sector \eqref{HE:DCHE_sector_minus}. On the other hand, the primed parameters on this ray are $\theta_0'=0$ and $\theta_\infty'=\pi$ and we are within the sectors \eqref{HE:DCHE_sector_minus} and \eqref{HE:DCHE_sector_plus}. Therefore, we can apply the standard asymptotic expansions as in Convention~\ref{HE:Conv_BC_DCHE}. Moreover, along this ray, for the parameters $(m_1,-m_2,u,\Lambda_2')$,  $\phi_D^{(0,-)}$ and $\phi_D^{(\infty,+)}$ are the subleading solutions, and by matching the canonical asymptotic normalisations at $w\to 0^-$ and $w\to -\infty$ as specified in Convention~\ref{HE:Conv_BC_DCHE}, we obtain 
\begin{equation}
T\phi_D^{(0,-)}
=\phi_D^{(0,-)}(w;m_1,-m_2,u,\Lambda'_{2}),
\end{equation}
\begin{equation}
T\phi_D^{(\infty,-)}
=\re^{\ri\pi\delta}\phi_D^{(\infty,+)}(w;m_1,-m_2,u,\Lambda'_{2}).
\end{equation}
Using
\begin{equation}
W(Tf,Tg)(w)=-\re^{-2w}W(f,g)(\re^{-\ri\pi}w),
\end{equation}
we get
\begin{equation}
C_D^{(-)}(m_1,-m_2,u,\Lambda'_{2})
=\re^{\ri\pi[2(1+m_1)-\delta]}
C_D^{(+)}(m_1,m_2,u,\Lambda_{2}),
\end{equation}
Both sides are holomorphic in $(m_1,m_2,u,\log\Lambda_2)$, since the proof of Lemma~\ref{HE:holomorphy} applies also to $C_D^{(-)}$. Thus, this identity can be extended to all values of the parameters, which proves \eqref{HE:rotation_identity}.
\end{proof}

\begin{corollary}[RCHE and DCHE spectral correspondence]
\label{th:HE}
Let $m_1,m_2,u\in\mb C$ and $\Lambda_2\neq0$, with $m_1+m_2\notin\mb Z_{<0}$. Fix the branches as in Convention~\ref{HE:Branch_Conventions}. Then, the isospectrality conclusion of Claim~\ref{HE:NS_isospectral_claim} holds without assuming the NS connection formulae. 
\end{corollary}
\begin{proof}
The boundary conditions in parts $(i)$, $(ii)$ and $(iii)$ of Claim~\ref{HE:NS_isospectral_claim} are equivalent to $C_R^{(+)}=0$, $C_D^{(+)}=0$ and $C_D^{(-)}=0$, respectively. Since the prefactors in \eqref{HE:main_identity} and \eqref{HE:rotation_identity} are finite and non-zero, the result follows from Theorem~\ref{HE:CC_theorem}.  
\end{proof}

\subsection{Consequences for asymptotically flat Myers--Perry black holes}
We begin by recalling the standard radial and angular equations for a massless scalar on an asymptotically flat five-dimensional Myers--Perry black hole \cite{Cveti__2022}. With time dependence $\re^{-\ri\omega t}$ they read
\begin{equation}
\begin{aligned}
&\frac{d}{d\chi}\left(\chi(1-\chi^2)
\frac{dS(\chi)}{d\chi}\right)+\biggl[\lambda+(a^2-b^2)\omega^2\chi^2
-\frac{m^2\chi^2}{1-\chi^2} -\frac{n^2(1-\chi^2)}{\chi^2}\biggr]\chi S(\chi)=0,\\
&\frac1r\frac{d}{dr}\left[\frac{\Delta_{\rm MP}(r)}r\frac{dR}{dr}\right]+\Bigg\{\omega^2(r^2+2M+b^2)-\lambda-m^2-n^2\\
&\hspace{6cm}+\frac{4M^2}{r_+^2-r_-^2}
\left[\frac{r_+^2\varpi_1^2}{r^2-r_+^2}
-\frac{r_-^2\varpi_0^2}{r^2-r_-^2}\right]\Bigg\}R(r)=0,
\end{aligned}
\label{HE:flat_MP_radial_ODE}
\end{equation}
where $\chi = \cos\theta\in[0,1]$,
\begin{equation}
\begin{aligned}
\Delta_{\rm MP}(r)&=(r^2+a^2)(r^2+b^2)-2Mr^2=(r^2-r_+^2)(r^2-r_-^2),
\end{aligned}
\label{HE:flat_MP_Delta}
\end{equation}
and $\varpi_0,\varpi_1$ are the horizon frequency combinations defined after \eqref{HE:flat_radial_mass_dictionary}. The change of variable and radial function
\begin{equation}
\begin{gathered}
z=\frac{r^2-r_-^2}{r_+^2-r_-^2},\\
R(r)=z^{\frac{m_1-m_2}{2}}(z-1)^{\frac{m_1+m_2}{2}}\phi_R(z)
\end{gathered}
\label{HE:flat_MP_radial_to_RCHE}
\end{equation}
brings the radial equation in \eqref{HE:flat_MP_radial_ODE} to the RCHE \eqref{HE:RCHE}, with the dictionary \eqref{HE:flat_radial_mass_dictionary}.

For the angular equation, one has to impose regularity of $S(\chi)$ at $\chi=1$ and $\chi=0$, as in Definition~\ref{def:qnmPM}. For the radial equation , when $\omega\neq0$, we fix the branch
\begin{equation}
\Lambda_2=-\frac{\ri\omega}{2}\sqrt{r_+^2-r_-^2}\neq 0
\label{HE:flat_MP_QNM_scale}
\end{equation}
in the dictionary \eqref{HE:flat_radial_mass_dictionary}, and impose the boundary conditions 
\begin{equation}
\begin{aligned}
R(r)&\propto z^{\frac{m_1-m_2}{2}}(z-1)^{\frac{m_1+m_2}{2}}\phi_R^{(1,+)}(z),\\
R(r)&\propto z^{\frac{m_1-m_2}{2}}(z-1)^{\frac{m_1+m_2}{2}}\phi_R^{(\infty,-)}(z),
\label{HE:flat_MP_radial_QNM_BC}
\end{aligned}
\end{equation}
with the local solutions defined in Convention~\ref{HE:Conv_BC_RCHE}. Through \eqref{HE:flat_MP_radial_to_RCHE}, they correspond to the ingoing behaviour at the outer horizon,\footnote{ We take $
-\frac{3\pi}{2}<\im\log(-\ri\omega)<\frac{3\pi}{2}
$ so that we lie inside the sector \eqref{HE:RCHE_sector_minus}.}
\begin{equation}
R(r)\propto(r-r_+)^{-\frac{\ri Mr_+\varpi_1}{r_+^2-r_-^2}}\bigl(1+\mathcal{O}(r-r_+)\bigr),\qquad r\to r_+,
\label{HE:flat_MP_R_horizon_asymptotic}
\end{equation}
and to the outgoing behaviour at infinity,
\begin{equation}
R(r)\propto r^{-3/2}\re^{\ri\omega r}\bigl(1+\mathcal{O}(r^{-1})\bigr),\qquad r\to+\infty.
\label{HE:flat_MP_R_infinity_asymptotic}
\end{equation}
For $\omega=0$, the angular and radial equations \eqref{HE:flat_MP_radial_ODE} reduce to hypergeometric equations. In this case, regularity of the angular solution gives $\lambda +m^2+n^2 = \ell (\ell+2)$ for some $\ell \in\mb Z_{\geq 0}$, while the boundary condition \eqref{HE:flat_MP_R_infinity_asymptotic} is replaced by
\begin{equation}
    R(r)\propto r^{-\ell-2}\bigl(1+\mathcal O(r^{-2})\bigr).
    \label{HE:MP_flat_omega0_BC_inf}
\end{equation}
The condition \eqref{HE:flat_MP_R_horizon_asymptotic} remains unchanged, with $\varpi_1$ evaluated at $\omega=0$.

\begin{corollary}[Isospectral radial equation for asymptotically flat Myers--Perry]
\label{HE:flat_MP_isospectral}
Consider a massless scalar on an asymptotically flat five-dimensional Myers--Perry black hole with $a\geq b>0$ and $2M>(a+b)^2$.
Let $\omega\neq0$ and assume that the parameters \eqref{HE:flat_radial_mass_dictionary} satisfy the hypotheses of Corollary~\ref{th:HE}, with the convention \eqref{HE:flat_MP_QNM_scale}.
The radial QNM equation \eqref{HE:flat_MP_radial_ODE} with canonical ingoing and outgoing boundary conditions \eqref{HE:flat_MP_radial_QNM_BC} is isospectral to the following equation on $x\in(0,\infty)$:
\begin{equation}
\left[f(x)\frac{d}{dx}f(x)\frac{d}{dx}
+\frac{M\omega^2}{8}-V_{\rm MP}(x)\right]Y(x)=0,
\qquad f(x)=\frac{x^2}{(1+x)^2},
\label{HE:flat_MP_isospectral_ODE}
\end{equation}
where
\begin{equation}
\begin{aligned}
V_{\rm MP}(x)={}&\frac{\omega^2}{16}
\left[\frac{(a-b)x^2+a+b}{(1+x)^2}\right]^2
+\frac{(\lambda+m^2+n^2)x^2}{4(1+x)^4}\\
&+\frac{\omega x\bigl[(a-b)(m-n)x^2+(a+b)(m+n)\bigr]}{4(1+x)^4}
+\frac{2x^3}{(1+x)^6}.
\end{aligned}
\label{HE:flat_MP_isospectral_potential}
\end{equation}
The corresponding boundary conditions are
\begin{equation}
\begin{aligned}
Y(x)&\propto (1+x)\,x^{-\ri\eta_+}\,\re^{-\frac{\ri\omega}{4}\left(\ell_+x-\frac{\ell_-}{x}\right)}\,\phi_D^{(0,-)}(w), \\
Y(x)&\propto  (1+x)\,x^{-\ri\eta_+}\,\re^{-\frac{\ri\omega}{4}\left(\ell_+x-\frac{\ell_-}{x}\right)}\,\,\phi_D^{(\infty,-)}(w),
\label{HE:flat_MP_isospectral_BC}
\end{aligned}
\end{equation}
where
\begin{equation}
w=-\frac{\ri\omega\ell_+}{2}\,x,\qquad
\ell_\pm=r_+\pm r_->0,
\end{equation}
and 
\begin{equation}
\eta_+=\frac{M\omega-\frac12(a+b)(m+n)}{\ell_-},\qquad
\eta_-=\frac{M\omega-\frac12(a-b)(m-n)}{\ell_+}.
\label{HE:flat_MP_eta}
\end{equation}
Here $\phi_D^{(0,-)}$ and $\phi_D^{(\infty,-)}$ are the solutions of Convention~\ref{HE:Conv_BC_DCHE} for the DCHE with the dictionary \eqref{HE:flat_radial_mass_dictionary} and $\Lambda_2$ as in \eqref{HE:flat_MP_QNM_scale}.

\end{corollary}
\begin{proof}
The change of variable and wavefunction
\begin{equation}
\begin{gathered}
w=-\frac{\ri\omega(r_++r_-)}{2}x,\\
\phi_D(w)=\frac{x^{\ri\eta_+}}{1+x}
\re^{\frac{\ri\omega}{4}\left[(r_++r_-)x-\frac{r_+-r_-}{x}\right]}Y(x)
\end{gathered}
\label{HE:flat_MP_DCHE_change}
\end{equation}
brings \eqref{HE:flat_MP_isospectral_ODE} to the DCHE \eqref{HE:DCHE} with the dictionary \eqref{HE:flat_radial_mass_dictionary} and $\Lambda_2$ chosen as in \eqref{HE:flat_MP_QNM_scale}. Moreover, the boundary conditions \eqref{HE:flat_MP_isospectral_BC} correspond to
\begin{equation}
    \phi_D(w)\propto \phi_D^{(0,-)},\qquad \phi_D(w)\propto\phi_D^{(\infty,-)}.
\end{equation}

By Corollary~\ref{th:HE} (Claim~\ref{HE:NS_isospectral_claim}), this problem is isospectral to the RCHE \eqref{HE:RCHE} with boundary conditions \eqref{HE:flat_MP_radial_QNM_BC}. As explained above, the latter is equivalent to the original radial equation \eqref{HE:flat_MP_radial_ODE} with the QNM boundary conditions \eqref{HE:flat_MP_radial_QNM_BC}. 
\end{proof}

We also evaluated some QNM frequencies using the shooting method applied to \eqref{HE:flat_MP_isospectral_ODE} and checked agreement with the values in Table II from \cite{Huang:2025wom} for all massless cases.

\begin{corollary}[Absence of exponentially growing modes \cite{Cveti__2022}]
\label{HE:flat_MP_mode_stability}
Consider a massless scalar on an asymptotically flat five-dimensional Myers--Perry black hole with $a\geq b>0$ and $2M>(a+b)^2$.  Let $\im(\omega)>0$ and let $\lambda$ be a separation constant for which the angular equation in
\eqref{HE:flat_MP_radial_ODE} admits a  non-trivial smooth solution.
Then the radial equation in \eqref{HE:flat_MP_radial_ODE}
admits no non-trivial solution satisfying the ingoing boundary condition at the outer horizon $r=r_+$ and the outgoing boundary condition at infinity $r\to+\infty$.
\end{corollary}
\begin{proof}
The auxiliary radial equation \eqref{HE:flat_MP_isospectral_ODE} is equivalent to Eq.~(2.25) of \cite{Cveti__2022}, and  the boundary conditions \eqref{HE:flat_MP_isospectral_BC}
correspond precisely to Eqs.~(2.37) and (2.44) of \cite{Cveti__2022}. It was proved in \cite{Cveti__2022} that this auxiliary problem admits no non-trivial solutions with $\im(\omega)>0$ satisfying these boundary
conditions.  Therefore, no such modes exist for \eqref{HE:flat_MP_isospectral_ODE} with
\eqref{HE:flat_MP_isospectral_BC}. 
The dictionary~\eqref{HE:flat_radial_mass_dictionary} gives 
\begin{equation}\label{eq:masssum}
{\rm Re}(m_1+m_2)=\frac{2Mr_+}{r_+^2-r_-^2}{\im }(\omega).
\end{equation}
In particular for ${\im }(\omega)>0$ the condition $
m_1+m_2\notin\mathbb Z_{<0}$ is always satisfied.
Hence by Corollary~\ref{HE:flat_MP_isospectral},
the absence of modes with ${\im }(\omega)>0$ also holds for the original radial equation \eqref{HE:flat_MP_radial_ODE}
with the ingoing and outgoing boundary conditions \eqref{HE:flat_MP_radial_QNM_BC}.
\end{proof}

\begin{corollary}[Absence of real-frequency modes]
\label{HE:flat_MP_real_mode_stability}
Consider a massless scalar on an asymptotically flat five-dimensional Myers--Perry black hole with $a\geq b>0$ and $2M>(a+b)^2$. Let  $\omega\in\mathbb R$ and $\lambda$ be a separation constant for which the angular equation in
\eqref{HE:flat_MP_radial_ODE} admits a  non-trivial smooth solution. Then
there are no non-trivial solutions of the radial equation  \eqref{HE:flat_MP_radial_ODE}  satisfying the ingoing boundary condition at the outer horizon $r=r_+$, and the outgoing boundary condition at infinity $r\to+\infty$. 
\end{corollary}
\begin{proof}
For real $\omega$, the same integration-by-parts argument as in the proof of Proposition~\ref{MPdS:direct_real_frequency_bound}, leading to \eqref{MPdS:direct_real_angular_identity}, gives $\lambda\in\mathbb R$. Here it is applied to the massless asymptotically flat limit of the angular equation \eqref{MPdSdiff:Angular_ODE}, with the boundary terms again vanishing by regularity at the rotation axes.
We first assume $\omega\neq0$. The dictionary \eqref{HE:flat_radial_mass_dictionary} gives \eqref{eq:masssum}. Hence, for $\omega\in\mathbb R\setminus\{0\}$, we always have $ m_1+m_2 \notin\mathbb Z_{<0}$.
With $\Lambda_2$ given by \eqref{HE:flat_MP_QNM_scale}, we choose
$\im\log\Lambda_2=-\operatorname{sgn}(\omega)\pi/2$.
This gives
$\theta_0=\theta_\infty=-\operatorname{sgn}(\omega)\pi/2$.  Since $x>0$, both phases lie
strictly inside the sector \eqref{HE:DCHE_sector_minus}.
Moreover, since $\Lambda_2\neq0$, Corollary~\ref{HE:flat_MP_isospectral} allows us to use the isospectral equation \eqref{HE:flat_MP_isospectral_ODE} with boundary conditions \eqref{HE:flat_MP_isospectral_BC}.
For real $\omega$ and $\lambda$, the potential \eqref{HE:flat_MP_isospectral_potential} is real. Let $f(x)$ be as in \eqref{HE:flat_MP_isospectral_ODE}. It follows that
\begin{equation}
J_{\rm MP}=f(x)\im\left(\overline Y\frac{dY}{dx}\right)
\label{HE:flat_MP_real_current}
\end{equation}
is constant. Indeed, equation \eqref{HE:flat_MP_isospectral_ODE} gives
\begin{equation}
\frac{dJ_{\rm MP}}{dx}
=\im\left[f(x)\left|\frac{dY}{dx}\right|^2
-\frac{M\omega^2/8-V_{\rm MP}(x)}{f(x)}|Y|^2\right]=0.
\end{equation}
Let us write the boundary conditions \eqref{HE:flat_MP_isospectral_BC} as
\begin{equation}
\begin{aligned}
Y(x)&=B_0x^{-\ri\eta_+}\re^{\frac{\ri\omega\ell_-}{4x}}\bigl[1+\mathcal{O}(x)\bigr],&&x\to0^+,\\
Y(x)&=B_\infty x^{\ri\eta_-}\re^{\frac{\ri\omega\ell_+x}{4}}\bigl[1+\mathcal{O}(x^{-1})\bigr],&&x\to+\infty.
\end{aligned}
\end{equation}
Since $\eta_\pm\in\mathbb R$, replacing in \eqref{HE:flat_MP_real_current} yields
\begin{equation}
J_{\rm MP}(0)=-\frac{\omega\ell_-}{4}|B_0|^2,
\qquad
J_{\rm MP}(\infty)=\frac{\omega\ell_+}{4}|B_\infty|^2.
\end{equation}
Conservation of this current and $\omega\neq0$ imply
\begin{equation}
\ell_-|B_0|^2+\ell_+|B_\infty|^2=0.
\label{HE:flat_MP_real_flux}
\end{equation}
As $\ell_\pm>0$, this is impossible for nonzero $B_0,B_\infty$. Thus there is no non-trivial mode of the isospectral problem, and Corollary~\ref{HE:flat_MP_isospectral} gives the same conclusion for the original radial equation. 

It remains to consider the case $\omega=0$. The boundary condition at $r=r_+$ remains unchanged, while as $r\to\infty$ we impose \eqref{HE:MP_flat_omega0_BC_inf}. We work directly on the original equation \eqref{HE:flat_MP_radial_ODE}, which has real coefficients. Hence, the current
\begin{equation}
J_0(r)=\frac{\Delta_{\rm MP}(r)}{r} \im\left(\overline R \frac{dR}{dr}\right)
\end{equation}
is constant. The boundary conditions give
\begin{equation}
J_0(\infty)=0,
\qquad
J_0(r_+)=-2Mr_+\varpi_1|A_+|^2,
\end{equation}
where $A_+$ is the ingoing horizon amplitude. A non-trivial ingoing solution has $A_+\neq 0$, and $J_0(r_+)=J_0(\infty)$ implies $\varpi_1=0$. Multiplying the radial equation \eqref{HE:flat_MP_radial_ODE} by $r\overline R$ and integrating by parts, with $\omega=\varpi_1=0$ and $\lambda+m^2+n^2=\ell(\ell+2)$, gives
\begin{equation}
\int_{r_+}^{\infty} \left[ \frac{\Delta_{\rm MP}(r)}{r}|R'|^2 +r\left(\ell(\ell+2) +\frac{4M^2r_-^2\varpi_0^2} {(r_+^2-r_-^2)(r^2-r_-^2)} \right)|R|^2 \right]\,dr=0.
\end{equation}
The boundary term that comes from integrating by parts vanishes by horizon regularity and decay of $R$ at infinity. Since every term in the integrand is non-negative and $\Delta_{\rm MP}(r)>0$ for $r>r_+$, we obtain $R'=0$. The decay at infinity then forces $R=0$, completing the proof.
\end{proof}

\begin{remark} The result of Claim~\ref{HE:NS_isospectral_claim} and Corollary~\ref{th:HE}, part (iii), is also interesting for asymptotically flat extremal Kerr black holes as anticipated by \cite{Hatsuda:2020iql, Casals:2021ugr}. Perturbation equations in these backgrounds typically have two irregular singularities of rank $1$, at the black-hole horizon and spatial infinity, so the equation is a DCHE. The usual Frobenius construction does not apply at these irregular singular points, which complicates the use of Leaver's method to compute QNM frequencies numerically. By contrast, the RCHE has two regular singularities, around which Frobenius expansions can be constructed. Claim~\ref{HE:NS_isospectral_claim} and Corollary~\ref{th:HE} therefore offer a way to compute the QNM spectrum of extremal black holes by translating the DCHE spectral problem into an RCHE problem, to which Leaver's method is easier to apply. 
\end{remark}

\section{Rotating topological stars}\label{sec:RTS}

Topological stars were introduced in \cite{Bah_2021,Bah:2020pdz} as smooth, horizonless solutions of five-dimensional Einstein--Maxwell theory that are asymptotic to $\mathbb{R}^{1,3}\times S^1$. A first rotating generalisation, referred to as a rotating topological star (RTS), was constructed in \cite{Bianchi:2025uis} within five-dimensional minimal supergravity.
This family interpolates between rotating black strings and static topological stars. In the regime of interest here, the gravity configuration does not have a horizon which is instead replaced by a smooth cap. More general/different rotating topological stars  have subsequently been constructed in \cite{Heidmann:2025pbb,BenaLochet:2025}. See also \cite{BiniDiRusso:2025,BianchiBiniDiRusso:2024,Melis:2025iaw} for other recent developments in the context of topological stars which go beyond QNMs.

In this section, we prove the absence of exponentially growing modes for scalar perturbations of the RTS family of \cite{Bianchi:2025uis}.\footnote{
The absence of exponentially growing scalar modes for non-rotating topological stars follows directly from Lemma~\ref{MPdS:Stability_Lemma}.  Similarly for odd-parity perturbations admitting decoupled master equations, see Appendix~\ref{app:NRTS_odd}. Numerical studies  of stability for non-rotating topological stars were presented in \cite{Bianchi:2023sfs,Heidmann:2023ojf,Cipriani:2024ygw,Bena:2024hoh,Bolokhov:2025aqy,Dima:2025zot,Dima:2024cok,MassimoFuzzballsLoveReal}.} More precisely, Theorem~\ref{RTS:MainThm} shows that there are no non-trivial separated solutions which are regular at the cap, outgoing at infinity, and have frequency $\omega$ with $\im(\omega)>0$. We further show that, at nonzero real frequencies $\omega\in \mathbb{R}\setminus\{0\}$, modes satisfying the prescribed boundary conditions must be  bound states exponentially decaying at spatial infinity (Theorem~\ref{RTS:RealAxisThm}). Using the CHE isospectrality proved in Appendix~\ref{app:iso_CHE}, we obtain stronger constraints on the parameter region in which bound states may exist (Theorem~\ref{RTS:MS_improved_bound_thm}). Finally, we exhibit explicit examples of such bound states right at the boundary of this domain (Proposition~\ref{RTS:explicit_bound_state} and Remark~\ref{RTS:numerical_bound_states}).

\subsection{Geometric and spectral setup}
We parametrise the geometry by $r_b>r_s>0$, $a\geq0$, and define the auxiliary parameters $a_s,a_b\geq0$ through
\begin{equation}
a^2 = a_b^2 - a_s^2, \qquad r_s a_b^2 = r_b a_s^2.
\label{RTS:parameter_relations}
\end{equation}
The parameter $a$ controls the rotation, with $a=0$ recovering the static topological stars of \cite{Bah_2021,Bah:2020pdz}. In this limit, $r_b$ is the radius of the smooth cap, where the compact circle shrinks to zero size. The parameter $r_s$  has a natural interpretation in the static black-string phase, characterised by $r_s>r_b$, where it gives the event-horizon radius.

For general $a\geq0$, we define
\begin{equation}
r_{\pm} = \frac{r_s+r_b}{2} \pm \sqrt{\rb{\frac{r_s-r_b}{2}}^2 + a^2}.
\end{equation}
In this case, the circle shrinks to zero size at $r=r_+$. Note that, in the static limit, $r_+=r_b$ and $r_-=r_s$.
Let $t\in\mb R$, $r\in[r_+,+\infty)$, $\theta\in[0,\pi]$, and $\phi\in[0,2\pi)$. 
The coordinate $y$ parametrises the compact Kaluza--Klein direction and is subject to the global identifications discussed below. 
The metric of an RTS is \cite[eq.~(3.4)]{Bianchi:2025uis}
\begin{equation}
\begin{split}
ds^2 = & -\rb{1-\frac{r_s r}{\Sigma} +r_s r_b a_s^2\frac{\chi^2}{\Sigma^2}}dt^2 +\rb{1-\frac{r_b r}{\Sigma} -r_s r_b a_b^2\frac{\chi^2}{\Sigma^2}}dy^2 +\Sigma\rb{\frac{dr^2}{\Delta}+\frac{d\chi^2}{1-\chi^2}} \\
&+\frac{1-\chi^2}{\Sigma} \Sb{ \rb{r^2-a^2}^2 +a^2\rb{1-\chi^2}\Delta -r_s r_b a^2\frac{r^2\rb{1-\chi^2}}{\Sigma} }d\phi^2 +2r_s r_b a_s a_b\frac{\chi^2}{\Sigma^2}dt\,dy\\
&-2\frac{1-\chi^2}{\Sigma} \Sb{r_s a_s\rb{r+r_b a^2\frac{\chi^2}{\Sigma}}dt\,d\phi-r_b a_b\rb{r+r_s a^2\frac{\chi^2}{\Sigma}}dy\,d\phi},\\
\end{split}
\label{RTS:metric}
\end{equation}
where 
\begin{equation}
\Sigma = r^2 - a^2 \chi^2 \qquad \Delta = (r-r_s)(r-r_b) - a^2
=(r-r_+)(r-r_-),
\label{RTS:Sigma_Delta}
\end{equation}
and $\chi=\cos\theta$. We would like to warn the reader that our convention for $a$ differs from
that adopted in Ref. \cite{Bianchi:2025uis}. More precisely,
\be
\left.a^2\right|_{\text{\rm Ref. \cite{Bianchi:2025uis}}}=-a^2.
\ee
Regularity of the geometry also requires the following condition \cite{Bianchi:2025uis}
\begin{equation}
    a^2 = \frac{h^2(r_b-r_s)^2}{4(q^2-h^2)},\qquad 0\leq h<q,
    \label{RTS:a_quantisation}
\end{equation}
where $h,q$ are coprime integers.

The equation that governs massive scalar perturbations in this geometry separates using the ansatz
\begin{equation}
\Psi(x) =\re^{- \ri\omega t + \ri m\phi + \ri p y} S(\chi) R(r),
\label{RTS:separation_ansatz}
\end{equation}
where $\omega,p\in\mb C$, $m\in\mb Z$. The resulting angular and radial ODEs were derived for the massless case in  \cite[eqs.~(5.5-5.6)]{Bianchi:2025uis}. After introducing a mass $\mu\in\mb R_{\geq 0}$ and, for later convenience, defining the squared wavenumber
\begin{equation}
    k^2=\omega^2-p^2-\mu^2,
    \label{RTS:k_definition}
\end{equation}
the equations read
\begin{equation}
    \begin{split}
        &\frac{d}{d\chi}\left((1-\chi^2)\frac{d}{d\chi}S(\chi)\right) + \left(\lambda - \frac{m^2}{1-\chi^2} + a^2 k^2(1- \chi^2)\right)S(\chi)=0, \\
        &\frac{d}{dr}\left(\Delta(r)\frac{dR(r)}{dr}\right)+\left(-\lambda + \frac{\mathcal C(r)}{\Delta(r)}\right)R(r)=0,
    \end{split}
    \label{RTS:ODE}
\end{equation}
where $\lambda\in\mb C$ is the separation constant\footnote{This is related to the separation constant $A\in\mb C$ used in \cite{Bianchi:2025uis} by
\begin{equation}
    \lambda = A-a^2k^2,
\end{equation}}
and 
\begin{equation}
\mathcal{C}(r)=-a^2k^2\Delta(r)+\sum_{j=0}^4 c_j r^j,
\end{equation} 
with coefficients $c_j\in\mb C$
\begin{equation}
    \begin{split}
        c_0 & = -r_br_s(p^2 a_b^2 + \omega^2 a_s^2) - m^2 a^2 + 2 r_b r_s (-mpa_b + p\omega a_ba_s + m\omega a_s), \\
        c_1 & = -a^2 (\omega^2 r_s - p^2 r_b) + 2 m (pa_br_b - \omega a_s r_s),\\
        c_2 & = -a^2 k^2-r_br_s\mu^2,\\
        c_3 & = (p^2+\mu^2)r_s -(\omega^2-\mu^2) r_b,\\
        c_4 & = k^2.\\
    \end{split}
\end{equation}
The geometry ends in a cap at $r=r_+$, so the ingoing boundary condition that is usually imposed at a black hole horizon is replaced by regularity at the cap. It was shown in \cite{Bianchi:2025uis} that a completely smooth solution exists only if the coordinates obey twisted periodic identifications, which implies \cite[eq.~(5.3)]{Bianchi:2025uis} 
\begin{equation}
(p-\xi^t \omega) R_y - \frac{m h}{q}\in\mathbb Z,
\label{RTS:p_constraint}
\end{equation}
where $h,q$ are the same coprime integers that appeared in the quantisation condition \eqref{RTS:a_quantisation}, while $\xi^t$ and $R_y$ are defined as
\begin{equation}
\xi^t = \left(\frac{r_s}{r_b}\right)^{\frac 32}\frac{r_+-r_b}{r_+-r_s} \in [0,1), \qquad R_y = \frac{2r_b^{3/2}(r_+-r_s)}{\sqrt{r_b-r_s}(2r_+-r_b-r_s)}.
\end{equation}
The corresponding global identifications are
\begin{equation}
(t,\phi,y)\sim(t,\phi+2\pi,y)
\sim\left(t+2\pi R_y\xi^t,
\phi-\frac{2\pi h}{q},y+2\pi R_y\right).
\end{equation}
Requiring the scalar field \eqref{RTS:separation_ansatz} to be single-valued under these identifications gives the constraint \eqref{RTS:p_constraint}.
For $\omega\in\mb C$, the constraint \eqref{RTS:p_constraint} can be satisfied only by taking $p\in\mb C$. For later convenience, let us introduce the parameter $\eta\in\mb R$ so that
\begin{equation}
p = \eta+\xi^t\omega, \qquad \eta = \frac{1}{R_y}\rb{n + \frac{mh}{q}}, \qquad n\in\mb Z.
\label{RTS:eta_def}
\end{equation}
Note that the condition \eqref{RTS:eta_def} implies a quantisation of $\eta$. However, we will not need this restriction in the proofs that follow, since our results hold for arbitrary $\eta\in\mathbb R$, and hence for its allowed discrete values. This condition will, however, be used to find numerical bound states at the end of this section. The same applies to the  condition \eqref{RTS:a_quantisation} on $a^2$.

We also introduce the parameters $\alpha$, $\beta$, and $\gamma$ as follows
\begin{equation}
    \alpha = \frac{\sqrt{-\mc C(r_+)}}{r_+-r_-}, \qquad
    \beta = r_s\mu^2-(r_b-r_s)p^2, \qquad
    \gamma = \frac{\sqrt{-\mc C(r_-)}}{r_+-r_-}.
    \label{RTS:alpha_beta_definition}
\end{equation}
The parameters $\alpha$ and $\beta$ control the asymptotic behaviour of the solutions to the radial ODE \eqref{RTS:ODE}. Using \eqref{RTS:eta_def}, it is easy to see that
\begin{equation}
\mc C(r_+) 
=
-\left[
am-\frac{r_b^{3/2}(r_+-r_s)}{\sqrt{r_b-r_s}}
\eta
\right]^2 \leq 0,
\label{RTS:Cr+_ineq}
\end{equation}
from which it follows that $\sqrt{-\mc C(r_+)}\in \mathbb{R}_+$, and hence $\alpha\geq 0$.
Moreover, we use the principal square root in the definition of $\gamma$, so $\gamma\geq0$ for real $\omega,p$, that is
\begin{equation}
 \gamma = \frac{\left|am-\frac{r_b^{3/2}(r_--r_s)p-r_s^{3/2}(r_--r_b)\omega}{\sqrt{r_b-r_s}}\right|}{r_+-r_-}
        \qquad \text{for } \omega,p\in\mb R.
\end{equation}
\begin{convention}
\label{RTS:k_branch_remark}
Let $k\in\mb C$ be defined as in \eqref{RTS:k_definition}. The branch is fixed by taking $k>0$ for $\omega,p,\mu\in\mb R$ with $\omega^2>p^2+\mu^2$ and $\omega>0$, and analytically continuing this for $\omega\in\mb C$ so that ${\im}k>0$ whenever $\im\omega>0$ and  ${\im}k<0$ whenever $\im\omega<0$. 
For $\omega\in\mb R$ and $\omega^2<p^2+\mu^2$, $k$ has a branch cut. In this case we consider the boundary value from the upper half-plane, so that $k=\ri\kappa$, with $\kappa>0$.
\end{convention}

The radial equation can be recast as a confluent Heun equation. For a massless scalar, this was derived in \cite{Bianchi:2025uis}.
\begin{lemma}
\label{RTS:MS_CHE_form_Lemma}
Assume $k\neq0$. Let $z=(r-r_-)/(r_+-r_-)$, so that the interval $r\in(r_+,\infty)$ corresponds to $z\in(1,\infty)$. The radial ODE in \eqref{RTS:ODE} can be written as the CHE \eqref{HE:CHE}, where
\begin{equation}
\Psi(z) =\sqrt{z(z-1)} R\bigl(r_-+(r_+-r_-)z\bigr).
\label{RTS:MS_function_redefinition}
\end{equation}
The parameters of the CHE are related to those of the RTS by the following dictionary
\begin{equation}
\begin{aligned}
m_1&=\alpha+\gamma, \qquad m_2=\alpha-\gamma, \qquad m_3=-\frac{\ri}{2k}\bigl[(r_b+2r_s)k^2+\beta\bigr],\\
\Lambda_3&=-2\ri k(r_+-r_-),\\
u&=\frac 14 + \lambda + r_br_s\mu^2 - \frac12(r_b^2+r_br_s+4r_s^2)k^2 - \frac32 (r_b+r_s)\beta.
\end{aligned}\label{RTS:MS_dictionary}
\end{equation}
\end{lemma}
\begin{proof}
The lemma follows immediately by performing the change of variables $r\to z$ and using the definition \eqref{RTS:MS_function_redefinition} to rewrite $R(r)$ in the radial equation \eqref{RTS:ODE}.
\end{proof}

\begin{convention}[Local solution normalisations for the radial equation]
\label{RTS:radial_solution_convention}
We denote by $R^{(r_+,\pm)}(r)$ the local solutions of the radial equation \eqref{RTS:ODE} near the cap $r=r_+$. Away from the resonant values $2\alpha\in\mathbb Z_{\geq0}$, we normalise them so that,
for $k\neq0$, they are related to the normalised CHE solutions of Convention~\ref{HE:local_solutions_CHE} by
\begin{equation}
    R^{(r_+,\pm)}(r)=\frac{(r_+-r_-)^{\pm\alpha}}{\sqrt{z(z-1)}}\,\Psi^{(1,\pm)}(z),
    \qquad z=\frac{r-r_-}{r_+-r_-}.
    \label{RTS:R_cap_CHE}
\end{equation}
This means that
\begin{equation}
R^{(r_+,\pm)}(r) = (r-r_+)^{\pm\alpha} \Bigl(1+\mathcal{O}(r-r_+)\Bigr).
\label{RTS:R_cap_asymptotics}
\end{equation}
At $k=0$, we use \eqref{RTS:R_cap_asymptotics} directly to normalise the nonresonant cap solutions.
In the resonant case, i.e., when $2\alpha\in\mathbb Z_{\geq0}$, $R^{(r_+,+)}$ still has the form \eqref{RTS:R_cap_asymptotics}, while $R^{(r_+,-)}$ may have logarithmic behaviour. Throughout this section, we refer to $R^{(r_+,+)}$ as the regular solution, since in our application $\alpha\geq0$.

At infinity, for $k\neq0$, we define the outgoing ($+$) and incoming ($-$) solutions by
\begin{equation}
    R^{(\infty,\pm)}(r)
    =\frac{(r_+-r_-)^{-1\mp m_3}\re^{\pm\ri k r_-}}{\sqrt{z(z-1)}}\,
    \Psi^{(\infty,\mp)}(z).
    \label{RTS:R_infinity_CHE}
\end{equation}
On the ray $z>1$, we take $\log z\in\mathbb R$. For $\Lambda_3$ in \eqref{RTS:MS_dictionary}, we choose $\im\log\Lambda_3\in(-\pi,\pi]$ for the outgoing solution and $\im\log\Lambda_3\in[0,2\pi)$ for the incoming solution. These choices place the ray $z>1$ inside the corresponding sectors of Convention~\ref{HE:local_solutions_CHE}, so \eqref{HE:CHE_BCinf} gives
\begin{equation}
R^{(\infty,\pm)}(r) = r^{-1\pm\frac{\ri}{2k}\rb{(r_b+2r_s)k^2+\beta}}\re^{\pm \ri k r} \Bigl(1+\mathcal{O}(r^{-1})\Bigr).
\label{RTS:R_infinity_asymptotics}
\end{equation} 
For $k=0$, which only occurs for real $\omega$ and $p$, the asymptotic behaviour at infinity takes a different form, which depends on the sign of $\beta$ as defined in \eqref{RTS:alpha_beta_definition}.
If $\beta<0$, the two solutions have exponential behaviour,
\begin{equation}
R^{(\infty,\pm)}(r)=r^{-3/4}\re^{\mp2\sqrt{-\beta r}}
\left(1+\mathcal{O}(r^{-1/2})\right).
\label{RTS:threshold_exponential_asymptotics}
\end{equation}
If $\beta>0$, they
are oscillatory, 
\begin{equation}
R^{(\infty,\pm)}(r)=r^{-3/4}\re^{\pm2\ri\ {\rm{sign} (\omega)}\sqrt{\beta r}}
\left(1+\mathcal{O}(r^{-1/2})\right).
\label{RTS:threshold_oscillatory_asymptotics}
\end{equation}
Finally, if $\beta=0$, we have
\begin{equation}
R^{(\infty,\pm)}(r)
=r^{-\frac12\mp\sqrt{\frac14+\lambda+r_br_s\mu^2}}
\left(1+\mathcal{O}(r^{-1})\right).
\label{RTS:threshold_power_asymptotics}
\end{equation}
\end{convention}
As mentioned above, the geometry has no horizon and one has to impose regularity at the cap $r=r_+$. Since we defined $\alpha\geq0$, it follows that the regular solution is $R^{(r_+,+)}(r)$.

\begin{definition}[Modes and Spectrum]
\label{RTS:Modes_definition}
\label{RTS:physically_relevant_solutions}
    A frequency $\omega\in\mathbb C$ is called a mode of a rotating topological star if, for some $m\in\mathbb Z$ and $p,\lambda\in\mathbb C$ satisfying \eqref{RTS:p_constraint}, there exist non-trivial solutions $S$ and $R$ of the equations \eqref{RTS:ODE} satisfying the following conditions:
    \begin{itemize}
    \item the angular factor $S(\chi)$
    extends smoothly across the rotation axis, at $\chi=\pm1$. In particular,
    $S(\chi)(1-\chi)^{-|m|/2}$ extends holomorphically to $\chi=1$,
    while $S(\chi)(1+\chi)^{-|m|/2}$ extends holomorphically to
    $\chi=-1$;
    \item $R(r)$ is proportional to $R^{(r_+, +)}(r)$ and to $R^{(\infty, +)}(r)$. 
\end{itemize}
We call the corresponding  solution a mode solution. The spectrum of an RTS is the set of all such modes $\omega$.
\end{definition}

\begin{definition}[Bound States]
\label{RTS:BoundStates_definition}
A Bound State is a mode solution of the scalar wave equation with real frequency\footnote{
Some authors also include spatially decaying modes with complex
frequencies in the definition of bound states. Here we reserve the term for modes with real frequency.}  and exponentially decaying behaviour at spatial infinity.
\end{definition}

\subsection{Mode Stability}
\begin{lemma}
\label{RTS:lambda_bound_Lemma}
Let $\im(\omega)>0$, $\mu\geq0$, $p=\eta+\xi^t\omega$ as in
\eqref{RTS:eta_def}, and 
\begin{equation}
\im\rb{\bar\omega\lambda}>-m^2\im(\omega).
\end{equation}
Then the angular equation in \eqref{RTS:ODE} admits no non-trivial solution $S$ for which 
$S(\chi)$
    extends smoothly across the rotation axis, as in Definition~\ref{RTS:Modes_definition}. 
\end{lemma}
\begin{proof}
The angular equation in \eqref{RTS:ODE} can be written as
\eqref{MPdS:General_ODE}, with $z=\chi$, $p_S(\chi)=1-\chi^2$, and
\begin{equation}
Q_S(\chi)=\lambda-\frac{m^2}{1-\chi^2}
+a^2k^2(1-\chi^2).
\end{equation}
For a smooth angular solution, the boundary term satisfies
\begin{equation}
\lim_{\chi\to\pm1}(1-\chi^2)\overline{S(\chi)}S'(\chi)=0.
\end{equation}
Using $k^2= \omega^2-p^2-\mu^2$ and
$p=\eta+\xi^t\omega$, we find
\begin{equation}
\begin{split}
\im\rb{\bar\omega Q_S(\chi)}={}&\im\rb{\bar\omega\lambda}\\
&+\left[\frac{m^2}{1-\chi^2}
+a^2(1-\chi^2)\left(\abs{\omega}^2\bigl(1-(\xi^t)^2\bigr)
+\eta^2+\mu^2\right)\right]\im(\omega).
\end{split}
\end{equation}
Since $\xi^t\in[0,1)$, $\chi\in(-1,1)$, and $\im(\omega)>0$, the hypotheses
of this lemma give
\begin{equation}
\begin{split}
\im\rb{\bar\omega Q_S(\chi)}
>{}&\left[\frac{m^2\chi^2}{1-\chi^2}
+a^2(1-\chi^2)\left(\abs{\omega}^2\bigl(1-(\xi^t)^2\bigr)
+\eta^2+\mu^2\right)\right]\im(\omega)\\
\geq{}&0.
\end{split}
\end{equation}
All the assumptions of Lemma~\ref{MPdS:Stability_Lemma} are therefore
satisfied on $I=(-1,1)$, and hence $S=0$.
\end{proof}

\begin{theorem}[Absence of modes with $\im(\omega)>0$]
\label{RTS:MainThm}
Let $\lambda$ be a separation constant for which the angular equation
in \eqref{RTS:ODE} admits a non-trivial smooth solution, as in Definition~\ref{RTS:Modes_definition}. Assume that
$\im(\omega)>0$, $\mu\geq0$ and $p=\eta+\xi^t\omega$ as in \eqref{RTS:eta_def}. Then the radial equation
in \eqref{RTS:ODE} admits no
non-trivial solution which is regular at the cap $r=r_+$ and outgoing at
infinity. Consequently, there are no non-trivial solutions satisfying
the mode conditions of Definition~\ref{RTS:Modes_definition}.
\end{theorem}
\begin{proof}
By hypothesis, the angular solution is non-trivial. Hence
Lemma~\ref{RTS:lambda_bound_Lemma} implies
$\im(\bar\omega\lambda)\leq-m^2\im(\omega)$. To show that no solution exists to the radial equation \eqref{RTS:ODE}, we apply
Lemma~\ref{MPdS:Stability_Lemma}. Note that the equation can be written as
\begin{equation}
\frac{d}{dr}\left(p(r)\frac{dR}{dr}\right)
+Q_\omega(r)R=0,
\label{RTS:Radial_ODE_SL}
\end{equation}
where
\begin{equation}
p(r)=\Delta(r),
\qquad
Q_\omega(r)=-\lambda+\frac{\mc C(r)}{\Delta(r)}.
\end{equation}
The relevant interval for Lemma~\ref{MPdS:Stability_Lemma} is $I=(r_+,\infty)$.
The mode conditions require the solution to be proportional to both
$R^{(r_+,+)}$  and $R^{(\infty,+)}$. Therefore, at the cap we can use the asymptotic behaviour of $R^{(r_+,+)}$ to find
\begin{equation}
\begin{aligned}
\lim_{r\to r_+}\Delta(r)\overline{R(r)}R'(r)
=\lim_{r\to r_+}
(r_+-r_-)\alpha
(r-r_+)^{2\alpha}
\bigl(1+\mathcal{O}(r-r_+)\bigr)
=0.
\end{aligned}
\end{equation}
The same result is found for $\alpha=0$, since the logarithmic branch is excluded by the assumed asymptotic behaviour. At infinity, the relevant behaviour depends on $k$. For $\im(\omega)>0$, we have $\im(k)>0$ (see Convention~\ref{RTS:k_branch_remark}), from which $k\neq0$ follows. Thus, the solution goes asymptotically as \eqref{RTS:R_infinity_asymptotics} and we find
\begin{equation}\begin{aligned}
\lim_{r\to\infty}\Delta(r)\overline{R(r)}R'(r)=\lim_{r\to\infty}\ri k
r^{-\im\Sb{{\frac{1}{k}\rb{(r_b+2r_s)k^2+\beta}}}}
\re^{-2\im(k)r}
\left(1+\mathcal{O}(r^{-1})\right)=0.
\end{aligned}\end{equation}
After substituting $p=\eta+\xi^t\omega$, the function $\mc C(r)$ becomes a quadratic
polynomial in $\omega$, which is the only complex parameter
\begin{equation}
\mc C(r)=\widehat{\mc C}_2(r)\omega^2
+\widehat{\mc C}_1(r)\omega+\widehat{\mc C}_0(r).
\label{RTS:hat_C_decomposition}
\end{equation}
The real coefficients $\widehat{\mc C}_i(r)$ are given explicitly in
Appendix~\ref{app:RTS}, see \eqref{RTS:C2hat} and
\eqref{RTS:C1C0hat}.
It follows that
\begin{equation}
\im\rb{\bar\omega Q_\omega(r)}
=-\im\rb{\bar\omega\lambda}
+\frac{\abs{\omega}^2\widehat{\mc C}_2(r)
-\widehat{\mc C}_0(r)}{\Delta(r)}\im(\omega).
\label{RTS:ImQ1}
\end{equation}
Using the angular bound above, we obtain
\begin{equation}
\im\rb{\bar\omega Q_\omega(r)}
\geq\frac{\abs{\omega}^2\widehat{\mc C}_2(r)
+m^2\Delta(r)-\widehat{\mc C}_0(r)}{\Delta(r)}\im(\omega)>0.
\label{RTS:im_omega_Q}
\end{equation}
The last inequality follows from the positive decompositions given in
Appendix~\ref{app:RTS}. All the assumptions of
Lemma~\ref{MPdS:Stability_Lemma} are therefore satisfied, and $R=0$.
\end{proof}

\begin{remark}
A straightforward application of Lemma~\ref{MPdS:Stability_Lemma} was enough in this case, without the need for SW mass symmetry. For more generic topological stars such as those constructed in \cite{Heidmann:2025pbb}, an analogue of SW mass symmetry may instead become necessary. The separated scalar equation for the solutions of \cite{Heidmann:2025pbb} has more than four singular points, and the relevant gauge-theory setting is the quiver theory studied in \cite{Arnaudo2025}. In this case, establishing isospectrality through the Seiberg--Witten description requires new ingredients that we leave for future work \cite{GiorgiGrassiPedroni:workinprogress}.  \end{remark}

\begin{theorem}[Constraints on real-frequency modes]
\label{RTS:RealAxisThm}
 Let $\omega\in\mathbb R$, $\mu\geq 0$, let $p=\eta+\xi^t\omega$ as in
\eqref{RTS:eta_def}, and let $\lambda$ be a separation constant for which the
angular equation in \eqref{RTS:ODE} admits a non-trivial smooth solution, as in Definition~\ref{RTS:Modes_definition}.
Assume $(\omega,p,\mu)\neq(0,0,0)$. If the radial equation \eqref{RTS:ODE} admits a real-frequency non-trivial mode, then it is necessarily a bound state with 
\begin{equation}
    k^2<0, \qquad \beta >-r_bk^2.
\end{equation}
\end{theorem}

\begin{proof}
For real $\omega$, and hence real $p$ and $k^2$, multiplying the angular equation in \eqref{RTS:ODE} by $\overline S$ and integrating by parts, as in \eqref{MPdS:direct_real_angular_identity}, gives
\begin{equation}
\begin{split}
\lambda\int_{-1}^{1}\abs{S}^2d\chi
={}&\int_{-1}^{1}\left[
(1-\chi^2)\abs{S'}^2+\frac{m^2}{1-\chi^2}\abs{S}^2
-a^2k^2(1-\chi^2)\abs{S}^2
\right]d\chi.
\end{split}
\label{RTS:real_angular_identity}
\end{equation}
The boundary terms vanish by smoothness at the rotation axes.
The right-hand side is real, independently of the sign of
$k^2$. Since $S\not\equiv0$,
$\int_{-1}^{1}|S|^2d\chi>0$, and hence $\lambda\in\mathbb R$.

Suppose first that $k^2>0$.  The radial equation has real coefficients, so
the radial current
\begin{equation}
\mc J(r)=\frac{\Delta(r)}{2\ri}
\left(\overline{R(r)}R'(r)-R(r)\overline{R'(r)}\right)
\label{RTS:real_current}
\end{equation}
is independent of $r$.  Indeed, differentiating and using the radial
equation together with its complex conjugate gives
\begin{equation}
\begin{split}
\mc J'(r)
&=\frac{1}{2\ri}\left[
\overline R (\Delta R')'-R (\Delta\overline{R}')'
\right]\\
&=\frac{1}{2\ri}\left[
-\left(-\lambda+\frac{\mc C}{\Delta}\right)\abs R^2
+\left(-\lambda+\frac{\mc C}{\Delta}\right)\abs R^2
\right]=0.
\end{split}
\label{RTS:real_current_conservation}
\end{equation}
Here we used that $\lambda$, $\mc C(r)$, and $\Delta(r)$ are real for the frequencies under consideration.  The regular asymptotics at the cap,
\eqref{RTS:R_cap_asymptotics}, give
\begin{equation}
\mc J(r_+)=0.
\end{equation}
On the other hand, by \eqref{RTS:R_infinity_asymptotics}, an outgoing
solution at infinity has the form
\begin{equation}
R(r)=B_{\rm out}R^{(\infty,+)}(r)
=B_{\rm out} r^{-1+\ri\sigma}\re^{\ri kr}
\left(1+\mathcal{O}(r^{-1})\right),
\qquad \sigma\in\mathbb R,
\end{equation}
and therefore
\begin{equation}
\mc J(+\infty)=k\abs{B_{\rm out}}^2.
\end{equation}
Conservation of \eqref{RTS:real_current} implies $B_{\rm out}=0$.
The asymptotic uniqueness of the outgoing solution then gives $R=0$.

We next consider $k^2<0$.  In this case, all three terms on the right-hand side of
\eqref{RTS:real_angular_identity} are non-negative.  Moreover,
$(1-\chi^2)^{-1}\geq1$, and hence
\begin{equation*}
\lambda\int_{-1}^{1}\abs{S}^2d\chi
\geq\int_{-1}^{1}\frac{m^2}{1-\chi^2}\abs{S}^2d\chi
\geq m^2\int_{-1}^{1}\abs{S}^2d\chi.
\end{equation*}
 Therefore
\begin{equation}
\lambda\geq m^2.
\label{RTS:real_lambda_bound}
\end{equation}
Let us consider the radial equation \eqref{RTS:ODE} and introduce $\kappa > 0$ such that $k=\ri\kappa$, as in Convention~\ref{RTS:k_branch_remark}. In this case, the asymptotic expansion \eqref{RTS:R_infinity_asymptotics} of $R^{(\infty,+)}$ reads
\begin{equation*}
\begin{aligned}
R(r)&
=B_{\rm dec} r^{-1{-\rho}}\re^{-\kappa r}
\left(1+\mathcal{O}(r^{-1})\right),\qquad \rho=\frac{(r_b+2r_s)\kappa^2-\beta}{2\kappa}
\in\mathbb R,
\end{aligned}
\end{equation*}
where $B_{\rm dec}\in\mb C$ is a constant. Note that in this case the solution asymptotically decays at spatial infinity, so modes in this parameter range are bound states as defined in Definition~\ref{RTS:BoundStates_definition}. Using $\Delta(r)=\mathcal{O}(r^2)$, we find
\begin{equation*}
\lim_{r\to\infty}\Delta(r)\overline{R(r)}R'(r)
=\lim_{r\to\infty}\mathcal{O}\left(r^{-2\rho}\re^{-2\kappa r}\right)
=0.
\end{equation*}
At the cap, \eqref{RTS:R_cap_asymptotics} gives
\begin{equation*}
R(r)
=B_{\rm cap}(r-r_+)^\alpha\left(1+\mathcal{O}(r-r_+)\right).
\end{equation*}
If $\alpha>0$, we have
\begin{equation}
    \lim_{r\to r_+}\Delta(r)\overline{R(r)}R'(r)
=\lim_{r\to r_+}\mathcal{O}\left((r-r_+)^{2\alpha}\right)
=0,
\end{equation}
while for $\alpha=0$ we discard the logarithmic branch, so $R(r)$ is regular and the same result follows. Consequently,
\begin{equation}
\left[\Delta(r)\overline{R(r)}R'(r)\right]_{r_+}^{+\infty}=0.
\end{equation}
Multiplying the radial ODE \eqref{RTS:ODE} by $\overline R(r)$ and integrating by parts gives
\begin{equation}
0=\int_{r_+}^{+\infty}\left[
\Delta(r)\abs{R'(r)}^2
+\left(\lambda-\frac{\mc C(r)}{\Delta(r)}\right)
\abs{R(r)}^2\right]dr.
\label{RTS:real_radial_identity}
\end{equation}
Furthermore, we have
\begin{equation}
\begin{split}
m^2\Delta(r)-\mc C(r)
={}&(\Delta+a^2)\left(
m-\frac{a_br_b}{r-r_b}p
+\frac{a_sr_s}{r-r_s}\omega
\right)^2\\
&+\frac{\Delta}{\Delta+a^2}
\Big[
{\kappa^2(r-r_b)\left(r^3-a^2(r-r_s)\right)-r^3\beta+\mu^2 r^2 r_br_s}
\Big].
\end{split}
\label{RTS:real_positive_decomposition}
\end{equation}
For $r>r_+$ one has $\Delta(r)>0$ and $r_b>r_s$. Using $a^2=(r-r_b)(r-r_s)-\Delta(r)$, one can show that
\begin{equation}
r^3-a^2(r-r_s)-r_b r^2=\Delta(r)(r-r_s)+(r-r_b)(2r-r_s)r_s>0,
\end{equation}
from which it follows that
\begin{equation}
r^3-a^2(r-r_s)>r_b r^2.
\end{equation}
This inequality allows us to put a lower bound on \eqref{RTS:real_positive_decomposition}, i.e.
\begin{equation}
\begin{split}
m^2\Delta(r)-\mc C(r)
>\frac{\Delta}{\Delta+a^2}r^2
\Big[
{(r-r_b)\left(\kappa^2r_b-\beta\right) + r_b\left(r_b-r_s\right)p^2}
\Big],
\end{split}
\end{equation}
where we used $r_s\mu^2 -\beta = (r_b-r_s)p^2$. If $\beta\leq r_b\kappa^2$, the right-hand side is non-negative, so
\begin{equation}
m^2\Delta(r)-\mc C(r)>0,\qquad r>r_+,
\label{RTS:real_radial_positive}
\end{equation}
from which it follows that
\begin{equation}
\lambda-\frac{\mc C(r)}{\Delta(r)}\geq \frac{m^2\Delta(r)-\mc C(r)}{\Delta(r)}>0,
\end{equation}
where we used \eqref{RTS:real_lambda_bound} for the first inequality.  Therefore, for every $r>r_+$, both terms in the integrand are non-negative, and the identity can hold only if $R=0$. 
Thus, $\beta\leq r_b\kappa^2$ is a sufficient condition
for the absence of bound states at real $\omega$. Additional frequencies in this regime are excluded by the mass-symmetry criterion in Theorem~\ref{RTS:MS_improved_bound_thm} below. See also Remark~\ref{RTS:massive_bound_states}.

It remains to consider the threshold $k^2=0$. If $\beta<0$, the mode conditions select the solution $R^{(\infty,+)}$ that decays exponentially as $r\to\infty$, which again makes the boundary term vanish. Moreover, \eqref{RTS:real_angular_identity} still gives $\lambda\geq m^2$, while \eqref{RTS:real_positive_decomposition} is strictly positive since $\kappa=0$ and $\beta<0$.  Therefore, the integrated identity \eqref{RTS:real_radial_identity} applies without changes and gives $R=0$ in this case.

If $\beta>0$, the modes are oscillatory, and the radial current \eqref{RTS:real_current} can be used. We still have $\mc J'(r)=0$ and $\mc J(r_+)=0$. Moreover, a mode solution can be written as $R(r)=B_{\rm out}R^{(\infty,+)}(r)$, with the asymptotics for $r\to\infty$ given in \eqref{RTS:threshold_oscillatory_asymptotics}.
This yields
\begin{equation}
    \mc J(+\infty) = {\rm{sign}(\omega)}\abs{B_{\rm out}}^2\sqrt{\beta}.
\end{equation}
Thus, we conclude that $\abs{B_{\rm out}}=0$, from which it follows that $R=0$.

Finally, the last case is when both $k^2=0$ and $\beta=0$. In this case, the modes decay at infinity as the power law given in \eqref{RTS:threshold_power_asymptotics}.
Note that equation \eqref{RTS:real_positive_decomposition} simplifies to
\begin{equation}
\begin{split}
m^2\Delta(r)-\mc C(r)
={}&\left(\Delta(r)+a^2\right)\left(
m-\frac{a_br_b}{r-r_b}p
+\frac{a_sr_s}{r-r_s}\omega
\right)^2+\frac{\Delta(r)}{\Delta(r)+a^2}\mu^2 r^2 r_br_s,
\end{split}
\end{equation}
which is manifestly positive. Moreover, the decaying solution gives
\begin{equation}
\lim_{r\to+\infty}\Delta(r)\overline{R(r)}R'(r)=-\frac{1+\nu}{2}\abs{B_{\rm out}}^2\lim_{r\to+\infty}r^{-\nu}=0,
\end{equation}
where we introduced $\nu=\sqrt{1+4\lambda+4r_b r_s\mu^2}>0$. On the other hand, regularity at the cap gives
\begin{equation}
\lim_{r\to r_+}\Delta(r)\overline{R(r)}R'(r)=0.
\end{equation}
Thus, we can apply the same argument as above to conclude that \eqref{RTS:real_radial_identity} holds, and again the left-hand side is strictly positive unless $R=0$.

\end{proof}

\begin{remark}
    \label{RTS:massive_bound_states}
In \cite{Bah:2025vbr} it was found  that non-rotating topological stars admit bound states, 
i.e. solutions that exponentially
decay at spatial infinity and are regular at the cap. As we will show, the same thing happens for the family of rotating topological stars  considered here. Note that, as a consequence of Theorem~\ref{RTS:RealAxisThm}, if such a solution exists, it must have $k^2<0$ and $\beta>-r_bk^2$. This also implies that $\beta>0$, i.e.
    \begin{equation}
        \mu^2 > p^2\rb{\frac{r_b}{r_s}-1}.
    \end{equation}
This is the bound found in \cite{Bah:2025vbr} for non-rotating topological stars.\footnote{Note that in \cite{Bah:2025vbr} they denote by $p$ an integer, which is related to their KK momentum $k$ by $k = p/R_y$. Here, instead, we use $p$ for the KK momentum.} Theorem~\ref{RTS:RealAxisThm} gives an extension of this bound for the rotating topological stars. Moreover, as we will see below in Theorem~\ref{RTS:MS_improved_bound_thm}, using SW mass symmetry this bound can be improved.
\end{remark}

\subsection{SW mass symmetry and real-frequency exclusion }
\label{RTS:mass_symmetry_gap}

In this section we apply SW mass symmetry to investigate whether this mechanism can provide additional information on the existence of bound states. Theorem~\ref{RTS:RealAxisThm} already provides a bound on the possible masses for which such a state may exist, i.e. $\beta>-r_bk^2$, together with $k^2<0$. In this section we focus on this parameter range. Note that $\omega\in\mb R$ together with \eqref{RTS:eta_def} implies $p\in\mb R$, as in the previous section. For later convenience, let us work with the parameter $\kappa>0$ such that $k = \ri\kappa$, as in the proof of Theorem~\ref{RTS:RealAxisThm}.

We now apply Corollary~\ref{HE:CHE_isospectral_corollary} to exchange $m_2$ and $m_3$.
Let us take the solutions $\Psi^{(1,\pm)}(z)$ and $\Psi^{(\infty,\pm)}(z)$ defined with the CHE normalisations of Convention~\ref{HE:local_solutions_CHE}. These functions depend, in general, on the CHE parameters, hence on the three masses $m_i$. We define $\Psi_{(ij)}^{(1,\pm)}(z)$ and $\Psi_{(ij)}^{(\infty,\pm)}(z)$ as the functions obtained by exchanging the masses $m_i$ and $m_j$ in the original solutions. Then, an isospectral transformation is given in the proposition below.

\begin{proposition}[Isospectrality]
\label{RTS:MS_isospectrality_prop}
Let $\omega,p\in\mb R$ with $k^2<0$, and write $k=\ri\kappa$ with $\kappa>0$ as in Convention~\ref{RTS:k_branch_remark}. Assume that
\begin{equation}
\alpha+\gamma+\frac12(r_b+2r_s)\kappa-\frac{\beta}{2\kappa}\not\in\mb Z_{<0}.
\label{RTS:MS_symmetry_constraint}
\end{equation}
A mode solution to the radial ODE in \eqref{RTS:ODE} exists if and only if the following equation admits a nonzero solution proportional to both $\Psi_{(23)}^{(1,+)}(z)$ and $\Psi_{(23)}^{(\infty,-)}(z)$:
\begin{equation}
z(z-1) \frac{d^2}{dz^2}\Psi(z) + Q_{(23)}(z) \Psi(z) = 0,
\label{RTS:MS_Isospectral_ODE}
\end{equation}
with
\begin{equation}
\begin{aligned}
\label{RTS:MS_Potential_23}
Q_{(23)}(z) =&-\lambda-\kappa^2(r_+-r_-)^2z(z-1)+\kappa(r_+-r_-)(\gamma-\alpha)(2z-1)-r_br_s\mu^2\\
&-\frac12\rb{r_b^2+r_br_s+4r_s^2}\kappa^2+\frac32(r_b+r_s)\beta-\frac{\alpha+\gamma}{2z\kappa}\Sb{(r_b+2r_s)\kappa^2-\beta}\\
&+\frac{1}{4z(z-1)}\Bigg[1-\biggl(\alpha+\gamma+\frac{(r_b+2r_s)\kappa^2-\beta}{2\kappa}\biggr)^2\Bigg].
\end{aligned}
\end{equation}
Here  $\Psi_{(23)}^{(1,+)}(z)$ is the Frobenius solution with asymptotics
\begin{subequations}
\label{RTS:MS_boundary_conditions_23}
\begin{equation}
\Psi_{(23)}^{(1,+)}(z) = (z-1)^{\frac12\bigl(1+\alpha+\gamma + \frac 12(r_b+2r_s)\kappa - \frac{\beta}{2\kappa}\bigr)}\bigl(1 + \mathcal{O}(z-1)\bigr), \qquad z\to1.
\end{equation}
Likewise, $\Psi_{(23)}^{(\infty,-)}(z)$ is the exponentially decaying solution at infinity with asymptotics
\begin{equation}
\Psi_{(23)}^{(\infty,-)}(z) = z^{\gamma-\alpha}\re^{-(r_+-r_-)\kappa z}\bigl(1 + \mathcal{O}(z^{-1})\bigr), \qquad z\to\infty.
\end{equation}
\end{subequations}
\end{proposition}
\begin{proof}
The regular cap solution $\Psi^{(1,+)}$ and the decaying solution at infinity $\Psi^{(\infty,-)}$ are given in Convention~\ref{HE:local_solutions_CHE}. By the dictionary \eqref{RTS:MS_dictionary},
\begin{equation}
\Lambda_3=2\kappa(r_+-r_-)>0,\qquad
m_1+m_2=2\alpha\geq0,\qquad m_1+m_3 \not\in\mb Z_{<0}.
\end{equation}
Thus the hypotheses of Corollary~\ref{HE:CHE_isospectral_corollary} are satisfied, and exchanging $m_2$ and $m_3$ gives an isospectral problem. 
\end{proof}

\begin{theorem}[Additional constraints on bound states]
\label{RTS:MS_improved_bound_thm}
Let $\omega,\mu,p\in\mb R$ with $\omega^2<\mu^2+p^2$. If 
\begin{equation}
\alpha+\gamma+\frac12(r_b+2r_s)\kappa-\frac{\beta}{2\kappa}{>-1},
\label{RTS:MS_improved_bound_p1}
\end{equation}
and
\begin{equation}
\begin{aligned}
\kappa^2\Bigl(r_s(r_b-r_s)-r_+(r_b+2r_s)\Bigr)-\kappa(r_+-r_-)\left(1+2\alpha\right)-\lambda-r_br_s\mu^2+(2r_++r_-)\beta \\ 
+ (\alpha-\gamma)(1+\alpha-\gamma) -(1+2\alpha)\min\left[0,1+\alpha-\gamma+\frac\kappa 2(r_b + 2r_s) - \frac{\beta}{2\kappa}\right]< 0,
\end{aligned}
\label{RTS:MS_improved_bound_p2}
\end{equation}
there is no nontrivial bound state.
\end{theorem}
\begin{proof}
By Proposition~\ref{RTS:MS_isospectrality_prop}, any nontrivial bound state gives a nontrivial solution of \eqref{RTS:MS_Isospectral_ODE} satisfying the boundary conditions \eqref{RTS:MS_boundary_conditions_23}.
 We now show that under the hypotheses of the theorem no such solution exists, and the conclusion follows by isospectrality. 

Let us introduce the function
\begin{equation}
f(z) =\re^{-\kappa(r_+-r_-)z} z^{\frac{1}{2}(\gamma-3\alpha-m_3-1)}(z-1)^{\frac{1}{2}(\alpha+\gamma+m_3+1)}>0,
\label{RTS:MS_f_def}
\end{equation}
and 
\begin{equation}
\Psi(z)= f(z)\phi(z).
\label{RTS:MS_phi_def}
\end{equation}
Substituting this into equation \eqref{RTS:MS_Isospectral_ODE} gives the differential equation for $\phi(z)$
\begin{equation}
\frac{d}{dz}\bigl(f(z)^2\phi'(z)\bigr) + \frac{f(z)^2}{z(z-1)} \mathcal Q_{(23)}(z)\phi(z)=0,
\label{RTS:MS_phi_ODE_f}
\end{equation}
where $\mathcal{Q}_{(23)}(z)$ reads
\begin{equation}
\mathcal{Q}_{(23)}(z) = -\frac{\Lambda_3}{2}(1+2\alpha+m_3)-u+\frac14(1+2(\alpha-\gamma))^2 -\frac{1+2\alpha}{z}(1+\alpha-\gamma+m_3).
\label{RTS:MS_potential_simplified}
\end{equation} 
The boundary behaviours also simplify to
\begin{equation}
\begin{aligned}
\phi^{(1,+)}(z) & = 1 + \mathcal{O}(z-1), \qquad & z&\to1, \\
\phi^{(\infty,-)}(z) & = 1 + \mathcal{O}(z^{-1}), \qquad & z&\to\infty.
\label{RTS:MS_BC_phi}
\end{aligned}
\end{equation}
Multiplying \eqref{RTS:MS_phi_ODE_f} by $\bar\phi(z)$, integrating and integrating the first term by parts yields
\begin{equation}
\int_1^\infty dz\biggl( f(z)^2|\phi'(z)|^2 - \frac{f(z)^2}{z(z-1)}\mathcal Q_{(23)}(z)|\phi(z)|^2\biggr)=0,
\label{RTS:Additional_Bound_Integrated_Relation}
\end{equation} 
where the boundary term vanishes since $\phi(z)$ is regular at both boundaries and 
\begin{equation}
f(z)^2=\mathcal O\left((z-1)^{\alpha+\gamma+m_3+1}\right)
\end{equation}
which is integrable as a consequence of \eqref{RTS:MS_improved_bound_p1}. Note that $f(z)$ is positive by construction and $\mathcal Q_{(23)}(z)$ is negative under \eqref{RTS:MS_improved_bound_p2}. Indeed, we can schematically write $\mc Q_{(23)}(z)$ as $A-B/z$ for some $A,B\in \mb R$, which is a monotone function on $z\geq1$. If $B>0$, it is an increasing function in $z$, and it is bounded from above by its value at $z\to\infty$, which is $A$. On the other hand, if $B<0$, it is a decreasing function and it attains its maximum at $z=1$, which is $A-B$. The function $\mc Q_{(23)}(z)$ is negative if its maximum is negative, a condition which can be expressed for both signs of $B$ compactly as $A-\min(0,B)<0$. Using the dictionary \eqref{RTS:MS_dictionary} gives \eqref{RTS:MS_improved_bound_p2}. Thus the only possible solution under these assumptions is $\phi(z)=0$.
\end{proof}

\begin{proposition}[{An explicit bound state}]
\label{RTS:explicit_bound_state}
Let $\lambda$ be the separation constant obtained by asking for regularity of the angular factor, with small $a$ expansion given by 
\be {}_0\lambda_{\ell, m}= \ell (\ell + 1) + \frac{2(\ell(\ell + 1) + m^2 - 1)}{(2\ell -1)(2\ell +3)} (a\kappa)^2 + O\bigl((a\kappa)^4\bigr).
\label{RTS:Spheroidal_Harmonic_Expansion}\ee
We further suppose that
\begin{equation}
\frac{\beta}{2\kappa} -\frac\kappa 2(r_b + 2r_s) = 1+\alpha-\gamma,
\label{RTS:Analytic_Bound_State_Constraint_2}
\end{equation}
and
\begin{equation}
\begin{aligned}
&-\frac{\kappa^2}{2}\Bigl(4r_s^2+r_sr_b+r_b^2\Bigr)-\kappa(r_+-r_-)(\alpha+\gamma)\\ &\hspace{3cm}-\lambda-r_br_s\mu^2+(\alpha-\gamma)(1+\alpha-\gamma)+\frac32\beta(r_b+r_s)= 0. 
\end{aligned}
\label{RTS:Analytic_Bound_State_Constraint_1}
\end{equation}
Then
the radial ODE \eqref{RTS:ODE} admits the solution
\begin{equation}
 R(r)=(r-r_-)^{-\gamma}(r-r_+)^\alpha\re^{-\kappa r}.
 \label{RTS:MS_saturating_solution}
\end{equation}
Such a solution is a bound state.
\end{proposition}

\begin{proof}
The proof follows immediately after substituting the solution in the original equation \eqref{RTS:ODE}, and after using the constraints \eqref{RTS:Analytic_Bound_State_Constraint_2} and \eqref{RTS:Analytic_Bound_State_Constraint_1} to simplify it. Since $\alpha\geq0$ and $\kappa>0$, the solution is manifestly regular at the cap and it decays exponentially at spatial infinity, as required for a bound state. By hypothesis, the separation constant $\lambda$ is determined by imposing regularity of the angular factor $S(\theta)$. Hence, this solution is a bound state.
\end{proof} 

\begin{remark}
\label{RTS:bound_state_construction_remark}
The explicit solution in Proposition~\ref{RTS:explicit_bound_state} is suggested by the problem obtained by exchanging $m_2$ and $m_3$, where its form follows directly from a constant solution of the transformed equation. The construction is detailed in Appendix~\ref{app:RTS_explicit_bound_state}.
\end{remark}

\begin{remark}[Angular eigenvalues from the NS free energy]
\label{RTS:angular_eigenvalues_NS}
The scalar spheroidal eigenvalue in Proposition~\ref{RTS:explicit_bound_state} can be expressed in terms of the $N_f=2$ NS free energy defined in Appendix~\ref{app:NS_Nf2} as
\begin{equation}
\begin{gathered}
{}_0\lambda_{\ell,m}
=-\frac14-2\left.\Lambda_2\partial_{\Lambda_2}
F_{\rm NS}(\mathsf a;m_1,m_2,\Lambda_2)
\right|_{\mathsf a=\frac{2\ell+1}{4}},\\
m_1=\frac{2|m|-1}{4},\qquad
m_2=\frac{2|m|+1}{4},\qquad
\Lambda_2=\frac{a\kappa}{2},\qquad \ell\geq|m|.
\end{gathered}
\label{RTS:angular_eigenvalue_NS}
\end{equation}
This follows from imposing smoothness of $S(\chi)$, which is equivalent to
the $A$-period quantisation \cite{Aminov:2020yma}: $\mathsf a=\frac{2\ell+1}{4}$. The gauge theory dictionary and Matone's relation \eqref{HE:Matone_relation}
then give \eqref{RTS:angular_eigenvalue_NS}.
\end{remark}

\begin{figure}[tbp]
 \centering
 \includegraphics[width=\textwidth]{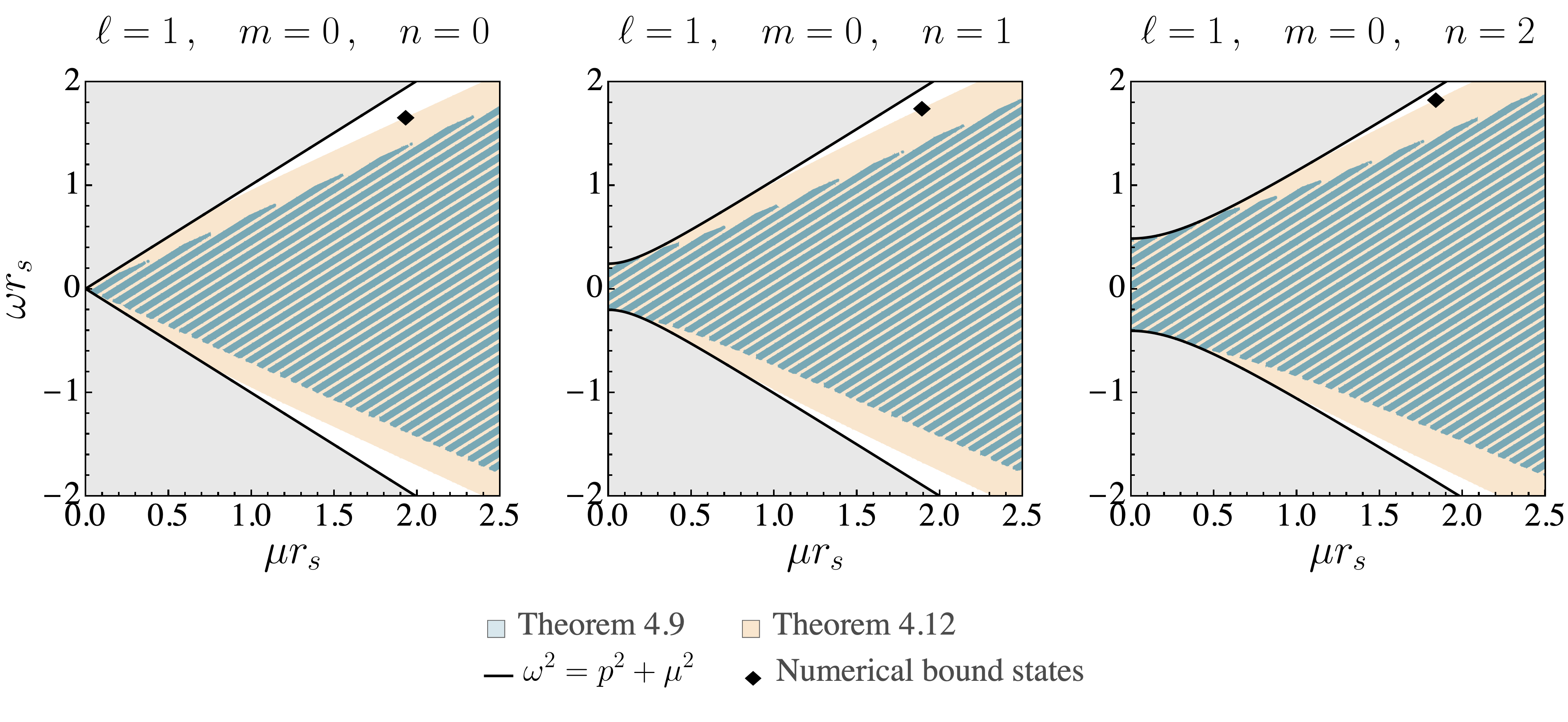}
 \caption{Comparison of
 Theorem~\ref{RTS:RealAxisThm} with the additional mass-symmetry
 criterion of Theorem~\ref{RTS:MS_improved_bound_thm}.
 The blue region is excluded by Theorem~\ref{RTS:RealAxisThm}. The orange region is the region excluded by Theorem~\ref{RTS:MS_improved_bound_thm}  using the numerical angular eigenvalues ${}_0\lambda_{\ell,m}$ with $\ell =1$. The grey region denotes the propagating frequencies, i.e. $k^2>0$, which are already excluded by Theorem~\ref{RTS:RealAxisThm}. Bound states may only exist in the white regions. The dots represent explicit bound states constructed in Proposition~\ref{RTS:explicit_bound_state} which lie precisely on the boundary of the excluded region; see Remark~\ref{RTS:numerical_bound_states}.}
 \label{RTS:MS_comparison_figure} 
\end{figure}

\begin{remark}[Numerical bound states]
\label{RTS:numerical_bound_states}
Bound states of the form \eqref{RTS:MS_saturating_solution} only exist for special values of $\mu$ and the RTS parameters, since they must satisfy \eqref{RTS:Analytic_Bound_State_Constraint_1} and \eqref{RTS:Analytic_Bound_State_Constraint_2}.  
We implemented a simple numerical analysis that uses the same parameters
\begin{equation}
r_b=2,\quad r_s=1,\quad a=\frac23,
\label{RTS:MS_figure_geometry}
\end{equation}
which also solve the condition \eqref{RTS:a_quantisation} for $a^2$ with $(h,q) = (4,5)$. We also fixed $m=0$ and $n=0,1,2$. The only variables left to determine are $\omega,\mu$ and $\lambda$. The value of $\lambda$ is fixed by requiring smoothness of the angular solution, which is possible only for discrete values of $\lambda$, corresponding to the eigenvalues of the spheroidal harmonics. These values are known, and they are labelled by an integer $\ell\geq0$. The analytic expression of these values for small values of $a\kappa$ can be found in \eqref{RTS:Spheroidal_Harmonic_Expansion}. For $\ell=1$ the constraints \eqref{RTS:Analytic_Bound_State_Constraint_2} and \eqref{RTS:Analytic_Bound_State_Constraint_1} can be solved numerically, yielding the results in Table~\ref{RTS:numerical_bound_states_table}.
\begin{table}[t]
    \centering
    \begin{tabular}{cc|ccc}
        $m$ & $n$ & $\omega$ & $\mu$ & $\lambda$ \\
        \hline
        0 & 0 & 1.64642 & 1.93374 & 2.18515 \\
        0 & 1 & 1.73391 & 1.89500 & 2.12811 \\
        0 & 2 & 1.81529 & 1.84085 & 2.08085 \\
    \end{tabular}
    \caption{Numerical values of the bound states for $m=0$ and $n=0,1,2$.}
\label{RTS:numerical_bound_states_table}
\end{table}
The position of these bound states in the $\omega,\mu$ plane is displayed in Figure~\ref{RTS:MS_comparison_figure}. This demonstrates numerically that bound states can exist, explaining why we were not able to completely rule out their existence. Interestingly, the bound states in Table~\ref{RTS:numerical_bound_states_table} lie precisely on the boundary of the region excluded by SW mass symmetry as they saturate the bound \eqref{RTS:MS_improved_bound_p2}, while satisfying \eqref{RTS:MS_improved_bound_p1} strictly. Indeed, for these solutions, constraint \eqref{RTS:Analytic_Bound_State_Constraint_2} reduces \eqref{RTS:MS_improved_bound_p1} to $\gamma>0$. Substituting the chosen geometry and $m=0$ into \eqref{RTS:alpha_beta_definition}, and using \eqref{RTS:eta_def}, gives
\begin{equation}
    \gamma=\left|\frac{3\omega}{4}-\frac{n}{8}\right|,
\end{equation}
This is strictly positive for all three solutions in the table.
\end{remark}

\paragraph{Comparison between bounds.}

Let us compare the new constraints from the SW mass symmetry improved Theorem~\ref{RTS:MS_improved_bound_thm} on possible bound states with those obtained from Theorem~\ref{RTS:RealAxisThm}. The values ${}_0\lambda_{\ell,m}$ are known as functions of $m$ and $a\kappa$, as discussed above. To compare our results with the numerical bound states of Remark~\ref{RTS:numerical_bound_states}, we consider $\ell=1$ and we fix the parameters as in \eqref{RTS:MS_figure_geometry}. The remaining parameters are $\omega,\mu,m$ and $\eta$. The latter is constrained by the condition \eqref{RTS:eta_def} and it is fixed in terms of an integer $n$. In Figure~\ref{RTS:MS_comparison_figure} we plot the excluded regions in the $\omega,\mu$ plane for different values of $m,n$. We see that the constraint obtained using SW mass symmetry excludes a larger region of parameter space and the bound states lie at the boundary of this region. 

\section{Outlook}
The description of black-hole perturbation theory in terms of Nekrasov--Shatashvili functions \cite{Aminov:2020yma} has led to families of isospectral problems, which have been used to obtain new results on the mode stability for a class of gravitational backgrounds \cite{Casals:2021ugr} in four dimensions.
In this paper, we have extended this technique to study mode stability of five-dimensional configurations. Specifically we studied  scalar perturbations of Myers--Perry--de Sitter black holes with two independent angular momenta and of rotating topological stars. For the former, SW mass symmetry has allowed us to enlarge the region
in which modes with $\im\omega\ge0$ can be excluded.
In the asymptotically flat limit, this approach gives an RCHE--DCHE isospectral correspondence, which we demonstrate. We then use it to recover the known absence of exponentially growing massless scalar modes with $\im(\omega)>0$. Moreover, this approach allowed us to further exclude modes at all  real frequencies, 
thereby establishing full massless scalar mode stability for frequencies satisfying
$\im\omega\geq0$. For rotating topological stars, we have excluded exponentially growing modes throughout the full parameter range, derived new bounds on the region in which bound states may exist, and constructed explicit analytic bound-state solutions lying precisely on the boundary of the allowed region. Several open questions remain.

A natural extension is to consider Fuchsian perturbation equations with more than four regular singular points, as well as their confluent limits.
 Examples include gravitational perturbations of Myers--Perry black holes, perturbations of more general rotating topological stars \cite{Heidmann:2025pbb}, and Kerr--Newman perturbations \cite{Hintz:2026jiw}, among many others (see e.g.~Table in Appendix~D of \cite{Arnaudo2025}).
The corresponding SW description via NS functions involves supersymmetric quiver gauge theories and was studied in \cite{Arnaudo2025}. We expect the corresponding symmetries to give rise to new isospectral problems. 

Another open question is whether spectral symmetries can be used to prove mode stability across the full parameter space. For asymptotically flat Kerr and five-dimensional Myers--Perry black holes, the mass-permutation symmetry is sufficient to prove mode stability throughout the full relevant parameter space. In the Kerr--de Sitter case, however, this symmetry enlarges 
the region in which modes with $\im\omega\ge0$ can be excluded, but does not cover the full parameter space \cite{Casals:2021ugr}. Our five-dimensional Myers--Perry--de Sitter analysis has the same limitation. It would therefore be interesting to explore the symmetries and dualities of the underlying $\mathcal{N}=2$ theories more systematically, to find additional  isospectral problems whose combined stability regions might cover the remaining parameter space.

Beyond stability, it would be interesting to investigate whether and how  SW theory can constrain, for example, the scalar-field masses for which instabilities can occur in a Kerr background.

\appendix

\section{On the stability of Myers–Perry–de Sitter black holes}
\label{app:MPdS}

In this appendix, we collect some algebraic relations and inequalities needed to complete the proofs in Section~\ref{sec:MPdS}. Throughout this appendix, we assume that $a\geq b>0$, $M>0$, and that $\Delta(\rho)$ defined in \eqref{MPdS:def_Delta} has three roots $\rho_0<\rho_1<\rho_2$, which lie in $(0,1)$ and satisfy Vieta's relations \eqref{MPdS:Vieta}. We first prove some inequalities used in Section~\ref{sec:MPdS}, including those needed to complete the proof of Theorem~\ref{MPdS:MainThm}.
 
\begin{lemma}
\label{AMPdS:gamma_omega_ineq}
Let $\gamma_i$ be defined as in \eqref{MPdS:Def_Omega_Gamma}, and let $\Omega_i^{(\alpha)}$ be defined as in \eqref{MPdS:def_Omega}. Then 
\begin{equation}
\gamma_1 > \gamma_0
\label{AMPdS:gamma_inequality}
\end{equation}
and
\begin{equation}
\Omega_0^{(\alpha)} > \Omega_1^{(\alpha)}>\Omega_2^{(\alpha)}, \qquad \alpha\in\{a,b\}.
\label{AMPdS:Omega_ordering}
\end{equation}
Moreover, we have
\begin{equation}
    \gamma_1^2\Omega_1^{(\alpha)}\geq\gamma_0^2\Omega_0^{(\alpha)}, \qquad \gamma_1^2\Omega_1^{(\alpha)}\geq\gamma_2^2\Omega_2^{(\alpha)}.
    \label{AMPdS:g2Om_ineq}
\end{equation}
\end{lemma}

\begin{proof}
The inequality \eqref{AMPdS:gamma_inequality} follows by rewriting the ratio $\gamma_1/\gamma_0$ in terms of the roots $\rho_i$, i.e.
\begin{equation}
\frac{\gamma_1}{\gamma_0} = \sqrt{\frac{\rho_1}{\rho_0}}\frac{1-\rho_0}{1-\rho_1}\frac{\rho_2-\rho_0}{\rho_2-\rho_1}>1,
\end{equation}
where the final inequality follows from the ordering of the roots and the fact that $\rho_i\in(0,1)$. By definition \eqref{MPdS:def_Omega}, the parameters $\Omega_i^{(\alpha)}$ are decreasing in $\rho_i$ for $\rho_i\in(0,1)$. Hence, the ordering \eqref{AMPdS:Omega_ordering} follows. Finally, using Vieta's relations \eqref{MPdS:Vieta} and introducing $\beta$ so that $\{\alpha,\beta\} = \{a,b\}$, one finds
\begin{equation}
\begin{aligned}
    \gamma_1^2\Omega_1^{(\alpha)}-\gamma_0^2\Omega_0^{(\alpha)} & = \frac{\alpha M(\rho_2^2-\rho_0\rho_1 + \beta^2(2\rho_2-\rho_0-\rho_1))}{2(\rho_1-\rho_0)(\rho_2-\rho_0)^2(\rho_2-\rho_1)^2}\geq0, \\
    \gamma_1^2\Omega_1^{(\alpha)}-\gamma_2^2\Omega_2^{(\alpha)} & = \frac{\alpha M(\rho_1\rho_2 - \rho_0^2 + \beta^2(\rho_2+\rho_1-2\rho_0))}{2(\rho_1-\rho_0)^2(\rho_2-\rho_0)^2(\rho_2-\rho_1)}\geq0, \\
\end{aligned}
\end{equation}
where both right-hand sides are positive because $\rho_2>\rho_1>\rho_0$. This proves the inequalities \eqref{AMPdS:g2Om_ineq}.
\end{proof}

\begin{lemma}
\label{AMPdS:ineq_to_remove_a_lemma}
Let $\gamma_i$ and $\Omega_i^{(\alpha)}$ be defined as in \eqref{MPdS:Def_Omega_Gamma} and \eqref{MPdS:def_Omega}, respectively. Let 
\begin{equation}
 \Gamma = \sum_{i=0}^2\gamma_i, \qquad \tilde\Omega^{(\alpha)}=\sum_{i=0}^2\gamma_i\Omega^{(\alpha)}_i.
 \label{AMPdS:Gamma_tOmega_def}
\end{equation}
Then
\begin{equation}
1+a^2 \leq 4\gamma_2^2\rb{\rho_2-\rho_1}\rb{1 - \Gamma^2\frac{\Omega_2^{(\alpha)2}}{\tilde\Omega^{(\alpha)2}}}.
\label{AMPdS:ineq_to_remove_a}
\end{equation}
\end{lemma}

\begin{proof}
We use the following identity
\begin{equation}
\begin{aligned}
    \tilde\Omega^{(\alpha)}-\Gamma\sqrt{\Omega_1^{(\alpha)}\Omega_2^{(\alpha)}} & = \gamma_0\rb{\Omega_0^{(\alpha)} - \sqrt{\Omega_1^{(\alpha)}\Omega_2^{(\alpha)}}} \\
    &\quad +\rb{\sqrt{\Omega_1^{(\alpha)}}-\sqrt{\Omega_2^{(\alpha)}}}\rb{\gamma_1\sqrt{\Omega_1^{(\alpha)}}-\gamma_2\sqrt{\Omega_2^{(\alpha)}}}.
\end{aligned}
\end{equation}
By Lemma~\ref{AMPdS:gamma_omega_ineq}, the right-hand side is positive, so
\begin{equation}
    \Gamma^2 \Omega_1^{(\alpha)}\Omega_2^{(\alpha)} \leq \tilde\Omega^{(\alpha)2}.
\end{equation}
It follows that
\begin{equation}
    1-\Gamma^2\frac{\Omega_2^{(\alpha)2}}{\tilde\Omega^{(\alpha)2}} \geq 1-\frac{\Omega_2^{(\alpha)}}{\Omega_1^{(\alpha)}}=\frac{\rho_2-\rho_1}{1-\rho_1}\frac{1+\alpha^2}{\rho_2+\alpha^2}.
\end{equation}
Since the right-hand side is decreasing in $\alpha$ and $a\geq b$, its value at $\alpha=a$ is smaller than or equal to its value at $\alpha= b$. It follows that
\begin{equation}
    1-\Gamma^2\frac{\Omega_2^{(\alpha)2}}{\tilde\Omega^{(\alpha)2}} \geq\frac{\rho_2-\rho_1}{1-\rho_1}\frac{1+a^2}{\rho_2+a^2}.
\end{equation}
Thus
\begin{equation}
    4\gamma_2^2\rb{\rho_2-\rho_1}\rb{1 - \Gamma^2\frac{\Omega_2^{(\alpha)2}}{\tilde\Omega^{(\alpha)2}}}\geq \frac{(1-\rho_0)(\rho_2+b^2)}{(\rho_2-\rho_0)^2}\rb{1+a^2}\geq1+a^2,
\end{equation}
where the last inequality follows from $1-\rho_0 > \rho_2-\rho_0$ and $\rho_2+b^2>\rho_2-\rho_0$.
\end{proof}

We now set $\mu=2$ and consider the right-hand side of \eqref{eq:5ddSineq1}. Each $\tilde a_j$ can be written as 
\begin{equation}
    2\tilde a_j=\ri\rb{A_j\omega - m B_{a,j}-nB_{b,j} },
\end{equation} where $A_j,B_{\alpha,j}$ are real numbers. The first term on the right-hand side of \eqref{eq:5ddSineq1} becomes
\begin{equation}
\begin{aligned}
&-\im\Sb{\rb{\tilde a_2z(z-1)+\tilde a_1 z (t-z) + \tilde a_0 (t-z)(z-1)}^2\bar\omega}=\\
& \hspace{4cm}\frac 14\im(\omega) \rb{A(z)^2 \abs{\omega}^2 - (m B_a(z)+ n B_b(z))^2},
\end{aligned}
\end{equation}
where $A(z)$ and $B_\alpha(z)$ are real-valued functions defined by
\begin{equation}
\begin{aligned}
A(z) =& (z-1) (t-z) (\gamma_0-\gamma_1+\gamma_2) -z (t-z) (\gamma_0-\gamma_1-\gamma_2) +z(z-1)  (\gamma_0+\gamma_1+\gamma_2),\\
B_\alpha(z)=&(z-1)(t-z) (\gamma_0\Omega^{(\alpha)}_0-\gamma_1\Omega^{(\alpha)}_1+\gamma_2\Omega^{(\alpha)}_2) -z(t-z)(\gamma_0\Omega^{(\alpha)}_0-\gamma_1\Omega^{(\alpha)}_1-\gamma_2\Omega^{(\alpha)}_2)\\
&\hspace{1cm} +z(z-1)(\gamma_0\Omega^{(\alpha)}_0+\gamma_1\Omega^{(\alpha)}_1+\gamma_2\Omega^{(\alpha)}_2).
\end{aligned}
\end{equation}
Thus, inequality (\ref{eq:5ddSineq1}) can be written as
\begin{equation}
\im(\bar\omega Q(z)) \geq\frac 14\im(\omega) \Sb{\tilde A(z)\abs{\omega}^2 - (m B_a(z)+ n B_b(z))^2},
\end{equation}
where 
\begin{equation}
    \tilde A(z) = A(z)^2- \frac{(t-z)(z-1)z (1+a^2)}{\rho_1-\rho_0}.
\end{equation}

\begin{lemma}
\label{AMPdS:intermediate_lemma}
Let $\gamma_i$ and $\Omega_i^{(\alpha)}$ be defined as in \eqref{MPdS:Def_Omega_Gamma} and \eqref{MPdS:def_Omega}, respectively. Let $\Gamma$ and $\tilde\Omega^{(\alpha)}$ be defined as in \eqref{AMPdS:Gamma_tOmega_def}. Then 
\begin{equation}
\tilde A(z)\tilde\Omega^{(\alpha)2}\geq B^2_\alpha(z)\Gamma^2, \qquad \forall z\in[1,t],
\label{AMPdS:intermediate_bound}
\end{equation}
where $\alpha\in\{a,b\}$, and equality holds at $z=t$.
\end{lemma}

\begin{proof}
Substituting the upper bound on $(1+a^2)$ from Lemma~\ref{AMPdS:ineq_to_remove_a_lemma} into the definition of $\tilde A(z)$ gives
\begin{equation}
\tilde A(z)\geq\tilde A_0(z),
\label{AMPdS:tA_bound}
\end{equation}
where
\begin{equation}
    \tilde A_0(z)= A^2(z) - 4\gamma_2^2z(t-z)(z-1) \frac{\rho_2-\rho_1}{\rho_1-\rho_0}\rb{1 - \Gamma^2\frac{\Omega_2^{(\alpha)2}}{\tilde\Omega^{(\alpha)2}}}.
\end{equation}
We temporarily suppress $(\alpha)$ in the notation. It follows from \eqref{AMPdS:tA_bound} that
\begin{equation}
    \tilde A(z)\tilde\Omega^{2}- B^2(z)\Gamma^2 \geq \tilde A_0(z)\tilde\Omega^{2}- B^2(z)\Gamma^2.
\end{equation}
The right-hand side is a quartic polynomial in $z$ that vanishes at $z=t$, since $\tilde A_0(t)=t^2(t-1)^2\Gamma^2$ and $B_\alpha(t) =t(t-1)\tilde \Omega^{(\alpha)}$. Factoring out $(t-z)$ gives a cubic polynomial $\mc P(z)=\sum_{n=0}^3 c_n (z-1)^n$,
where
\begin{align}
    c_0 & = 4(t-1)\gamma_0\rb{\gamma_1\rb{\Omega_0-\Omega_1}+\gamma_2\rb{\Omega_0-\Omega_2}}\rb{-\gamma_0^2\Omega_0 + (\gamma_1+\gamma_2)\rb{\gamma_1\Omega_1 + \gamma_2\Omega_2}},\\
    c_1 & = 4\gamma_0^2\rb{\gamma_1\rb{\Omega_0-\Omega_1}+\gamma_2\rb{\Omega_0-\Omega_2}}\rb{\tilde\Omega + \Gamma \Omega_0} + \\
    & \hspace{4cm} 4\gamma_2(t-1)\rb{(\gamma_1-\gamma_0)\tilde\Omega^2 +\Gamma^2\rb{\gamma_0\Omega_0-\gamma_1\Omega_1}\Omega_2 },\\
    c_2 & = 4\gamma_0\rb{\Gamma^2\Omega_0 (\tilde\Omega - 2\gamma_2\Omega_2) - \tilde\Omega^2(\Gamma-2\gamma_2)},\\
    c_3 & = 4\gamma_2\rb{\gamma_0\rb{\Omega_0-\Omega_2}+\gamma_1\rb{\Omega_1-\Omega_2}}\rb{(\gamma_0+\gamma_1)\rb{\gamma_0\Omega_0 + \gamma_1\Omega_1}-\gamma_2^2\Omega_2}.
\end{align}
Using Lemma~\ref{AMPdS:gamma_omega_ineq} and the estimate $\tilde\Omega^2\geq\Gamma^2\Omega_1\Omega_2$ established in the proof of Lemma~\ref{AMPdS:ineq_to_remove_a_lemma}, we can show that all these coefficients are strictly positive. For $z\in[1,t)$, we have $\mc P(z)>0$, i.e. $\tilde A_0(z)\tilde\Omega^2> B^2(z)\Gamma^2$. Using \eqref{AMPdS:tA_bound} gives the strict inequality
\begin{equation}
    \tilde A(z)\tilde\Omega^2\geq \tilde A_0(z)\tilde\Omega^2> B^2(z)\Gamma^2.
\end{equation}
At $z=t$, all three quantities are equal, as discussed above.
\end{proof}

\begin{lemma} 
\label{AMPdS:main_inequality_lemma}
Let $\omega\in\mathbb C$, $m,n\in\mathbb Z$, and $t=(\rho_2-\rho_0)/(\rho_1-\rho_0)$. Let $\Gamma$ and $\tilde\Omega^{(\alpha)}$ be defined as in \eqref{AMPdS:Gamma_tOmega_def}. If
\begin{equation}
\abs{\omega} \geq \abs{m} \frac{\tilde\Omega^{(a)}}{\Gamma} +\abs{n} \frac{\tilde\Omega^{(b)}}{\Gamma},
\label{AMPdS:omega_ineq}
\end{equation}
then
\begin{equation}
\tilde A(z)\abs{\omega}^2 - (m B_a(z)+ n B_b(z))^2\geq 0, \qquad \forall z\in[1,t].
\label{AMPdS:main_inequality}
\end{equation}
\end{lemma}

\begin{proof}
Lemma~\ref{AMPdS:intermediate_lemma} implies that $\tilde A(z)>0$ for $z\in[1,t)$. At $z=t$, we have $\tilde A(t) = t^2(t-1)^2\Gamma^2>0$. Thus, we can divide \eqref{AMPdS:main_inequality} by $\tilde A(z)$, take the square root, and we get
\begin{equation}
\abs{\omega} \geq \frac{|m B_a(z)+ n B_b(z)|}{\sqrt{\tilde A(z)}}.
\label{AMPdS:main_ineq_p1}
\end{equation}
Using the triangle inequality on the right-hand side gives
\begin{equation}
\frac{|m B_a(z)+ n B_b(z)|}{\sqrt{\tilde A(z)}} \leq |m|\frac{\abs{ B_a(z)}}{\sqrt{\tilde A(z)}}+|n|\frac{\abs{  B_b(z)}}{\sqrt{\tilde A(z)}}.
\label{AMPdS:triangle_ineq}
\end{equation}
Thus, a sufficient condition for \eqref{AMPdS:main_ineq_p1} to hold is
\begin{equation}
\abs{\omega} \geq |m|\frac{\abs{  B_a(z)}}{\sqrt{\tilde A(z)}}+|n|\frac{\abs{  B_b(z)}}{\sqrt{\tilde A(z)}}.
\label{AMPdS:main_ineq_p2}
\end{equation} 
As a consequence of Lemma~\ref{AMPdS:intermediate_lemma}, we have
\begin{equation}
\frac{\tilde\Omega^{(\alpha)}}{\Gamma}\geq\frac{\abs{ B_\alpha(z)}}{\sqrt{\tilde A(z)}} ,
\end{equation}
and
\begin{equation}
\abs{m} \frac{\tilde\Omega^{(a)}}{\Gamma} +\abs{n} \frac{\tilde\Omega^{(b)}}{\Gamma}\geq |m|\frac{\abs{  B_a(z)}}{\sqrt{\tilde A(z)}}+|n|\frac{\abs{  B_b(z)}}{\sqrt{\tilde A(z)}}.
\label{AMPdS:main_ineq_p3}
\end{equation}
The assumption \eqref{AMPdS:omega_ineq}, together with \eqref{AMPdS:main_ineq_p3}, ensures that \eqref{AMPdS:main_ineq_p2} is satisfied, and hence \eqref{AMPdS:main_inequality} holds.
\end{proof}

\begin{lemma}
\label{AMPdS:complex_comparison_lemma}
Let $\gamma_i$ and $\Omega_i^{(\alpha)}$ be defined as in \eqref{MPdS:Def_Omega_Gamma} and \eqref{MPdS:def_Omega}, respectively. Then
\begin{equation}
\Omega^{(\alpha)}_1>\frac{\gamma_0\Omega_0^{(\alpha)} + \gamma_1\Omega_1^{(\alpha)} + \gamma_2\Omega_2^{(\alpha)}}{\gamma_0+\gamma_1+\gamma_2} \qquad {\rm if } \qquad \rho_1 < \frac{\alpha^2}{\beta^2},
\label{AMPdS:complex_comparison_ineq}
\end{equation}
where $\{\alpha,\beta\}=\{a,b\}$.
\end{lemma}
\begin{proof}
Let us define $\Gamma$ and $\tilde\Omega^{(\alpha)}$ as in \eqref{AMPdS:Gamma_tOmega_def}. We have
\begin{equation}
    \Gamma\Omega_1^{(\alpha)} - \tilde \Omega^{(\alpha)} = \frac{\alpha^2(1+\alpha^2)(1-\rho_1)(\rho_1+\beta^2)}{2\rho_1(\rho_0+\alpha^2)(\rho_1+\alpha^2)(\rho_2+\alpha^2)(\sqrt{\rho_0}+\sqrt{\rho_2})}\rb{\alpha-\beta\sqrt{\rho_1}}.
    \label{AMPdS:upper_endpoint_difference}
\end{equation}
The only factor that may fail to be positive on the right-hand side is $\alpha-\beta\sqrt{\rho_1}$, which is positive if
\begin{equation}
    \sqrt{\rho_1} < \frac{\alpha}{\beta}.
\end{equation}
Under this assumption, the right-hand side of \eqref{AMPdS:upper_endpoint_difference} is positive. Hence
\begin{equation}
\Omega_1^{(\alpha)} > \frac{\tilde \Omega^{(\alpha)}}{\Gamma},
\end{equation}
from which \eqref{AMPdS:complex_comparison_ineq} follows.
\end{proof}

\begin{lemma}
\label{AMPdS:real_comparison_lemma}
Let $\kappa_i$ be defined by \eqref{MPdS:direct_real_kappa}, and $\nu_\pm$ by \eqref{MPdS:real_thresholds}. For $\mu=2$, $m=0$ and $n=1$, the differences $\kappa_1-\nu_+$ and $\nu_{-} -\kappa_2$ have the signs of $b-a\sqrt{\rho_1}$ and $b-a\sqrt{\rho_2}$, respectively.
\end{lemma}

\begin{proof}
Using the definitions \eqref{MPdS:direct_real_kappa}, \eqref{MPdS:real_thresholds}, and the parameter values specified above, we find
\begin{equation}
\begin{aligned}
\nu_--\kappa_2
&=\frac{\gamma_1(\kappa_1-\kappa_2)-\gamma_0(\kappa_0-\kappa_2)}
{-\gamma_0+\gamma_1+\gamma_2} = \frac{\gamma_1\rb{\Omega_1^{(b)}-\Omega_2^{(b)}}
-\gamma_0\rb{\Omega_0^{(b)}-\Omega_2^{(b)}}}{-\gamma_0+\gamma_1+\gamma_2},\\
\kappa_1-\nu_+ 
&=\frac{\gamma_2(\kappa_1-\kappa_2)-\gamma_0(\kappa_0-\kappa_1)}
{\gamma_0+\gamma_1+\gamma_2} = \frac{\gamma_2\rb{\Omega_1^{(b)}-\Omega_2^{(b)}}
-\gamma_0\rb{\Omega_0^{(b)}-\Omega_1^{(b)}}}{\gamma_0+\gamma_1+\gamma_2},
\end{aligned}
\end{equation}
where $\gamma_i$ and $\Omega_i^{(\alpha)}$ are defined in \eqref{MPdS:Def_Omega_Gamma} and \eqref{MPdS:def_Omega}, respectively. Since $\gamma_1>\gamma_0$ by Lemma~\ref{AMPdS:gamma_omega_ineq}, both denominators are positive, so each difference has the same sign as its numerator. Using the definitions of $\gamma_i$ and $\Omega_i^{(\alpha)}$ we find
\begin{equation}
\gamma_1\rb{\Omega_1^{(b)}-\Omega_2^{(b)}}-\gamma_0\rb{\Omega_0^{(b)}-\Omega_2^{(b)}}=
\frac{(1+b^2)(b-a\sqrt{\rho_2})}{2(\rho_2+b^2)(\sqrt{\rho_0}+\sqrt{\rho_1})},
\end{equation}
and
\begin{equation}
\gamma_2\rb{\Omega_1^{(b)}-\Omega_2^{(b)}}-\gamma_0\rb{\Omega_0^{(b)}-\Omega_1^{(b)}}=
\frac{(1+b^2)(b-a\sqrt{\rho_1})}{2(\rho_1+b^2)(\sqrt{\rho_0}+\sqrt{\rho_2})}.
\end{equation}
The prefactors multiplying $b-a\sqrt{\rho_1}$ and $b-a\sqrt{\rho_2}$ are strictly positive. This proves the claimed sign relations.
\end{proof}

\section{\texorpdfstring{The $N_f=2$ NS free energy}{The Nf=2 NS free energy}}
\label{app:NS_Nf2}
The NS function for the $N_f=2$ theory, with $\epsilon_1=1$, is
\begin{equation}
\begin{aligned}
F_{\rm NS}(\mathsf a;m_1,m_2,\Lambda_2)={}&F(\mathsf a;m_1,m_2,\Lambda_2)-\mathsf a^2\log\Lambda_2^2\\
&+\frac12\bigl[
\mathcal H(2\mathsf a)+\mathcal H(1+2\mathsf a)
+\mathcal H(-2\mathsf a)+\mathcal H(1-2\mathsf a)\bigr]\\
&-\sum_{f=1}^2\left[
\mathcal H\Bigl(\frac12+m_f-\mathsf a\Bigr)
+\mathcal H\Bigl(\frac12+m_f+\mathsf a\Bigr)\right].
\end{aligned}
\label{NS:perturbative}
\end{equation}
Here $\mathcal H'(x)=\log\Gamma(x)$  and $F(\mathsf a;m_1,m_2,\Lambda_2)$ is the instanton contribution \cite{Nekrasov:2009rc},
\begin{equation}
F(\mathsf a;m_1,m_2,\Lambda_2)=\lim_{\epsilon_2\to0}\epsilon_2\log Z_{\rm inst}.
\label{NS:decomposition}
\end{equation}
More precisely, let $\vec Y=(Y_1,Y_2)$ be a pair of Young diagrams, $|\vec Y|=|Y_1|+|Y_2|$, and $a_1=\mathsf a$, $a_2=-\mathsf a$. For a box $s=(i,j)$, write $A_Y(s)=Y_i-j$ and $L_Y(s)=Y_j^T-i$. We also define
\begin{equation}
E_{IJ}(s)=a_I-a_J-\epsilon_1 L_{Y_J}(s)
+\epsilon_2\bigl(A_{Y_I}(s)+1\bigr).
\end{equation}
The instanton partition function is then given by \cite{Nekrasov:2002qd,Losev:1997tp,Moore:1997dj,Flume:2002az,Bruzzo:2002xf}
\begin{equation}
\begin{aligned}
Z_{\rm inst}&=\sum_{Y_1,Y_2}(\Lambda_2^2)^{|\vec Y|}
Z_{\rm vec}(\vec a,\vec Y)\prod_{f=1}^2 Z_{\rm hyp}(\vec a,\vec Y;m_f),\\
Z_{\rm vec}&=\prod_{I,J=1}^2
\left[\prod_{s\in Y_I}E_{IJ}(s)
\prod_{s\in Y_J}\bigl(\epsilon_1+\epsilon_2-E_{JI}(s)\bigr)\right]^{-1},\\
Z_{\rm hyp}(\vec a,\vec Y;m)&=\prod_{I=1}^2\prod_{(i,j)\in Y_I}
\left[a_I-m+\epsilon_1\Bigl(i-\frac12\Bigr)
+\epsilon_2\Bigl(j-\frac12\Bigr)\right].
\end{aligned}
\label{NS:instanton_sum}
\end{equation}
For the first few orders we have
\begin{equation}
\begin{aligned}
F(\mathsf a;m_1,m_2,\Lambda_2)=&\left(-\frac12-\frac{2m_1m_2}{4\mathsf a^2-1}\right)\Lambda_2^2\\
&+\frac{\Lambda_2^4}{64(\mathsf a^2-1)}\left[
-1+\frac{12(m_1^2+m_2^2)}{4\mathsf a^2-1}
-\frac{16(20\mathsf a^2+7)m_1^2m_2^2}{(4\mathsf a^2-1)^3}
\right]+\mathcal{O}(\Lambda_2^6).
\end{aligned}
\label{NS:first_instanton}
\end{equation}

\section{SW isospectrality for CHE revisited}\label{app:iso_CHE}

In this appendix, we provide an alternative proof of the SW mass symmetry 
isospectrality of the CHE. A first proof was given in
\cite{Casals:2021ugr} using a Jaff\'e expansion (Leaver's method) to
derive a continued-fraction condition. Here we use the approach of
Sec.~\ref{sec:proof-rc-dc}. In our setting, isospectrality holds for all $\Lambda_3\neq 0$, provided that $m_1+m_2\not\in\mb Z_{<0}$ both before and after the mass exchange. In particular, in contrast to \cite[Prop.~2.8]{Casals:2021ugr}, we need neither to constrain $\Lambda_3$ to a half-plane nor to impose sign conditions on the mass sums.

\begin{convention}[Mass exchange] \label{HE:subscript_conventions}
Throughout this section, we use a subscript $(ij)$ to denote that the parameters $m_i$ and $m_j$ are exchanged in the corresponding quantity. For instance, when $m_1+m_3\not\in\mb Z$, $\Psi^{(1,\pm)}_{(23)}(z)$ denotes the solution defined in Convention~\ref{HE:local_solutions_CHE} with $m_2$ and $m_3$ exchanged, with local behaviour
\begin{equation}
\Psi^{(1,\pm)}_{(23)}(z) = (z-1)^{\frac{1\pm(m_1+m_3)}{2}} \Bigl(1+\mc O(z-1)\Bigr).
\end{equation}
Similarly, the parameters $\gamma$ and $\delta$, defined in \eqref{HE:gamma_delta_def}, transform as follows:
\begin{equation}
\gamma_{(23)} = 1+m_1-m_3, \qquad \delta_{(23)} = 1+m_1+m_3.
\end{equation}
The same applies to the exchanges $(12)$ and $(13)$.
\end{convention}

\begin{lemma}[Integral transform \cite{Whiting:1989}] \label{HE:CHE_Integral_transform_Lemma}
Let $\Lambda_3\in\mb C$ with $\Re(\Lambda_3)>0$, and $m_1,m_2,m_3\in \mb C$, with $\Re(1+m_1+m_2)>0$. For real $w>1$, define
\begin{equation}
\Phi(w) = w^{\frac{1}{2}\gamma_{(23)}}(w-1)^{\frac{1}{2}\delta_{(23)}}\int_1^\infty \re^{-\Lambda_3(w-\frac12)(z-\frac12)}
z^{\frac{\gamma}{2}-1}(z-1)^{\frac{\delta}{2}-1}\Psi^{(1,+)}(z)\,dz,
\label{HE:Whiting_transform}
\end{equation}
where $\Psi^{(1,+)}(z)$ is the solution defined in Convention~\ref{HE:local_solutions_CHE}. Then, $\Phi(w)$ is a solution to the CHE \eqref{HE:CHE} with $m_2$ and $m_3$ exchanged, and
\begin{equation}
\Phi(w) = e^{\frac{\Lambda_3}4}\Gamma(\delta)\Lambda_3^{-\delta} \Psi_{(23)}^{(\infty,-)}(w).
\label{HE:Whiting_infty_behaviour}
\end{equation}
\end{lemma}
\begin{proof}
As $z\to\infty$, the solution $\Psi^{(1,+)}(z)$ grows at most like $\re^{\frac{\Lambda_3}{2} z}$, up to powers of $z$. Consequently, the integrand decays exponentially for $w>1$ and $\Re(\Lambda_3)>0$, ensuring convergence at infinity. The condition $\Re(1+m_1+m_2)>0$ ensures convergence at $z=1$. Let $\mc L^{(z)}$ be the differential operator associated with the CHE, so that \eqref{HE:CHE} reads $\mc L^{(z)}\Psi(z)=0$. Consider the integral
\begin{equation}
0=\int_1^\infty \re^{-\Lambda_3\left(w-\frac12\right)\left(z-\frac12\right)} z^{\frac\gamma2}(z-1)^{\frac\delta2}\mc L^{(z)}\Psi^{(1,+)}(z) dz.
\label{HE:Whiting_proof_1}
\end{equation}
Integrating twice by parts gives
\begin{equation}
\begin{aligned}
0&=W\left(\Psi^{(1,+)}(z), \re^{-\Lambda_3\left(w-\frac12\right)\left(z-\frac12\right)} z^{\frac\gamma2}(z-1)^{\frac\delta2}\right)\bigg|_{z=1}^\infty  \\
&\quad + w^{1-\frac{\gamma_{(23)}}{2}} (w-1)^{1-\frac{\delta_{(23)}}{2}}\mc L^{(w)}_{(23)}\Phi(w),
\end{aligned}
\end{equation}
where $\mc L_{(23)}^{(w)}$ is the differential operator associated with the CHE \eqref{HE:CHE} with $m_2$ and $m_3$ exchanged, and $W(f,g)$ is the Wronskian. At $z=1$, the leading term in the Wronskian cancels, leaving a boundary term of order $\mc O((z-1)^{\delta})$. At infinity, it decays exponentially for $w>1$. Hence, we find $\mc L^{(w)}_{(23)}\Phi(w)=0$.

We now study the asymptotic behaviour of $\Phi(w)$ as $w\to\infty$. The main contribution to the integral comes from the region near $z=1$, and Watson's lemma gives 
\begin{equation}
\Phi(w)=\re^{\frac{\Lambda_3}{4}}\Gamma(\delta)\Lambda_3^{-\delta}w^{-m_2}\re^{-\frac{\Lambda_3 w}{2}}\rb{1+\mathcal{O}(w^{-1})}.
\end{equation}
For $\Re(\Lambda_3)>0$, this is the decaying behaviour that uniquely selects the solution $\Psi_{(23)}^{(\infty,-)}(w)$ defined in \eqref{HE:CHE_BCinf}. Here $m_3$ is replaced by $m_2$. Together with the normalisation of \eqref{HE:CHE_BCinf}, this proves \eqref{HE:Whiting_infty_behaviour}.
\end{proof}

\begin{definition}[CHE connection coefficients]
The coefficients $C^{(\pm)}$ are defined by
\begin{equation}
\Psi^{(1,+)}(z) = C^{(+)} \Psi^{(\infty,+)}(z) + C^{(-)} \Psi^{(\infty,-)}(z),
\label{HE:connection_coeff_CHE}
\end{equation}
where $\Psi^{(1,+)}$ and $\Psi^{(\infty,\pm)}$ are the solutions of the CHE \eqref{HE:CHE} defined in Convention~\ref{HE:local_solutions_CHE}.
\end{definition}
\begin{remark}
For analytic continuation in $\Lambda_3$, we follow
Convention~\ref{HE:Branch_Conventions} with $\Lambda_3$ in place of
$\Lambda_2$. \label{CHE_a:Branch_Conventions}
\end{remark}
\begin{lemma}[Holomorphy of the connection coefficients] \label{HE:CHE_CC_Holomorphy_lemma}
The connection coefficients $C^{(\pm)}$ defined in \eqref{HE:connection_coeff_CHE} are holomorphic functions of the parameters $(\{m_i\},u,\log\Lambda_3)$, with $m_1+m_2\not\in \mb Z_{<0}$ and $\Lambda_3\neq 0$.
\end{lemma}
\begin{proof}
The connection formula \eqref{HE:connection_coeff_CHE} gives
\begin{equation}
C^{(\pm)}=\pm\frac{W\rb{\Psi^{(1,+)},\Psi^{(\infty,\mp)}}}{W\rb{\Psi^{(\infty,+)},\Psi^{(\infty,-)}}}.
\label{HE:CHE_CC_Wronskians}
\end{equation}
Since $\Psi^{(1,+)}$ and $\Psi^{(\infty,\pm)}$ are solutions of \eqref{HE:CHE} in Schrödinger form, all the Wronskians are constant in $z$. Evaluating the Wronskian in the denominator at $z=\infty$ gives
\begin{equation}
W\rb{\Psi^{(\infty,+)},\Psi^{(\infty,-)}}=\Lambda_3.
\label{HE:CHE_Wronskian_inf}
\end{equation}
Since $\Psi^{(1,+)}$ is a Frobenius solution, it depends holomorphically on the parameters for $m_1+m_2\not\in\mb Z_{< 0}$, while holomorphy of $\Psi^{(\infty,\pm)}$ at $\Lambda_3\neq0$ follows from \cite[Chapter 7, Section 3]{Olver}. 
\end{proof}

\begin{proposition}[Symmetry of the Connection Coefficients]
\label{HE:CHE_CC_proposition}
Let $m_1,m_2,m_3,u\in\mb C$ and $\Lambda_3\neq 0$. Assume $m_1+m_2\not\in\mb Z_{<0}$ and $m_1+m_3\not\in\mb Z_{<0}$. Let $C^{(+)}$ be the connection coefficient defined as in \eqref{HE:connection_coeff_CHE}. Let $C^{(+)}_{(23)}$ be the connection coefficient defined analogously for the same problem with $m_2$ and $m_3$ exchanged. Then
\begin{equation}
 C_{(23)}^{(+)}=\frac{\Gamma(1+m_1+m_3)}{\Gamma(1+m_1+m_2)} \Lambda_3^{m_2-m_3} C^{(+)}.
 \label{HE:CHE_CC_symmetry_23}
\end{equation}
\end{proposition}
\begin{proof}
We first prove \eqref{HE:CHE_CC_symmetry_23} under the assumptions $\Lambda_3>0$ and $\Re(1+m_1+m_2)>0$, so that Lemma~\ref{HE:CHE_Integral_transform_Lemma} applies, and we also assume $\Re(m_1+m_3)\in(0,1)$. We then extend the relation to all admissible parameter values by holomorphy.

Following the strategy used in the proof of Theorem~\ref{HE:CC_theorem}, we introduce $\Phi(w)$ as in Lemma~\ref{HE:CHE_Integral_transform_Lemma}. Since $\Phi$ is a solution to the CHE with $m_2$ and $m_3$ exchanged, it can be expanded near $w=1$ in the basis $\Psi^{(1,\pm)}_{(23)}$ as follows:
\begin{equation}
\Phi(w) = c_+ \Psi^{(1,+)}_{(23)}+ c_- \Psi^{(1,-)}_{(23)},
\label{HE:Psi_basis_expansion_z1}
\end{equation}
where $c_\pm\in\mb C$. Then, the Wronskian $W\left(\Psi^{(1,+)}_{(23)},\Phi\right)$ can be evaluated either using \eqref{HE:Psi_basis_expansion_z1}, which gives
\begin{equation}
W\left(\Psi^{(1,+)}_{(23)},\Phi\right) = c_- W\left(\Psi^{(1,+)}_{(23)},\Psi^{(1,-)}_{(23)}\right),
\label{HE:CHE_Isosp_Proof_1}
\end{equation}
or using \eqref{HE:Whiting_infty_behaviour}, which gives
\begin{equation}
W\left(\Psi^{(1,+)}_{(23)},\Phi\right) = \re^{\frac{\Lambda_3}4}\Gamma(\delta)\Lambda_3^{1-\delta} C_{(23)}^{(+)},
\label{HE:CHE_Isosp_Proof_2}
\end{equation}
where we used \eqref{HE:CHE_CC_Wronskians} to rewrite the Wronskian of $\Psi^{(1,+)}_{(23)}$ and $\Psi^{(\infty,-)}_{(23)}$ in terms of $C_{(23)}^{(+)}$, together with $W\left(\Psi^{(\infty,+)}_{(23)},\Psi^{(\infty,-)}_{(23)}\right) = \Lambda_3$, as shown in \eqref{HE:CHE_Wronskian_inf} (exchanging the masses does not change this result). Since the Wronskians are independent of $w$, we can compute $W\left(\Psi^{(1,+)}_{(23)},\Psi^{(1,-)}_{(23)}\right)$ by taking the limit $w\to 1^+$, which gives
\begin{equation}
W\left(\Psi^{(1,+)}_{(23)},\Psi^{(1,-)}_{(23)}\right) = m_1+m_3.
\end{equation}
Hence, \eqref{HE:CHE_Isosp_Proof_1} and \eqref{HE:CHE_Isosp_Proof_2} give
\begin{equation}
c_- = \frac{\Gamma(\delta)\Lambda_3^{1-\delta}}{m_1+m_3}e^{\frac{\Lambda_3}4} C_{(23)}^{(+)}.
\label{HE:CHE_expression_c_1}
\end{equation}
We now study the behaviour of $\Phi(w)$ as $w\to 1^+$ to find the relation between $c_-$ and $C^{(+)}$. Using the connection formula \eqref{HE:connection_coeff_CHE}, we split the integral in \eqref{HE:Whiting_transform} into two terms of the form
\begin{equation}
C^{(\pm)}\int_1^\infty \re^{-\Lambda_3(w-\frac12)(z-\frac12)} z^{\frac{\gamma}{2}-1}(z-1)^{\frac{\delta}{2}-1}\Psi^{(\infty,\pm)}(z)\,dz.
\end{equation}
The term proportional to $C^{(-)}$ remains bounded as $w\to 1^+$, since $\Re(\delta)>0$ ensures convergence at $z=1$ and the exponential decay of $\Psi^{(\infty,-)}(z)$ ensures convergence as $z\to\infty$. On the other hand, the term proportional to $C^{(+)}$ involves $\Psi^{(\infty,+)}(z)$, which grows exponentially as $z\to\infty$. We introduce a sufficiently large cutoff $T>1$, so that the integral over $z\in(1,T)$ remains bounded as $w\to 1^+$, and we have
\begin{equation}
\begin{aligned}
\Phi(w) &= w^{\frac{\gamma_{(23)}}{2}}(w-1)^{\frac{\delta_{(23)}}{2}} \\
&\qquad\times\Bigg[
C^{(+)} \re^{\frac{\Lambda_3}{4}(2w-1)}\int_T^\infty \re^{-\Lambda_3(w-1)z} z^{m_1+m_3-1}\left(1+\mc O(z^{-1})\right)\,dz + \mc O(1)
\Bigg].
\end{aligned}
\end{equation}
Since $\Re(m_1+m_3)>0$ by hypothesis, we have
\begin{equation}
\int_T^\infty \re^{-\Lambda_3(w-1)z} z^{m_1+m_3-1}\,dz = \Gamma(m_1+m_3)\left[\Lambda_3(w-1)\right]^{-(m_1+m_3)}+\mc O(1),
\end{equation}
where the bounded remainder $\mc O(1)$ comes from extending the integration interval to $z\in(0,\infty)$. Moreover, since $\Re(m_1+m_3)<1$, the contribution of the $\mc O(z^{-1})$ remainder is also bounded as $w\to1^+$
\begin{equation}
    \int_T^\infty \re^{-\Lambda_3(w-1)z} z^{m_1+m_3-1}\mc O(z^{-1})\,dz = \mc O(1).
\end{equation}
Indeed, for $\Lambda_3>0$ and $w>1$, we have
\begin{equation}
    \left|\re^{-\Lambda_3(w-1)z} z^{m_1+m_3-1}\mc O(z^{-1})\right|\leq Cz^{\Re(m_1+m_3)-2},
\end{equation}
with $C>0$ independent of $z$ and $w$. This bound is integrable on $(T,\infty)$ because $\Re(m_1+m_3)<1$. Thus,
\begin{equation}
\Phi(w) = \frac{\Gamma(m_1+m_3)}{\Lambda_3^{m_1+m_3}} \re^{\frac{\Lambda_3}{4}}C^{(+)}(w-1)^{\frac{1-m_1-m_3}{2}}\Big(1 + \mc O(w-1)\Big) + \mc O\left((w-1)^{\frac{1+m_1+m_3}2}\right).
\end{equation}
Comparing this expression with \eqref{HE:Psi_basis_expansion_z1} gives
\begin{equation}
c_-=\frac{\Gamma(m_1+m_3)}{\Lambda_3^{m_1+m_3}} \re^{\frac{\Lambda_3}{4}}C^{(+)}.
\label{HE:CHE_expression_c_2}
\end{equation}
Finally, combining \eqref{HE:CHE_expression_c_1} and \eqref{HE:CHE_expression_c_2} yields \eqref{HE:CHE_CC_symmetry_23} on the specified parameter range. By Lemma~\ref{HE:CHE_CC_Holomorphy_lemma}, the connection coefficients are holomorphic functions of the parameters. For fixed $\{m_i\}$ and $u$, equation \eqref{HE:CHE_CC_symmetry_23} can be analytically continued in $\log\Lambda_3$, extending the relation to all $\Lambda_3\in\mb C\setminus\{0\}$ with the branch of Remark~\ref{CHE_a:Branch_Conventions}. Similarly, after fixing $u,\log\Lambda_3$ and two masses, the relation can be analytically continued to all values of the third mass that satisfy $m_1+m_2\not\in\mb Z_{<0}$ and $m_1+m_3\not\in\mb Z_{<0}$. 
 
\end{proof}

\begin{corollary}[Isospectrality for the CHE]
\label{HE:CHE_isospectral_corollary}
Let $m_1,m_2,m_3,u\in\mb C$ and $\Lambda_3\neq 0$. Let $i,j\in\{1,2,3\}$ with $i\neq j$, and assume $m_1+m_2\not\in\mb Z_{<0}$ both before and after exchanging $m_i$ and $m_j$. A non-trivial solution $\Psi(z)$ to the CHE \eqref{HE:CHE} with boundary conditions
\begin{equation}
\Psi(z)\propto \Psi^{(1,+)}(z), \qquad \Psi(z)\propto \Psi^{(\infty,-)}(z)
\label{HE:CHE_boundary_conditions_isosp}
\end{equation}
exists if and only if there is a non-trivial solution $\Psi_{(ij)}(z)$ to the CHE \eqref{HE:CHE} with $m_i$ and $m_j$ exchanged and all other parameters held fixed, satisfying the boundary conditions
\begin{equation}
\Psi_{(ij)}(z)\propto \Psi^{(1,+)}_{(ij)}(z), \qquad \Psi_{(ij)}(z)\propto \Psi_{(ij)}^{(\infty,-)}(z).
\end{equation}
Here the subscripts $(ij)$ denote the mass exchange specified in Convention~\ref{HE:subscript_conventions}.
\end{corollary}

\begin{proof}
We first consider $(ij)=(23)$. Under the stated assumptions, Proposition~\ref{HE:CHE_CC_proposition} applies, and the prefactor in \eqref{HE:CHE_CC_symmetry_23} is finite and nonzero. Hence
\begin{equation}
C^{(+)} = 0 \quad \iff \quad C_{(23)}^{(+)}=0,
\end{equation}
which, by \eqref{HE:connection_coeff_CHE}, is equivalent to the claimed correspondence between solutions satisfying the prescribed boundary conditions. For $(ij)=(12)$, both the CHE \eqref{HE:CHE} and the prescribed boundary conditions are unchanged, so isospectrality is immediate. Isospectrality for $(ij)=(13)$ follows by successively applying $(12)$, $(23)$ and $(12)$. At the middle step, the required restrictions are $m_1+m_2\not\in\mb Z_{<0}$ and $m_2+m_3\not\in\mb Z_{<0}$, which are precisely the assumptions of the corollary for this exchange.
\end{proof}
\begin{remark}
While completing this work, we have been informed that an alternative integral transform was recently proposed in
\cite{Hatsuda:SchwarzschildKerr}.\footnote{We thank Yasuyuki Hatsuda for sharing \cite{Hatsuda:SchwarzschildKerr} before publication.} Interestingly, its domain of definition extends beyond
the upper half-plane $\im\omega>0$. 
One can use the same arguments as above to prove isospectrality by replacing \eqref{HE:Whiting_transform} with this other transform.
\end{remark}

\section{More on Topological Stars}
\label{app:RTS}
\subsection{Some relevant identities }
For the proof of Theorem~\ref{RTS:MainThm}, define the
real functions $\widehat{\mc C}_i(r)$ by
$\mc C(r)=\widehat{\mc C}_2(r)\omega^2+
\widehat{\mc C}_1(r)\omega+\widehat{\mc C}_0(r)$ after substituting
$p=\eta+\xi^t\omega$. The quadratic coefficient can be written as
\begin{equation}
\begin{split}
\widehat{\mc C}_2(r)={}&
\bigl(1-(\xi^t)^2\bigr)(r^2-a^2)^2
-r(r^2-a^2)\bigl(r_b-(\xi^t)^2r_s\bigr)\\
&-r_br_s\left[a^2\bigl(1-(\xi^t)^2\bigr)
+(a_s-a_b\xi^t)^2\right].
\end{split}
\label{RTS:C2hat}
\end{equation}
The linear and constant coefficients are
\begin{equation}
\begin{aligned}
\widehat{\mc C}_1(r)={}&2\eta\left\{
\xi^t\left[-(r^2-a^2)^2+r  r_s(r^2-a^2)-a_s^2r_br_s\right]
+a_ba_sr_br_s\right\}\\
&+2m\left[a_br_b\xi^t(r-r_s)-a_sr_s(r-r_b)\right],\\
\widehat{\mc C}_0(r)={}&-a^2m^2+2a_bm\eta r_b(r-r_s)-\Delta(r)(r^2-a^2)\mu^2\\
&+\eta^2\left[-(r^2-a^2)^2+r r_s(r^2-a^2)-a_s^2r_br_s\right].
\end{aligned}
\label{RTS:C1C0hat}
\end{equation}
Moreover, its constant coefficient satisfies
\begin{equation}
\begin{split}
m^2\Delta(r)-\widehat{\mc C}_0(r)={}&
(r-r_b)(r-r_s)
\left(m-\frac{a_br_b}{r-r_b}\eta\right)^2\\
&+\Delta(r)(r^2-a^2)\mu^2+\frac{\eta^2\Delta(r)}{r-r_b}
\left[r^3-a^2(r-r_b)\right].
\end{split}
\label{RTS:C0hat_positive}
\end{equation}

We now show that the right-hand side of
\eqref{RTS:C0hat_positive} is non-negative for $r\in[r_+,\infty)$.
The first term is non-negative because
$r\geq r_+\geq r_b\geq r_s$. For the second term, note that
$\mu^2\geq0$, $\Delta(r)=(r-r_+)(r-r_-)\geq0$. Moreover, $\Delta(r_+)=0$ implies
$a^2=(r_+-r_s)(r_+-r_b)\leq r_+^2$. Hence
$r^2-a^2\geq0$ for $r\geq r_+$, so all the factors in the second term are non-negative. Finally, for the last term, note that $\eta^2\geq0$,
$r-r_b>0$ for $r>r_+$, and
$r^3-a^2(r-r_b)=r(r^2-a^2)+a^2r_b\geq0$, which follows from the previous inequalities.
Thus, the last term in \eqref{RTS:C0hat_positive} is also
non-negative, and the inequality follows.

To make the positivity of \eqref{RTS:C2hat} manifest, introduce
\begin{equation}
\delta_0=r_s,\qquad
\delta_1=r_b-r_s,\qquad
\delta_2=r_+-r_b,\qquad
r=r_++x,
\label{RTS:delta_variables}
\end{equation}
where $\delta_i,x\geq0$. Direct expansion gives
\begin{equation}
\begin{aligned}
\widehat{\mc C}_2(r)&=
\frac{\delta_1x}{(\delta_0+\delta_1)^3(\delta_1+\delta_2)^2}
\widehat{\mc P}_2(\{\delta_i\};x)\geq0,
\qquad x\geq0,\\
\widehat{\mc P}_2(\{\delta_i\};x)&=
\delta_0^6(\delta_1+2\delta_2)
+3\delta_0^5(\delta_1+2\delta_2)
\bigl(2(\delta_1+\delta_2)+x\bigr)\\
&\quad+3\delta_0^4\Bigl[(\delta_1+\delta_2)(\delta_1+2\delta_2)
(5\delta_1+4\delta_2)+x^2(\delta_1+2\delta_2)
+x(\delta_1+\delta_2)(5\delta_1+8\delta_2)\Bigr]\\
&\quad+\delta_0^3\Bigl[4(\delta_1+\delta_2)^2(\delta_1+2\delta_2)
(5\delta_1+2\delta_2)+x^3(\delta_1+2\delta_2)\\
&\hspace{38mm}+4x^2(\delta_1+\delta_2)(3\delta_1+4\delta_2)
\mathrel{+}2x(\delta_1+\delta_2)(3\delta_1+4\delta_2)\\
&\hspace{51mm}\times(5\delta_1+4\delta_2)\Bigr]\\
&\quad+3\delta_0^2(\delta_1+\delta_2)^2(\delta_1+2\delta_2+x)
\\
&\hspace{27mm}\times
\bigl(5\delta_1^2+4\delta_1\delta_2+x^2+5\delta_1x+2\delta_2x\bigr)\\
&\quad+3\delta_0\delta_1(\delta_1+\delta_2)^2(\delta_1+x)
\\
&\hspace{27mm}\times(\delta_1+2\delta_2+x)
\bigl(2(\delta_1+\delta_2)+x\bigr)\\
&\quad+\delta_1^2(\delta_1+\delta_2)^2(\delta_1+2\delta_2+x)
\\
&\hspace{27mm}\times
\Bigl[\delta_2(\delta_1+2x)+(\delta_1+x)^2\Bigr].
\end{aligned}
\label{RTS:C2hat_positive}
\end{equation}
Thus, $\widehat{\mc P}_2$ is manifestly non-negative for
$\delta_0,\delta_1,\delta_2,x\geq0$, while
$\widehat{\mc C}_2(r_+)=0$.

Equations \eqref{RTS:C0hat_positive} and
\eqref{RTS:C2hat_positive} prove the last inequality in
\eqref{RTS:im_omega_Q}.

\subsection{Construction of the explicit bound state}
\label{app:RTS_explicit_bound_state}
The bound-state solutions of Proposition~\ref{RTS:explicit_bound_state} arise naturally as solutions to the  mass-exchanged problem of Proposition~\ref{RTS:MS_isospectrality_prop}.
To see this, we begin by noting that $\mathcal Q_{(23)}(z)$ as defined in \eqref{RTS:MS_potential_simplified} does not depend on $z$ when $m_3=-1-\alpha+\gamma$. This condition can also be written as $m_2+m_3=-1$ using the dictionary \eqref{RTS:MS_dictionary}. When $\mc Q_{(23)}$ is a negative constant and \eqref{RTS:MS_improved_bound_p1} is satisfied (in this case it reduces to $\gamma>0$), Theorem~\ref{RTS:MS_improved_bound_thm} ensures that no bound state can exist. However, when $\mathcal Q_{(23)}$ vanishes, the differential equation \eqref{RTS:MS_phi_ODE_f} simplifies drastically, and it admits the constant solution $\phi_0(z)=1$ which satisfies the required boundary conditions \eqref{RTS:MS_BC_phi}. Using \eqref{RTS:MS_phi_def} and \eqref{RTS:MS_function_redefinition}, this gives the non-trivial solution
\begin{equation}
R(r) = \frac{f(z)}{\sqrt{z(z-1)}}\phi_0(z), \qquad z=\frac{r-r_-}{r_+-r_-},
\end{equation}
which, using the definition of $f(z)$ in \eqref{RTS:MS_f_def}, gives, up to an overall normalisation
\begin{equation}
R(r)=(r-r_-)^{- \alpha-\frac 12 }(r-r_+)^{\gamma-\frac 12 }\re^{-\kappa r}.
\label{RTS:MS_isospectral_solution}
\end{equation}
This is a solution to the isospectral problem obtained by swapping $m_2$ and $m_3$. Since the constraints we imposed are symmetric under the exchange of $m_2$ with $m_3$, a solution to the original problem under the same constraints is obtained by swapping back the masses, while keeping $m_1$ and the other parameters in \eqref{RTS:MS_dictionary} fixed. Since $m_3=-1-\alpha+\gamma$ here, we need a transformation $(\alpha,\gamma)\to(\tilde\alpha,\tilde\gamma)$  that satisfies three different constraints
\begin{equation}
\begin{aligned}
m_1 & = \alpha+\gamma = \tilde\alpha+\tilde\gamma, \\
m_2 & = \alpha - \gamma = -1 - \tilde\alpha + \tilde \gamma,\\
m_3 & = -1 - \alpha+\gamma = \tilde \alpha-\tilde\gamma.\\
\end{aligned}
\end{equation}
This system is solved by $\tilde\gamma = \alpha + \frac 12$ and $\tilde\alpha = \gamma - \frac 12$. Applying this transformation in \eqref{RTS:MS_isospectral_solution} yields \eqref{RTS:MS_saturating_solution}.

\subsection{Odd-parity perturbations of non-rotating topological stars}
\label{app:NRTS_odd}
We consider odd-parity gravitational and electromagnetic perturbations of static topological stars, with $r_b>r_s>0$. In particular, we focus on the system $(h_r,c_y,h_t)$ studied in \cite[Section~2.2.1]{Bena:2024hoh}, where the perturbations have time dependence $\re^{-\ri\omega t}$ and $p=0$. The background metric is the $a=0$ limit of \eqref{RTS:metric}. Here $h_r(r)$ and $h_t(r)$ are the amplitudes of the odd-parity metric perturbation, while $c_y(r)$ describes the electromagnetic perturbation.

For $\ell\geq2$, eliminating $h_t$ leaves two coupled radial equations for $h_r$ and $c_y$. Following \cite[eqs.~(2.20)--(2.21)]{Bena:2024hoh}, we introduce two functions $\Psi_\pm(r)$ as $r$-dependent linear combinations of these amplitudes. The system then decouples into two second-order equations that read
\begin{equation}
 \Psi_\pm''+Q_\pm(r)\Psi_\pm=0,
\label{NRTS:odd_ODE}
\end{equation}
where, following \cite[eq.~(2.24)]{Bena:2024hoh},
\begin{equation}
\begin{aligned}
 Q_\pm(r)={}&\frac{r^3}{(r-r_s)^2(r-r_b)}\Bigg[
 \omega^2-\frac{\ell(\ell+1)}{r^2}
 +\frac{(2r_b+3r_s)(1\pm{\tt{v}})+2r_s(\ell^2+\ell+1)}{2r^3}\\
 &\hspace{3cm}
 -\frac{r_s\left[(2r_b+3r_s)(1\pm{\tt{v}})+8r_b+\frac32r_s\right]}{2r^4}
 +\frac{15r_br_s^2}{4r^5}\Bigg],
\end{aligned}
\label{NRTS:odd_potential}
\end{equation}
and
\begin{equation}
{\tt{v}}=\sqrt{1+\frac{12(\ell+2)(\ell-1)r_br_s}{(2r_b+3r_s)^2}}.
\label{NRTS:odd_gamma}
\end{equation}
All derivatives below are taken with respect to $r$.
The boundary conditions are regularity at the cap and outgoing waves at infinity. These conditions must be imposed on $h_r,c_y,h_t$. At the cap, smoothness requires $h_r,h_t=\mathcal{O}(1)$ and $c_y=\mathcal{O}(r-r_b)$. Using their relation to $\Psi_\pm$, we find 
\begin{equation}
 \Psi_\pm(r)=
 \begin{cases}
 \mathcal{O}(r-r_b),&r\to r_b,\\[3pt]
 A_\pm^{\rm out} r^{\frac{\ri\omega}{2}(r_b+2r_s)}\re^{\ri\omega r}
 \left(1+\mathcal{O}(r^{-1})\right),&r\to\infty.
 \end{cases}
\label{NRTS:odd_BC}
\end{equation}
The first line of \eqref{NRTS:odd_BC} imposes regularity at the smooth cap $r=r_b$ while the second line selects the outgoing solution at infinity.

For $\ell=1$, the equation for $c_y$ decouples directly in
\cite[eq.~(2.12)]{Bena:2024hoh}. For $\omega\neq 0$, if $c_y=0$, the remaining metric perturbations are pure gauge. Thus, to prove mode stability, it will be sufficient to prove the absence of nontrivial solutions for $c_y$. Its equation reads
\begin{equation}
 \frac{\dd}{\dd r}\left(\frac{r-r_s}{r}\frac{\dd c_y}{\dd r}\right)
 +\left[\frac{r^2\omega^2}{(r-r_b)(r-r_s)}
 -\frac{2r^2+3r_br_s}{r^3(r-r_b)}\right]c_y=0.
\label{NRTS:odd_dipole}
\end{equation}
The boundary conditions impose regularity at the cap and outgoing
behaviour at infinity, yielding
\begin{equation}
 c_y(r)=
 \begin{cases}
 \mathcal{O}(r-r_b), & r\to r_b,\\
 A_y^{\rm out} r^{\frac{\ri\omega}{2}(r_b+2r_s)}\re^{\ri\omega r}
 \left(1+\mathcal{O}(r^{-1})\right), & r\to\infty.
 \end{cases}
\label{NRTS:odd_dipole_BC}
\end{equation}

\begin{proposition}[Mode stability of odd-parity perturbations]
\label{NRTS:odd_mode_stability}
Let $r_b>r_s>0$ and $\ell\geq1$. The radial equations \eqref{NRTS:odd_ODE} for $\ell\geq2$ and \eqref{NRTS:odd_dipole} for $\ell=1$ admit no non-trivial solution regular at the cap and outgoing at infinity with $\im(\omega)>0$ or $\omega\in\mathbb R\setminus\{0\}$.
\end{proposition}

\begin{proof}
We first consider $\ell\geq2$ and $\im(\omega)>0$. Equation \eqref{NRTS:odd_ODE} has the form \eqref{MPdS:General_ODE}, with derivative coefficient equal to $1$ and interval $I=(r_b,\infty)$. In this case, the outgoing solutions decay exponentially at infinity. At the cap, regularity gives $\Psi_\pm=\mathcal{O}(r-r_b)$ and bounded first derivatives. Thus,
\begin{equation}
 \lim_{r\to r_b^+}\overline{\Psi_\pm}\Psi_\pm'
 =\lim_{r\to\infty}\overline{\Psi_\pm}\Psi_\pm'=0.
\label{NRTS:odd_boundary_term}
\end{equation}
For $\ell\geq2$, the definition \eqref{NRTS:odd_gamma} and $r_b>r_s$ give
\begin{equation}
 (2r_b+3r_s)(1+{\tt v})\leq2\ell(\ell+1)r_b+2r_s.
\label{NRTS:odd_gamma_bound}
\end{equation}
Using \eqref{NRTS:odd_gamma_bound} in the expression for $Q_\pm$, we find
\begin{equation}
 \begin{split}
 \frac{\im(\bar\omega Q_\pm)}{\im(\omega)}
 \geq{}&\frac{r^3|\omega|^2}{(r-r_b)(r-r_s)^2}\\
 &+\frac{4[\ell(\ell+1)-2]r(r-r_s)+8(r-r_s)^2+7r_s^2}
 {4r^2(r-r_s)^2}>0.
 \end{split}
\label{NRTS:odd_positivity}
\end{equation}
Equations \eqref{NRTS:odd_boundary_term} and \eqref{NRTS:odd_positivity} verify the boundary and positivity conditions of Lemma~\ref{MPdS:Stability_Lemma}. Thus all its hypotheses are satisfied, and the only solution is $\Psi_\pm=0$.

Now consider $\omega\in\mathbb R\setminus\{0\}$. In this case, $Q_\pm$ are real, so $\Psi_\pm$ and their complex conjugates $\overline{\Psi_\pm}$ satisfy the same Schr\"odinger equations. Hence the Wronskians
\begin{equation}
 \mathcal W_\pm(r)=
 \overline{\Psi_\pm}\Psi_\pm'
 -\Psi_\pm\overline{\Psi_\pm'}
\end{equation}
are constant. The boundary conditions \eqref{NRTS:odd_BC} imply
\begin{equation}
 \mathcal W_\pm(r_b)=0, \qquad \lim_{r\to\infty}\mathcal W_\pm(r) =2\ri\omega|A_\pm^{\rm out}|^2.
\end{equation}
Since the Wronskians are constant and $\omega\neq0$, we obtain $A_\pm^{\rm out}=0$. The outgoing condition selects a one-dimensional space of solutions at infinity, so $\Psi_\pm=0$.

It remains to consider $\ell=1$.
For $\im(\omega)>0$, the function multiplying $c_y$ in \eqref{NRTS:odd_dipole} satisfies the positivity condition of Lemma~\ref{MPdS:Stability_Lemma}: the coefficient of $\omega^2$ is positive and the remaining term is negative for $r>r_b$. The derivative coefficient is $(r-r_s)/r>0$. The boundary conditions \eqref{NRTS:odd_dipole_BC} impose regularity at the cap and, for $\im\omega>0$, exponential decay at infinity, yielding
\begin{equation}
 \lim_{r\to r_b^+}\frac{r-r_s}{r}\overline{c_y}c_y'
 =\lim_{r\to\infty}\frac{r-r_s}{r}\overline{c_y}c_y'=0.
\label{NRTS:odd_dipole_boundary}
\end{equation}
Thus Lemma~\ref{MPdS:Stability_Lemma} gives $c_y=0$. 
For $\omega\in\mathbb R\setminus\{0\}$, let us define the weighted Wronskian as
\begin{equation}
 \mathcal W_y(r)=\frac{r-r_s}{r}
 \left(\overline{c_y}c_y'-c_y\overline{c_y'}\right).
\label{NRTS:odd_dipole_Wronskian}
\end{equation}
By using \eqref{NRTS:odd_dipole} and its complex conjugate it is easy to see that $\mathcal W_y'=0$. Regularity at the cap gives $\mathcal W_y(r_b)=0$, while the outgoing behaviour at infinity gives 
\begin{equation}
    \lim_{r\to\infty}\mathcal W_y(r)=2\ri\omega|A_y^{\rm out}|^2,
\end{equation}
where $A_y^{\rm out}$ denotes the outgoing amplitude of $c_y$. Therefore we get $A_y^{\rm out}=0$, and hence $c_y=0$. 
\end{proof}

Finally, there is no odd-parity $\ell=0$ perturbation, since the corresponding angular harmonics vanish. Therefore, this system has no non-trivial physical modes with $\omega\neq0$ and $\im(\omega)\geq0$, for any $r_b>r_s>0$.

\bibliographystyle{ytphys}
\bibliography{biblio}

\providecommand{\href}[2]{#2}\begingroup\raggedright\begin{thebibliography}{10}

\bibitem{RW}
T.~Regge and J.~A. Wheeler, {\slshape {Stability of a Schwarzschild
  Singularity},} \href{https://link.aps.org/doi/10.1103/PhysRev.108.1063}{{\em
  Phys. Rev.} {\bfseries 108} (Nov, 1957) 1063--1069}.

\bibitem{zerilli1970}
F.~J. Zerilli, {\slshape Gravitational {{Field}} of a {{Particle Falling}} in a
  {{Schwarzschild Geometry Analyzed}} in {{Tensor Harmonics}},} {\em Phys. Rev.
  D} {\bfseries 2} (Nov., 1970) 2141--2160.

\bibitem{teukolsky1972}
S.~A. Teukolsky, {\slshape Rotating {{Black Holes}}: {{Separable Wave
  Equations}} for {{Gravitational}} and {{Electromagnetic Perturbations}},}
  {\em Phys. Rev. Lett.} {\bfseries 29} (Oct., 1972) 1114--1118.

\bibitem{Chandrasekhar:1985kt}
S.~Chandrasekhar,
  \href{https://dx.doi.org/10.1093/oso/9780198503705.001.0001}{{\em The
  Mathematical Theory of Black Holes}}.
\newblock Oxford University Press, 09, 1998.

\bibitem{Whiting:1989}
B.~F. Whiting, {\slshape {Mode Stability of the Kerr Black Hole},}
  \href{https://dx.doi.org/10.1063/1.528308}{{\em J. Math. Phys.} {\bfseries
  30} (1989) 1301}.

\bibitem{Shlapentokh-Rothman:2013hza}
Y.~Shlapentokh-Rothman, {\slshape {Quantitative Mode Stability for the Wave
  Equation on the Kerr Spacetime},}
  \href{https://dx.doi.org/10.1007/s00023-014-0315-7}{{\em Annales Henri
  Poincare} {\bfseries 16} (2015) 289--345},
  \href{http://arxiv.org/abs/1302.6902}{{ arXiv:1302.6902~[gr-qc]}}.

\bibitem{Andersson:2016epf}
L.~Andersson, S.~Ma, C.~Paganini, and B.~F. Whiting, {\slshape {Mode stability
  on the real axis},} \href{https://dx.doi.org/10.1063/1.4991656}{{\em J. Math.
  Phys.} {\bfseries 58} (2017) 072501},
  \href{http://arxiv.org/abs/1607.02759}{{ arXiv:1607.02759~[gr-qc]}}.

\bibitem{TeixeiradaCosta:2019skg}
R.~Teixeira~da Costa, {\slshape {Mode stability for the Teukolsky equation on
  extremal and subextremal Kerr spacetimes},}
  \href{https://dx.doi.org/10.1007/s00220-020-03796-z}{{\em Commun. Math.
  Phys.} {\bfseries 378} (2020) 705--781},
  \href{http://arxiv.org/abs/1910.02854}{{ arXiv:1910.02854~[gr-qc]}}.

\bibitem{Casals:2021ugr}
M.~Casals and R.~T. da~Costa, {\slshape {Hidden Spectral Symmetries and Mode
  Stability of Subextremal Kerr(-de Sitter) Black Holes},}
  \href{https://dx.doi.org/10.1007/s00220-022-04410-0}{{\em Commun. Math.
  Phys.} {\bfseries 394} (2022) 797--832},
  \href{http://arxiv.org/abs/2105.13329}{{ arXiv:2105.13329~[gr-qc]}}.

\bibitem{Hintz:2021rbv}
P.~Hintz, {\slshape {Mode stability and shallow quasinormal modes of Kerr-de
  Sitter black holes away from extremality},}
  \href{http://arxiv.org/abs/2112.14431}{{ arXiv:2112.14431~[gr-qc]}}.

\bibitem{HintzPetersenVasy:2025}
P.~Hintz, O.~Petersen, and A.~Vasy, {\slshape {Conditional non-linear stability
  of Kerr-de Sitter spacetimes in the full subextremal range},}
  \href{http://arxiv.org/abs/2508.06620}{{ arXiv:2508.06620~[gr-qc]}}.

\bibitem{Aminov:2020yma}
G.~Aminov, A.~Grassi, and Y.~Hatsuda, {\slshape {Black Hole Quasinormal Modes
  and Seiberg\textendash{}Witten Theory},}
  \href{https://dx.doi.org/10.1007/s00023-021-01137-x}{{\em Annales Henri
  Poincare} {\bfseries 23} (2022) 1951--1977},
  \href{http://arxiv.org/abs/2006.06111}{{ arXiv:2006.06111~[hep-th]}}.

\bibitem{Nekrasov:2009rc}
N.~A. Nekrasov and S.~L. Shatashvili,
  \href{https://dx.doi.org/10.1142/9789814304634_0015}{{\slshape {Quantization
  of Integrable Systems and Four Dimensional Gauge Theories},}} in {\em {16th
  International Congress on Mathematical Physics}}, pp.~265--289.
\newblock 2010.
\newblock \href{http://arxiv.org/abs/0908.4052}{{ arXiv:0908.4052~[hep-th]}}.

\bibitem{Bianchi:2021mft}
M.~Bianchi, D.~Consoli, A.~Grillo, and J.~F. Morales, {\slshape {More on the
  SW-QNM correspondence},}
  \href{https://dx.doi.org/10.1007/JHEP01(2022)024}{{\em JHEP} {\bfseries 01}
  (2022) 024}, \href{http://arxiv.org/abs/2109.09804}{{
  arXiv:2109.09804~[hep-th]}}.

\bibitem{Ge:2025yqk}
X.-H. Ge, M.~Matsumoto, and K.~Zhang, {\slshape {Massive vector field
  perturbations in the Schwarzschild spacetime from supersymmetric gauge
  theory},} \href{https://dx.doi.org/10.1103/3dwl-gg8g}{{\em Phys. Rev. D}
  {\bfseries 112} (2025) 046024}, \href{http://arxiv.org/abs/2502.15627}{{
  arXiv:2502.15627~[hep-th]}}.

\bibitem{Silva:2025khf}
H.~O. Silva, J.-W. Kim, and M.~V.~S. Saketh, {\slshape {Kerr-Newman quasinormal
  modes and Seiberg-Witten theory},}
  \href{https://dx.doi.org/10.1103/PhysRevD.111.104021}{{\em Phys. Rev. D}
  {\bfseries 111} (2025) 104021}, \href{http://arxiv.org/abs/2502.17488}{{
  arXiv:2502.17488~[gr-qc]}}.

\bibitem{Jiang:2025mcj}
J.~Jiang and W.~Cai, {\slshape {Analytic computation of dilaton black hole
  quasinormal modes via the Seiberg-Witten theory},}
  \href{https://dx.doi.org/10.1103/71pw-vxlw}{{\em Phys. Rev. D} {\bfseries
  113} (2026) 046007}, \href{http://arxiv.org/abs/2511.17143}{{
  arXiv:2511.17143~[hep-th]}}.

\bibitem{Wang:2026kue}
Y.-R. Wang, P.~Yang, and K.~Zhang, {\slshape {Quasinormal modes of extremal
  Reissner-Nordstr{\"o}m black holes via Seiberg-Witten quantization},}
  \href{https://dx.doi.org/10.1007/JHEP07(2026)121}{{\em JHEP} {\bfseries 07}
  (2026) 121}, \href{http://arxiv.org/abs/2603.19168}{{
  arXiv:2603.19168~[hep-th]}}.

\bibitem{Bianchi:2022fuzzballs}
M.~Bianchi and G.~Di~Russo, {\slshape {2-charge circular fuzz-balls and their
  perturbations},} \href{https://dx.doi.org/10.1007/JHEP08(2023)217}{{\em JHEP}
  {\bfseries 08} (2023) 217}, \href{http://arxiv.org/abs/2212.07504}{{
  arXiv:2212.07504~[hep-th]}}.

\bibitem{Bianchi:2023JMaRT}
M.~Bianchi, C.~Di~Benedetto, G.~Di~Russo, and G.~Sudano, {\slshape {Charge
  instability of JMaRT geometries},}
  \href{https://dx.doi.org/10.1007/JHEP09(2023)078}{{\em JHEP} {\bfseries 09}
  (2023) 078}, \href{http://arxiv.org/abs/2305.00865}{{
  arXiv:2305.00865~[hep-th]}}.

\bibitem{DiRusso:2025RN}
G.~Di~Russo and A.~Tokareva, {\slshape {Scalar quasinormal modes in
  Reissner--Nordstr{\"o}m black holes: implications for Weak Gravity
  Conjecture},} \href{https://dx.doi.org/10.1007/JHEP07(2026)202}{{\em JHEP}
  {\bfseries 07} (2026) 202}, \href{http://arxiv.org/abs/2510.06813}{{
  arXiv:2510.06813~[hep-th]}}.

\bibitem{Nakajima:2021yfz}
H.~Nakajima and W.~Lin, {\slshape {New Chandrasekhar transformation in Kerr
  spacetime},} \href{https://dx.doi.org/10.1103/PhysRevD.105.064036}{{\em Phys.
  Rev. D} {\bfseries 105} (2022) 064036},
  \href{http://arxiv.org/abs/2111.05857}{{ arXiv:2111.05857~[gr-qc]}}.

\bibitem{Hollands:2026Painleve}
S.~Hollands, A.~Ishibashi, and J.~Zahn, {\slshape {Hidden Symmetry of
  Kerr-deSitter from Manifest Symmetry of Painlev\'e VI},}
  \href{http://arxiv.org/abs/2608.02259}{{ arXiv:2608.02259~[gr-qc]}}.

\bibitem{Novaes:2014lha}
F.~Novaes and B.~Carneiro~da Cunha, {\slshape {Isomonodromy, Painlev{\'e}
  transcendents and scattering off of black holes},}
  \href{https://dx.doi.org/10.1007/JHEP07(2014)132}{{\em JHEP} {\bfseries 07}
  (2014) 132}, \href{http://arxiv.org/abs/1404.5188}{{
  arXiv:1404.5188~[hep-th]}}.

\bibitem{Cveti__2022}
M.~Cveti{\v{c}}, C.~N. Pope, B.~F. Whiting, and H.~Zhang, {\slshape Mode
  stability for massless scalars in five-dimensional black hole backgrounds,}
  \href{http://dx.doi.org/10.1103/PhysRevD.106.104026}{{\em Physical Review D}
  {\bfseries 106} (Nov., 2022) 104026}.

\bibitem{Bianchi:2025uis}
M.~Bianchi, G.~Dibitetto, J.~F. Morales, and A.~Ruip{\'e}rez, {\slshape
  {Rotating Topological Stars},} \href{http://arxiv.org/abs/2504.12235}{{
  arXiv:2504.12235~[hep-th]}}.

\bibitem{Myers:1986un}
R.~C. Myers and M.~J. Perry, {\slshape {Black Holes in Higher Dimensional
  Space-Times},} \href{https://dx.doi.org/10.1016/0003-4916(86)90186-7}{{\em
  Annals Phys.} {\bfseries 172} (1986) 304}.

\bibitem{Hawking:1998kw}
S.~W. Hawking, C.~J. Hunter, and M.~Taylor, {\slshape {Rotation and the AdS /
  CFT correspondence},}
  \href{https://dx.doi.org/10.1103/PhysRevD.59.064005}{{\em Phys. Rev. D}
  {\bfseries 59} (1999) 064005}, \href{http://arxiv.org/abs/hep-th/9811056}{{
  arXiv:hep-th/9811056}}.

\bibitem{Gibbons:2004uw}
G.~W. Gibbons, H.~Lu, D.~N. Page, and C.~N. Pope, {\slshape {The General
  Kerr-de Sitter metrics in all dimensions},}
  \href{https://dx.doi.org/10.1016/j.geomphys.2004.05.001}{{\em J. Geom. Phys.}
  {\bfseries 53} (2005) 49--73}, \href{http://arxiv.org/abs/hep-th/0404008}{{
  arXiv:hep-th/0404008}}.

\bibitem{Gibbons:2004js}
G.~W. Gibbons, H.~Lu, D.~N. Page, and C.~N. Pope, {\slshape {Rotating black
  holes in higher dimensions with a cosmological constant},}
  \href{https://dx.doi.org/10.1103/PhysRevLett.93.171102}{{\em Phys. Rev.
  Lett.} {\bfseries 93} (2004) 171102},
  \href{http://arxiv.org/abs/hep-th/0409155}{{ arXiv:hep-th/0409155}}.

\bibitem{Cvetic:1997uw}
M.~Cvetic and F.~Larsen, {\slshape {General rotating black holes in string
  theory: Grey body factors and event horizons},}
  \href{https://dx.doi.org/10.1103/PhysRevD.56.4994}{{\em Phys. Rev. D}
  {\bfseries 56} (1997) 4994--5007},
  \href{http://arxiv.org/abs/hep-th/9705192}{{ arXiv:hep-th/9705192}}.

\bibitem{Vasudevan:2004ca}
M.~Vasudevan, K.~A. Stevens, and D.~N. Page, {\slshape {Separability of the
  Hamilton-Jacobi and Klein-Gordon equations in Kerr-de Sitter metrics},}
  \href{https://dx.doi.org/10.1088/0264-9381/22/2/007}{{\em Class. Quant.
  Grav.} {\bfseries 22} (2005) 339--352},
  \href{http://arxiv.org/abs/gr-qc/0405125}{{ arXiv:gr-qc/0405125}}.

\bibitem{Kunduri:2005fq}
H.~K. Kunduri and J.~Lucietti, {\slshape {Integrability and the Kerr-(A)dS
  black hole in five dimensions},}
  \href{https://dx.doi.org/10.1103/PhysRevD.71.104021}{{\em Phys. Rev. D}
  {\bfseries 71} (2005) 104021}, \href{http://arxiv.org/abs/hep-th/0502124}{{
  arXiv:hep-th/0502124}}.

\bibitem{Vasudevan:2005js}
M.~Vasudevan and K.~A. Stevens, {\slshape {Integrability of particle motion and
  scalar field propagation in Kerr-(Anti) de Sitter black hole spacetimes in
  all dimensions},} \href{https://dx.doi.org/10.1103/PhysRevD.72.124008}{{\em
  Phys. Rev. D} {\bfseries 72} (2005) 124008},
  \href{http://arxiv.org/abs/gr-qc/0507096}{{ arXiv:gr-qc/0507096}}.

\bibitem{Cho:2011pb}
H.~T. Cho, A.~S. Cornell, J.~Doukas, and W.~Naylor, {\slshape {Scalar
  spheroidal harmonics in five dimensional Kerr-(A)dS},}
  \href{https://dx.doi.org/10.1143/PTP.128.227}{{\em Prog. Theor. Phys.}
  {\bfseries 128} (2012) 227--241}, \href{http://arxiv.org/abs/1106.1426}{{
  arXiv:1106.1426~[gr-qc]}}.

\bibitem{LopezOrtega2006}
A.~L{\'o}pez-Ortega, {\slshape {Quasinormal modes of $D$-dimensional de Sitter
  spacetime},} \href{https://dx.doi.org/10.1007/s10714-006-0335-9}{{\em Gen.
  Rel. Grav.} {\bfseries 38} (2006) 1565--1591},
  \href{http://arxiv.org/abs/gr-qc/0605027}{{ arXiv:gr-qc/0605027}}.

\bibitem{Marolf:2010IR}
D.~Marolf and I.~A. Morrison, {\slshape {The IR stability of de Sitter QFT:
  results at all orders},}
  \href{https://dx.doi.org/10.1103/PhysRevD.84.044040}{{\em Phys. Rev. D}
  {\bfseries 84} (2011) 044040}, \href{http://arxiv.org/abs/1010.5327}{{
  arXiv:1010.5327~[gr-qc]}}.

\bibitem{Isono:2020dSCFT}
H.~Isono, H.~M. Liu, and T.~Noumi, {\slshape {Wavefunctions in dS/CFT
  revisited: principal series and double-trace deformations},}
  \href{https://dx.doi.org/10.1007/JHEP04(2021)166}{{\em JHEP} {\bfseries 04}
  (2021) 166}, \href{http://arxiv.org/abs/2011.09479}{{
  arXiv:2011.09479~[hep-th]}}.

\bibitem{Frolov_2007}
V.~P. Frolov, P.~Krtou{\v{s}}, and D.~Kubizn{\'a}k, {\slshape Separability of
  hamilton-jacobi and klein-gordon equations in general kerr-nut-ads
  spacetimes,} \href{http://dx.doi.org/10.1088/1126-6708/2007/02/005}{{\em
  Journal of High Energy Physics} {\bfseries 2007} (Feb., 2007) 005--005}.

\bibitem{Jorge:2014Greybody}
R.~Jorge, E.~S. de~Oliveira, and J.~V. Rocha, {\slshape Greybody factors for
  rotating black holes in higher dimensions,}
  \href{https://dx.doi.org/10.1088/0264-9381/32/6/065008}{{\em Class. Quant.
  Grav.} {\bfseries 32} (2015) 065008}, \href{http://arxiv.org/abs/1410.4590}{{
  arXiv:1410.4590~[gr-qc]}}.

\bibitem{Hatsuda:2020iql}
Y.~Hatsuda, {\slshape {An alternative to the Teukolsky equation},}
  \href{https://dx.doi.org/10.1007/s10714-021-02866-4}{{\em Gen. Rel. Grav.}
  {\bfseries 53} (2021) 93}, \href{http://arxiv.org/abs/2007.07906}{{
  arXiv:2007.07906~[gr-qc]}}.

\bibitem{Olver}
F.~W.~J. Olver, {\em Asymptotics and Special Functions}.
\newblock AKP Classics. A K Peters, Wellesley, MA, 1997.
\newblock Reprint of the 1974 original published by Academic Press.

\bibitem{Alekseev:2019gkl}
S.~Alekseev, A.~Gorsky, and M.~Litvinov, {\slshape {Toward the Pole},}
  \href{https://dx.doi.org/10.1007/JHEP03(2020)157}{{\em JHEP} {\bfseries 03}
  (2020) 157}, \href{http://arxiv.org/abs/1911.01334}{{
  arXiv:1911.01334~[hep-th]}}.

\bibitem{Bonelli:2025bmt}
G.~Bonelli, P.~Gavrylenko, T.~Pedroni, and A.~Tanzini, {\slshape {Blowing-up
  the edge: connection formulae and stability chart of the Lam{\'e} equation},}
  \href{http://arxiv.org/abs/2507.04860}{{ arXiv:2507.04860~[hep-th]}}.

\bibitem{Jeong:2026rge}
S.~Jeong and T.~Pedroni, {\slshape {Split Heun functions via blown-up surface
  defects},} \href{http://arxiv.org/abs/2607.24920}{{
  arXiv:2607.24920~[hep-th]}}.

\bibitem{Matone1995}
M.~Matone, {\slshape Instantons and recursion relations in {$N=2$} {SUSY} gauge
  theory,} \href{https://dx.doi.org/10.1016/0370-2693(95)00920-G}{{\em Phys.
  Lett. B} {\bfseries 357} (1995) 342--348},
  \href{http://arxiv.org/abs/hep-th/9506102}{{ arXiv:hep-th/9506102}}.

\bibitem{Flume2004}
R.~Flume, F.~Fucito, J.~F. Morales, and R.~Poghossian, {\slshape {Matone}'s
  relation in the presence of gravitational couplings,}
  \href{https://dx.doi.org/10.1088/1126-6708/2004/04/008}{{\em JHEP} {\bfseries
  04} (2004) 008}, \href{http://arxiv.org/abs/hep-th/0403057}{{
  arXiv:hep-th/0403057}}.

\bibitem{Bonelli:2022ten}
G.~Bonelli, C.~Iossa, D.~Panea~Lichtig, and A.~Tanzini, {\slshape {Irregular
  Liouville Correlators and Connection Formulae for Heun Functions},}
  \href{https://dx.doi.org/10.1007/s00220-022-04497-5}{{\em Commun. Math.
  Phys.} {\bfseries 397} (2023) 635--727},
  \href{http://arxiv.org/abs/2201.04491}{{ arXiv:2201.04491~[hep-th]}}.

\bibitem{Jia:2024zes}
H.~F. Jia and M.~Rangamani, {\slshape {Holographic thermal correlators and
  quasinormal modes from semiclassical Virasoro blocks},}
  \href{https://dx.doi.org/10.1007/JHEP12(2024)047}{{\em JHEP} {\bfseries 12}
  (2024) 047}, \href{http://arxiv.org/abs/2408.05208}{{
  arXiv:2408.05208~[hep-th]}}.

\bibitem{Grassi:2019coc}
A.~Grassi, J.~Gu, and M.~Mari{\~n}o, {\slshape {Non-perturbative approaches to
  the quantum Seiberg-Witten curve},}
  \href{https://dx.doi.org/10.1007/JHEP07(2020)106}{{\em JHEP} {\bfseries 07}
  (2020) 106}, \href{http://arxiv.org/abs/1908.07065}{{
  arXiv:1908.07065~[hep-th]}}.

\bibitem{Grassi:2021wpw}
A.~Grassi, Q.~Hao, and A.~Neitzke, {\slshape {Exact WKB methods in SU(2) N$_f$
  = 1},} \href{https://dx.doi.org/10.1007/JHEP01(2022)046}{{\em JHEP}
  {\bfseries 01} (2022) 046}, \href{http://arxiv.org/abs/2105.03777}{{
  arXiv:2105.03777~[hep-th]}}.

\bibitem{Dodelson:2022yvn}
M.~Dodelson, A.~Grassi, C.~Iossa, D.~Panea~Lichtig, and A.~Zhiboedov, {\slshape
  {Holographic thermal correlators from supersymmetric instantons},}
  \href{https://dx.doi.org/10.21468/SciPostPhys.14.5.116}{{\em SciPost Phys.}
  {\bfseries 14} (2023) 116}, \href{http://arxiv.org/abs/2206.07720}{{
  arXiv:2206.07720~[hep-th]}}.

\bibitem{Huang:2025wom}
Z.-Y. Huang and J.-H. Huang, {\slshape {Quasinormal modes of massive scalar
  fields in five-dimensional Myers-Perry black holes with two arbitrary
  rotation parameters},}
  \href{https://dx.doi.org/10.1016/j.physletb.2025.139514}{{\em Phys. Lett. B}
  {\bfseries 866} (2025) 139514}, \href{http://arxiv.org/abs/2502.11764}{{
  arXiv:2502.11764~[gr-qc]}}.

\bibitem{Bah_2021}
I.~Bah and P.~Heidmann, {\slshape Topological stars and black holes,}
  \href{http://dx.doi.org/10.1103/PhysRevLett.126.151101}{{\em Physical Review
  Letters} {\bfseries 126} (Apr., 2021) 151101}.

\bibitem{Bah:2020pdz}
I.~Bah and P.~Heidmann, {\slshape {Topological stars, black holes and
  generalized charged Weyl solutions},}
  \href{https://dx.doi.org/10.1007/JHEP09(2021)147}{{\em JHEP} {\bfseries 09}
  (2021) 147}, \href{http://arxiv.org/abs/2012.13407}{{
  arXiv:2012.13407~[hep-th]}}.

\bibitem{Heidmann:2025pbb}
P.~Heidmann, P.~Pani, and J.~E. Santos, {\slshape {Asymptotically Flat Rotating
  Topological Stars},} \href{http://arxiv.org/abs/2510.05200}{{
  arXiv:2510.05200~[hep-th]}}.

\bibitem{BenaLochet:2025}
I.~Bena and A.~Lochet, {\slshape {Positive Spin-induced Quadrupole Moment in
  String Theory},} \href{http://arxiv.org/abs/2510.05217}{{
  arXiv:2510.05217~[hep-th]}}.

\bibitem{BiniDiRusso:2025}
D.~Bini and G.~Di~Russo, {\slshape {Topological stars and scalar wave equation:
  Exact resummation of the renormalized angular momentum in the eikonal
  limit},} \href{https://dx.doi.org/10.1103/dw5y-4pv8}{{\em Phys. Rev. D}
  {\bfseries 112} (2025) 064008}, \href{http://arxiv.org/abs/2506.14442}{{
  arXiv:2506.14442~[gr-qc]}}.

\bibitem{BianchiBiniDiRusso:2024}
M.~Bianchi, D.~Bini, and G.~Di~Russo, {\slshape {Scalar perturbations of
  topological-star spacetimes},}
  \href{https://dx.doi.org/10.1103/PhysRevD.110.084077}{{\em Phys. Rev. D}
  {\bfseries 110} (2024) 084077}, \href{http://arxiv.org/abs/2407.10868}{{
  arXiv:2407.10868~[gr-qc]}}.

\bibitem{Melis:2025iaw}
M.~Melis, R.~Brito, and P.~Pani, {\slshape {Extreme mass ratio inspirals around
  topological stars},} \href{https://dx.doi.org/10.1103/zng8-9qrn}{{\em Phys.
  Rev. D} {\bfseries 111} (2025) 124043},
  \href{http://arxiv.org/abs/2504.16156}{{ arXiv:2504.16156~[gr-qc]}}.

\bibitem{Bianchi:2023sfs}
M.~Bianchi, G.~Di~Russo, A.~Grillo, J.~F. Morales, and G.~Sudano, {\slshape {On
  the stability and deformability of top stars},}
  \href{https://dx.doi.org/10.1007/JHEP12(2023)121}{{\em JHEP} {\bfseries 12}
  (2023) 121}, \href{http://arxiv.org/abs/2305.15105}{{
  arXiv:2305.15105~[gr-qc]}}.

\bibitem{Heidmann:2023ojf}
P.~Heidmann, N.~Speeney, E.~Berti, and I.~Bah, {\slshape {Cavity effect in the
  quasinormal mode spectrum of topological stars},}
  \href{https://dx.doi.org/10.1103/PhysRevD.108.024021}{{\em Phys. Rev. D}
  {\bfseries 108} (2023) 024021}, \href{http://arxiv.org/abs/2305.14412}{{
  arXiv:2305.14412~[gr-qc]}}.

\bibitem{Cipriani:2024ygw}
A.~Cipriani, C.~Di~Benedetto, G.~Di~Russo, A.~Grillo, and G.~Sudano, {\slshape
  {Charge (in)stability and superradiance of Topological Stars},}
  \href{https://dx.doi.org/10.1007/JHEP07(2024)143}{{\em JHEP} {\bfseries 07}
  (2024) 143}, \href{http://arxiv.org/abs/2405.06566}{{
  arXiv:2405.06566~[hep-th]}}.

\bibitem{Bena:2024hoh}
I.~Bena, G.~Di~Russo, J.~F. Morales, and A.~Ruip{\'e}rez, {\slshape
  {Non-spinning tops are stable},}
  \href{https://dx.doi.org/10.1007/JHEP10(2024)071}{{\em JHEP} {\bfseries 10}
  (2024) 071}, \href{http://arxiv.org/abs/2406.19330}{{
  arXiv:2406.19330~[hep-th]}}.

\bibitem{Bolokhov:2025aqy}
K.~A. Bronnikov, S.~V. Bolokhov, and M.~V. Skvortsova, {\slshape {Stability
  Ranges of Magnetic Black Holes and Mirror (Topological) Stars in 5D
  Gravity},} \href{https://dx.doi.org/10.53941/ijgtp.2026.100002}{{\em Int. J.
  Grav. Theor. Phys.} {\bfseries 2} (2026) 2},
  \href{http://arxiv.org/abs/2507.14603}{{ arXiv:2507.14603~[gr-qc]}}.

\bibitem{Dima:2025zot}
A.~Dima, M.~Melis, and P.~Pani, {\slshape {Nonradial stability of topological
  stars},} \href{https://dx.doi.org/10.1103/PhysRevD.111.104001}{{\em Phys.
  Rev. D} {\bfseries 111} (2025) 104001},
  \href{http://arxiv.org/abs/2502.04444}{{ arXiv:2502.04444~[gr-qc]}}.

\bibitem{Dima:2024cok}
A.~Dima, M.~Melis, and P.~Pani, {\slshape {Spectroscopy of magnetized black
  holes and topological stars},}
  \href{https://dx.doi.org/10.1103/PhysRevD.110.084067}{{\em Phys. Rev. D}
  {\bfseries 110} (2024) 084067}, \href{http://arxiv.org/abs/2406.19327}{{
  arXiv:2406.19327~[gr-qc]}}.

\bibitem{MassimoFuzzballsLoveReal}
Massimo, D.~P., and A.~Lochet, ``Fuzzballs make love real.'' In preparation.

\bibitem{Arnaudo2025}
P.~Arnaudo, A.~Grassi, and Q.~Hao, {\slshape On quivers, spectral networks and
  black holes,} 2025.
\newblock \url{https://arxiv.org/abs/2502.01526}.

\bibitem{GiorgiGrassiPedroni:workinprogress}
M.~Giorgi, A.~Grassi, and T.~Pedroni.
\newblock Work in progress.

\bibitem{Bah:2025vbr}
I.~Bah, E.~Berti, B.~Ganchev, D.~Pere{\~n}iguez, and N.~Speeney, {\slshape
  {Gravitational atoms from topological stars},}
  \href{https://dx.doi.org/10.1103/d1sr-qklw}{{\em Phys. Rev. D} {\bfseries
  113} (2026) 084058}, \href{http://arxiv.org/abs/2511.10307}{{
  arXiv:2511.10307~[gr-qc]}}.

\bibitem{Hintz:2026jiw}
P.~Hintz, {\slshape {Perturbations of Kerr-Newman black holes: separation and
  mode stability},} \href{http://arxiv.org/abs/2609.33661}{{
  arXiv:2609.33661~[gr-qc]}}.

\bibitem{Nekrasov:2002qd}
N.~A. Nekrasov, {\slshape {Seiberg-Witten prepotential from instanton
  counting},} \href{https://dx.doi.org/10.4310/ATMP.2003.v7.n5.a4}{{\em Adv.
  Theor. Math. Phys.} {\bfseries 7} (2003) 831--864},
  \href{http://arxiv.org/abs/hep-th/0206161}{{ arXiv:hep-th/0206161}}.

\bibitem{Losev:1997tp}
A.~Losev, N.~Nekrasov, and S.~L. Shatashvili, {\slshape {Issues in topological
  gauge theory},} \href{https://dx.doi.org/10.1016/S0550-3213(98)00628-2}{{\em
  Nucl. Phys. B} {\bfseries 534} (1998) 549--611},
  \href{http://arxiv.org/abs/hep-th/9711108}{{ arXiv:hep-th/9711108}}.

\bibitem{Moore:1997dj}
G.~W. Moore, N.~Nekrasov, and S.~Shatashvili, {\slshape {Integrating over Higgs
  branches},} \href{https://dx.doi.org/10.1007/PL00005525}{{\em Commun. Math.
  Phys.} {\bfseries 209} (2000) 97--121},
  \href{http://arxiv.org/abs/hep-th/9712241}{{ arXiv:hep-th/9712241}}.

\bibitem{Flume:2002az}
R.~Flume and R.~Poghossian, {\slshape {An Algorithm for the microscopic
  evaluation of the coefficients of the Seiberg-Witten prepotential},}
  \href{https://dx.doi.org/10.1142/S0217751X03013685}{{\em Int. J. Mod. Phys.
  A} {\bfseries 18} (2003) 2541}, \href{http://arxiv.org/abs/hep-th/0208176}{{
  arXiv:hep-th/0208176}}.

\bibitem{Bruzzo:2002xf}
U.~Bruzzo, F.~Fucito, J.~F. Morales, and A.~Tanzini, {\slshape {Multiinstanton
  calculus and equivariant cohomology},}
  \href{https://dx.doi.org/10.1088/1126-6708/2003/05/054}{{\em JHEP} {\bfseries
  05} (2003) 054}, \href{http://arxiv.org/abs/hep-th/0211108}{{
  arXiv:hep-th/0211108}}.

\bibitem{Hatsuda:SchwarzschildKerr}
Y.~Hatsuda, {\slshape The {Schwarzschild-Kerr} crossover of high overtone
  quasinormal modes,} \href{http://arxiv.org/abs/2611.31394}{{
  arXiv:2611.31394~[hep-th]}}, \url{https://arxiv.org/abs/2611.31394}.

\end{thebibliography}\endgroup

\end{document}